\documentclass[journal]{IEEEtran} 
\usepackage{amsthm}
\usepackage{multirow}
\usepackage{color}
\usepackage{booktabs}
\usepackage{mathrsfs} 
\usepackage{amssymb}
\usepackage{bm}
\usepackage{makecell}
\usepackage{etoolbox}
\usepackage{amsmath,amsfonts}
\usepackage{tabularx}
\usepackage{algorithm}
\usepackage{algorithmic}
\makeatletter
\@ifundefined{algorithmicindent}{%
	\newlength{\algorithmicindent}
	\setlength{\algorithmicindent}{1em}
}{}
\makeatother
\usepackage{array}
\usepackage{varioref}
\usepackage[caption=false,font=normalsize,labelfont=sf,textfont=sf]{subfig}
\usepackage{textcomp}
\usepackage{url}
\usepackage{verbatim}
\usepackage{graphicx}
\usepackage{cite}
\usepackage{stfloats}
\usepackage{setspace}
\newtheorem{proposition}{Proposition}
\newenvironment{fequation}{\begin{equation}\footnotesize}{\end{equation}}
\newenvironment{sequation}{\begin{equation}\small}{\end{equation}}

\input epsf

\begin{document}
	\title{Overcoming Structural Limitations in AFDM-ISAC: Asymptotic Analysis of Sensing Limits and Waveform-Aware Pareto-Based Power Allocation}
	
	\author{Hou-Yu~Zhai, Shaoshi~Yang,~\IEEEmembership{Senior~Member,~IEEE}, Xiao-Yang Wang, Yu-Song Luo, Jing-Sheng Tan, \\Ping Zhang,~\IEEEmembership{Fellow,~IEEE}, and Sheng Chen,~\IEEEmembership{Life~Fellow,~IEEE}
		
	\thanks{

	This work was supported in part by the National Natural Science Foundation under Grant 62550173 and in part by the Beijing Municipal Natural Science Foundation under Grant L242013. (\textit{Corresponding author: Shaoshi Yang}.)
		
	H.-Y. Zhai, S. Yang, and Y.-S. Luo are with the School of Information and Communication Engineering, Beijing University of Posts and Telecommunications, Beijing 100876, China, and also with the Key Laboratory of Mathematics and Information Networks, Ministry of Education, Beijing 100876, China (e-mails: \{2hy, shaoshi.yang, yusong.luo\}@bupt.edu.cn).
	
	Jing-Sheng Tan was with the School of Information and Communication	Engineering, Beijing University of Posts and Telecommunications, Beijing	100876, China. He is now with China Mobile IoT Company Ltd., Chongqing	400072, China (e-mail: jingsheng.tan@bupt.edu.cn).
			
	X.-Y. Wang is with the Department of Wireless and Terminal Technology, China Mobile Research Institute, Beijing 100053, China (e-mail: wangxiaoyangyjy@chinamobile.com).
			
	P. Zhang is with the School of Information and Communication Engineering, Beijing University of Posts and Telecommunications, Beijing 100876, China, and also with the State Key Laboratory of Networking and Switching Technology, Beijing 100876, China (e-mail: pzhang@bupt.edu.cn).
			
	S. Chen is with the School of Electronics and Computer Science, University of Southampton, Southampton SO17 1BJ, UK (e-mail: sqc@ecs.soton.ac.uk).
	} 
		
	\vspace*{-8mm}
	} %
	
	\markboth{Accepted to publish on IEEE Journal on Selected Areas in Communications, DEC. 2026.}{}
	\maketitle
	
	\begin{abstract}
		Affine frequency-division multiplexing (AFDM) has emerged as a promising waveform for integrated sensing and communication (ISAC), as its tunable waveform structure provides additional design flexibility for both communication and sensing in high-mobility channels. Although prior studies have investigated the sensing capability of AFDM, how waveform tuning and transmit power allocation jointly shape the sensing limits remains insufficiently characterized. To bridge this gap, we first establish an analytical framework for the local sensing limits of AFDM-ISAC systems. Specifically, we derive a tractable approximation to the Fisher information matrix (FIM) and the corresponding Cram\'er-Rao bound (CRB) expressions for joint delay-Doppler estimation, explicitly parameterized by the AFDM chirp configuration and transmit power allocation. Based on this joint characterization, we identify two structural limitations of conventional decoupled waveform-and-power designs. First, an \textit{Invariance Trap} emerges under uniform power allocation: the waveform-dependent fluctuation terms in the FIM become asymptotically negligible relative to the waveform-independent baseline terms as the number of chirp-subcarriers increases, yielding only marginal sensing gains from waveform parameter tuning alone. Second, a CRB-induced \textit{Sparsity Dilemma} arises in sensing-oriented power allocation: optimizing the local sensing objective can lead to a highly concentrated power allocation, improving local estimation accuracy while sacrificing multicarrier diversity and {retaining} pronounced periodic delay-Doppler ambiguities. To mitigate these limitations, we further develop a waveform-aware power allocation framework based on Pareto optimization, which distributes power across chirp-subcarriers by jointly accounting for communication performance and chirp-subcarrier-dependent contributions to sensing performance. By selectively emphasizing chirp-subcarriers with stronger waveform-dependent sensing contributions, the proposed framework translates the waveform flexibility of AFDM into effective sensing gains. Numerical results validate the theoretical analyses and demonstrate that the proposed framework achieves a favorable sensing-communication trade-off compared with conventional decoupled strategies.
	\end{abstract}
	
	\section{Introduction}\label{S1}
	
	To support emerging applications, such as vehicle-to-everything (V2X) networks, unmanned aerial vehicles (UAVs), and the broader low-altitude economy, next-generation wireless networks are expected to provide not only ubiquitous high-rate connectivity but also reliable high-resolution sensing capabilities \cite{Zhang_comst, Zhang_comst_ISAC, Song_commag}. Driven by the stringent constraints arising from limited spectrum, hardware, and energy resources, integrated sensing and communication (ISAC) has been established as a core enabling paradigm for sixth-generation (6G) networks \cite{Liu_jsac, Gonz_proc}. By sharing common hardware architectures and spectral bands, ISAC realizes mutually beneficial dual functions, offering substantial improvements in resource-utilization efficiency and facilitating information exchange between sensing and communication modules \cite{Meng_twc, Li_JSAC_SSOTFS, Zhang_jsac_2024}. However, realizing these gains remains challenging in high-mobility scenarios. Rapid relative motion and rich scattering introduce pronounced Doppler shifts and multipath delays \cite{Zhang_commag}, which degrade communication reliability and impair delay-Doppler sensing accuracy. Therefore, robust ISAC in such scenarios calls for physical-layer waveforms that can effectively cope with these impairments while jointly supporting communication and sensing.
	
	As the physical carrier of both communication symbols and sensing probes, the waveform plays a central role in shaping the interaction between the transmitted signal and the propagation environment. Consequently, waveform design governs not only spectral efficiency but also the achievable sensing and communication performance limits of ISAC systems \cite{Koivunen_spm}. Classical orthogonal frequency-division multiplexing (OFDM) relies on strict subcarrier orthogonality, which is easily disrupted by Doppler shifts in high-mobility scenarios. The resulting inter-carrier interference (ICI) can significantly degrade data detection performance and parameter estimation accuracy \cite{Wu_access, Mirabella_tcom}. 
	
	To better accommodate and exploit the pronounced channel dynamics, recent studies have explored various advanced waveform designs, which can be broadly categorized into OFDM-compatible waveform extensions, delay-Doppler (DD)-domain waveforms, and chirp-based waveforms. First, OFDM-compatible extensions retain the basic multicarrier structure while introducing targeted modifications. For example, frequency-modulated OFDM (FM-OFDM) employs instantaneous-frequency modulation to improve robustness against Doppler shifts, phase noise, and carrier-frequency offsets \cite{Lorca_TCOM}. Such gains, however, rely on waveform-specific structures and dedicated transceiver processing. Second, DD-domain waveforms, such as orthogonal time-frequency-space (OTFS) and orthogonal delay-Doppler division multiplexing (ODDM), exploit structured DD-domain signal representations to better cope with doubly dispersive propagation environments \cite{Wei_iwc_OTFS, Wei_TWC_offgrid, Lin_TWC_ODDM}. Nevertheless, off-grid fractional delays and Doppler shifts may cause energy spreading across multiple DD bins in OTFS \cite{Wei_TWC_offgrid}, while practical ODDM implementations generally require dedicated pulse shaping, increasing implementation and receiver-processing complexity. Third, chirp-based waveforms exploit the inherent time-frequency diversity of chirp signals. For instance, orthogonal chirp-division multiplexing (OCDM) employs mutually orthogonal chirps and exhibits favorable robustness in doubly dispersive channels \cite{Haif_tvt_OCDM}. However, conventional OCDM typically relies on a prescribed Fresnel-domain chirp basis, which limits its flexibility in reshaping the underlying time-frequency trajectories in response to varying delay-Doppler conditions \cite{Sui_arxiv}. Overall, these waveform families improve robustness to delay-Doppler dispersion through tailored modulation, transformation-domain structures, pulse shaping, or receiver processing. However, their intrinsic time-frequency structures are largely determined by the adopted waveform configurations, offering relatively limited direct adaptability to changing propagation conditions.
	
	Against this background, affine frequency-division multiplexing (AFDM) has emerged as a flexible and computationally efficient waveform candidate \cite{Bemani_twc}. AFDM is built upon the discrete affine Fourier transform (DAFT), and its tunable chirp parameters provide additional flexibility for adapting the waveform to varying channel dynamics. By properly selecting these parameters according to the channel delay and Doppler spreads, AFDM can map multipath channel components into a sparse representation in the DAFT domain \cite{Yin_mwc}. This property facilitates communication tasks such as channel estimation and symbol detection. In addition, the full-band-sweeping chirp-subcarriers of AFDM provide favorable delay-Doppler characteristics, making the waveform attractive for sensing as well. Owing to these features, AFDM has recently been recognized as a promising solution for ISAC in high-mobility environments \cite{Yin_jsac, Zhang_jsac}.
	
	Motivated by these favorable structural properties, AFDM has attracted growing research attention. Early studies mainly focused on its communication functionality, exploiting the sparsity of the DAFT-domain channel representation to facilitate efficient channel estimation and low-complexity detection \cite{Zhou_arxiv, Zheng_tvt}. More recently, AFDM research has expanded to ISAC. \textcolor{black}{Initial studies established AFDM-ISAC system architectures, investigated relevant sensing and communication metrics, and developed delay--Doppler estimation methods \cite{Yin_arxiv,Ni_twc_25}. Subsequent work developed dedicated sensing algorithms for more challenging scenarios. For example, an angle-delay-Doppler estimation scheme was developed, and the corresponding Cram\'er-Rao bounds (CRBs) were derived for mixed near-field and far-field environments \cite{Luo_jiot_25}.}
	
	Beyond fundamental system development and advanced sensing algorithm design, recent theoretical studies have examined AFDM sensing mainly from two complementary perspectives. From the global delay-Doppler identifiability perspective, the ambiguity function (AF) characterizes whether the true target response can be distinguished from sidelobes and periodic replicas. Specifically, \cite{Yin_jsac} derived the auto-ambiguity function (AAF) of an individual AFDM chirp-subcarrier and the cross-ambiguity functions (CAFs) between different chirp-subcarriers. Further analysis revealed sharp local responses together with periodic replicas in the delay-Doppler plane and characterized how the AFDM waveform parameters determine the unambiguous sensing region. For pilot-assisted AFDM-ISAC systems, \cite{Zhang_jsac} further analyzed the statistical properties of the AF and developed a pilot design jointly accounting for the waveform parameter, pilot spacing, and pilot sequence. For pulse-shaped random AFDM signaling, \cite{Ni_arxiv_25} quantified the effects of the waveform parameter, data-symbol statistics, and pulse shaping on the resulting delay-Doppler ambiguity structure. From the local estimation perspective, \cite{Zhang_jsac} derived analytical expressions for the Fisher information matrix (FIM) associated with range and velocity estimation, explicitly incorporating both the AFDM waveform parameter and the average powers of individual chirp-subcarriers. The resulting CRBs were further evaluated under randomly generated chirp-subcarrier power profiles.
	
	Despite these theoretical advances, how AFDM waveform tuning and transmit power allocation jointly shape the sensing limits remains insufficiently characterized. Unlike conventional OFDM, whose subcarrier frequencies remain constant within each symbol \cite{Wang_OFDMA_ISAC}, AFDM employs chirp-subcarriers whose instantaneous frequencies vary over time along trajectories controlled by the tunable chirp-slope parameter \cite{Bemani_twc}. These trajectories form a configurable time-frequency geometry, within which individual chirp-subcarriers may make different contributions to sensing information. The waveform parameter shapes this geometry, whereas power allocation determines which sensing-relevant trajectories are emphasized. Although \cite{Zhang_jsac} incorporates both the AFDM waveform parameter and individual chirp-subcarrier powers into the CRB expressions, the power profiles are prescribed or randomly generated rather than optimized as design variables. Consequently, the structural implications of their interaction for sensing performance remain insufficiently understood. This interaction is important because uniform power allocation can average out waveform-dependent variations across chirp-subcarriers, thereby limiting the effective sensing gains from waveform tuning. A suitably designed nonuniform allocation, however, can assign more power to chirp-subcarriers with stronger sensing contributions and thereby better exploit the waveform flexibility of AFDM. This observation raises two closely related questions: \textit{how do AFDM waveform tuning and transmit power allocation jointly shape the sensing limits, and how should power be allocated to translate this waveform flexibility into effective sensing gains?}
	
	To address these questions, we first establish an analytical framework for the local sensing limits of AFDM-ISAC systems. Specifically, we derive a tractable FIM approximation and the corresponding CRB expressions, explicitly parameterized by the AFDM chirp configuration and transmit power allocation. This joint characterization reveals two structural limitations of decoupled waveform-and-power designs: the \textit{Invariance Trap} under uniform power allocation and the CRB-induced \textit{Sparsity Dilemma} under sensing-oriented power allocation. To mitigate these limitations, we further develop a waveform-aware Pareto-based power allocation framework to balance sensing and communication objectives. The main contributions of this paper are summarized as follows.
	
	\begin{enumerate}
		\item We first establish an analytical framework to characterize the local sensing limits of AFDM-ISAC systems. Specifically, we derive a tractable approximation to the FIM and the corresponding CRB expressions for joint delay-Doppler estimation, explicitly parameterized by the AFDM chirp configuration and chirp-subcarrier power allocation, thereby enabling subsequent structural analysis and guiding further optimization. 
		
		\item Based on this joint analytical characterization, we reveal two structural limitations of conventional decoupled waveform-and-power designs. First, we identify the \textit{Invariance Trap}: under uniform power allocation, the waveform-dependent fluctuation terms in the FIM become asymptotically negligible relative to the waveform-independent baseline terms as the number of chirp-subcarriers increases, yielding only marginal sensing gains from waveform parameter tuning alone. Second, we reveal the CRB-induced \textit{Sparsity Dilemma}: in sensing-oriented power allocation, optimizing the local sensing objective can lead to a highly concentrated power allocation, improving local estimation accuracy while sacrificing multicarrier diversity and retaining pronounced periodic delay-Doppler ambiguities.
		
		\item To mitigate these structural limitations, we further develop a waveform-aware power allocation framework based on Pareto optimization to balance sensing and communication objectives. The framework allocates more power to chirp-subcarriers with stronger waveform-dependent sensing contributions, while the communication objective promotes power distribution across multiple chirp-subcarriers. The resulting power allocation preserves multicarrier diversity and translates the waveform flexibility of AFDM into effective sensing gains. Numerical results validate our theoretical analyses and demonstrate that the proposed framework achieves a more favorable sensing-communication trade-off than conventional decoupled strategies.
	\end{enumerate}
	
	The remainder of this paper is organized as follows. Section~\ref{S2} introduces the AFDM-ISAC system model. Section~\ref{S3} derives a tractable FIM approximation and the corresponding CRB expressions and uses asymptotic analysis to identify the \textit{Invariance Trap}. Section~\ref{S4} reveals the CRB-induced \textit{Sparsity Dilemma} and develops the waveform-aware Pareto-based power allocation framework. Section~\ref{S5} presents numerical results, and Section~\ref{S6} concludes the paper.
	
	\emph{Notation:} Boldface lower-case and upper-case letters denote vectors and matrices, respectively, e.g., $\mathbf{x}$ and $\mathbf{X}$. The $m$th element of $\mathbf{x}$ is denoted by $x[m]$, and the $(m,k)$th element of $\mathbf{X}$ is denoted by $X[m,k]$. The superscripts $(\cdot)^*$, $(\cdot)^{\textrm{T}}$, and $(\cdot)^{\textrm{H}}$ represent the conjugate, transpose, and Hermitian transpose operations, respectively. The sets of complex numbers, real numbers, and natural numbers are denoted by $\mathbb{C}$, $\mathbb{R}$, and $\mathbb{N}$, respectively. $\mathbf{I}_N$ denotes the $N \times N$ identity matrix, $\text{diag}(\cdot)$ constructs a diagonal matrix from a given vector or a set of scalars, and $\det(\cdot)$ denotes the determinant of a square matrix. The symbol $\odot$ denotes the Hadamard (element-wise) product. The operator $\mathbb{E}\{\cdot\}$ represents the statistical expectation, $\Re \{\cdot\}$ extracts the real part of a complex number, and $|\cdot |$ denotes the absolute value or complex modulus. The floor function is denoted by $\lfloor\cdot\rfloor$, the fractional-part operator is defined as $\langle x\rangle=x-\lfloor x\rfloor$, and $\langle \cdot \rangle_N$ denotes the modulo operation with divisor $N$. Finally, $[\cdot]^+$ denotes projection onto the non-negative orthant, i.e., $[x]^+=\max(x,0)$.
	
	The principal variables used throughout this paper are summarized in Table I.
	
	\begin{table}[t]
		\scriptsize
		\color{black}
		\caption{Definitions of Principal Variables.}
		\vspace*{-2mm}
		\label{tab:nomenclature}
		\centering
		\begin{tabularx}{0.5\textwidth}{
				>{\hsize=.28\hsize\linewidth=\hsize}X
				|>{\hsize=1.72\hsize\linewidth=\hsize}X}
			\hline
			Symbols & Definitions\\
			\hline
			$N_{\textrm{c}}$ & The number of AFDM chirp-subcarriers.\\
			\hline
			$N_{\textrm{cp}}$ & The length of the chirp-periodic prefix (CPP).\\
			\hline
			$c_1,c_2$ & The AFDM chirp parameters, where $c_1$ controls the chirp slope and $c_2$ determines the subcarrier-dependent initial phase.\\
			\hline
			$T_{\textrm{s}}$, $f_{\textrm{c}}$ & The sampling interval and carrier frequency, respectively.\\
			\hline
			$\Delta f$, $B$ & The chirp-subcarrier spacing and system bandwidth, respectively.\\
			\hline
			$\varphi_m[n]$ & The $m$th AFDM chirp-subcarrier at discrete-time index $n$.\\
			\hline
			$\mathbf{x}$, $\mathbf{x}_{\textrm{p}}$, $\mathbf{x}_{\textrm{d}}$ & The DAFT-domain symbol vector, pilot symbol vector, and data symbol vector, respectively.\\
			\hline
			$\mathbf{w}$, $\tilde{\mathbf{x}}$ & The AFDM precoding vector and the precoded DAFT-domain symbol vector, respectively.\\
			\hline
			$s[n]$ & The transmitted discrete-time AFDM signal.\\
			\hline
			$\alpha_i$, $\tau_i$, $\nu_i$ & The complex gain, normalized delay, and normalized Doppler shift of the $i$th communication path.\\
			\hline
			$\mathbf{\Phi}_i$ & The equivalent DAFT-domain channel basis matrix associated with the $i$th delay-Doppler grid point.\\
			\hline
			$\mathbf{H}_{\textrm{eff}}$ & The effective DAFT-domain communication channel matrix.\\
			\hline
			$\beta_m$, $\eta_m$ &  The effective sensing-response coefficient and corresponding power gain of the $m$th chirp-subcarrier, respectively, where $\eta_m=|\beta_m|^2$.\\
			\hline
			$R_{\textrm{o}}$, $V_{\textrm{o}}$ & The target range and relative radial velocity, respectively.\\
			\hline
			$\tau_{\textrm{o}}$, $\nu_{\textrm{o}}$ & The normalized sensing delay and Doppler shift, respectively.\\
			\hline
			$\mathbf{r}_{\textrm{s}}$ & The received sensing echo signal vector.\\
			\hline
			$\sigma_{\textrm{s}}^2$ & The sensing noise variance.\\
			\hline
			$\boldsymbol{\theta}$ & The sensing parameter vector, defined as $\boldsymbol{\theta}=[\tau_{\textrm{o}},\nu_{\textrm{o}}]^\textrm{T}$.\\
			\hline
			$\mathbf{F}_{\textrm{c}}$, $\mathbf{F}$  & The block-conditioned and  data-averaged Fisher information matrices (FIMs).\\
			\hline
			$\textrm{CRB}(\tau_{\textrm{o}})$, $\textrm{CRB}(\nu_{\textrm{o}})$ & The CRBs for normalized delay and Doppler estimation, respectively.\\
			\hline
			$p_m$, $\rho_m$ & The average symbol power and effective transmit power allocated to the $m$th chirp-subcarrier, respectively, where $\rho_m=|w_m|^2p_m$.\\
			\hline
			$\boldsymbol{\rho}$ & The transmit power allocation vector across all chirp-subcarriers.\\
			\hline
			$\Omega_{\tau\tau}$, $\Omega_{\nu\nu}$, $\Omega_{\tau\nu}$ & The delay sensitivity, Doppler sensitivity, and delay-Doppler coupling terms in the FIM, respectively.\\
			\hline
			$\mathcal{F}_m(c_1,x)$ & The instantaneous-frequency residue function of the $m$th chirp-subcarrier.\\
			\hline
			$\psi_{m,n}$ & The unwrapped normalized instantaneous-frequency argument, $\psi_{m,n}=2c_1(n-\tau_{\textrm{o}})+m/N_{\textrm{c}}$.\\
			\hline
			$\langle x\rangle$ & The fractional-part operator defined as $\langle x\rangle=x-\lfloor x\rfloor$.\\
			\hline
			$B_1(x)$, $B_2(x)$ & The first and second Bernoulli polynomials, defined as $B_1(x)=x-1/2$ and $B_2(x)=x^2-x+1/6$.\\
			\hline
			$\Delta_m(c_1)$, $\Xi_m(c_1)$ & The waveform-dependent delay and delay-Doppler coupling fluctuation terms in the FIM decomposition.\\
			\hline
			$\zeta_n$ & The discrete phase sequence used to characterize the asymptotic behavior of aggregate waveform-dependent fluctuations.\\
			\hline
			$\mathbf{v}_{\tau\tau}$, $\mathbf{v}_{\nu\nu}$, $\mathbf{v}_{\tau\nu}$ & The delay, Doppler, and coupling sensing signature vectors, respectively.\\
			\hline
			$\gamma_m$ & The normalized communication channel-to-noise ratio of the $m$th chirp-subcarrier.\\
			\hline
			$\widehat{\mathcal{J}}_{\textrm{D}}, \mathcal{J}_{\textrm{D}}$ & The approximate D-optimality metric and its reduced power-allocation utility, respectively, where $\widehat{\mathcal{J}}_{\textrm{D}} = \chi^2\mathcal{J}_{\textrm{D}}$. \\
			\hline
			$G_m$ & The effective sensing score of the $m$th chirp-subcarrier.\\
			\hline
			$\chi$ & The common scaling factor in the FIM, defined as
			$\chi \!=\! 8\pi^2/(\sigma_{\textrm{s}}^2 N_{\textrm{c}})$.\\
			\hline
			$\lambda$ & The sensing-communication trade-off parameter.\\
			\hline
			$P_{\textrm{total}}$ & The total transmit-power budget.\\
			\hline
		\end{tabularx}
		\vspace*{-3mm}
	\end{table}
	
	\section{System Model Characterization}\label{S2}
	
\begin{figure}[!t]
		\centering
		\includegraphics[width=0.89\linewidth, keepaspectratio]{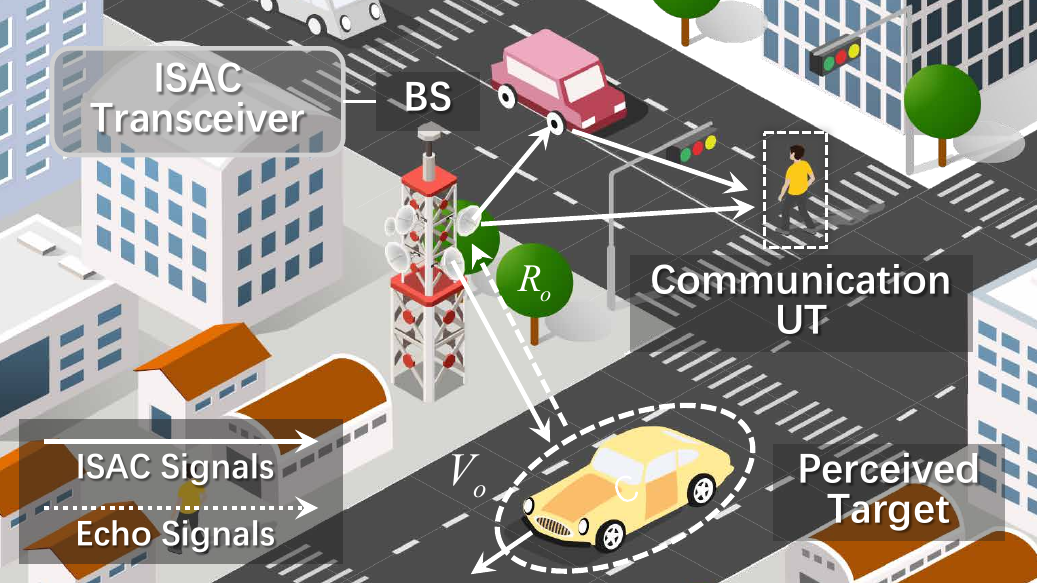}	
		\vspace*{-3mm}
		\caption{Illustration of the considered monostatic AFDM-ISAC system.}
		\label{fig1}
		\vspace*{-6mm}
	\end{figure}

	As illustrated in Fig.~\ref{fig1}, we consider a monostatic ISAC scenario, in which a base station (BS) simultaneously communicates with a user terminal (UT) and senses the perceived target by processing its backscattered echoes.  Following the framework established in \cite{Zhang_jsac}, we model the communication channel as a forward multipath channel comprising multiple scattering clusters. In parallel, the sensing channel is characterized by the round-trip reflection paths from the perceived target. For analytical tractability, these two channels are assumed to be statistically independent. Furthermore, after target detection, the BS jointly estimates the range and radial velocity of the perceived target\footnote{The full-duplex self-interference (SI) is assumed to be sufficiently suppressed through passive isolation and active cancellation, such that the residual SI is comparable to the receiver noise floor \cite{Barneto}. The residual SI is therefore incorporated into the effective sensing-noise variance, while explicitly modeling non-negligible or transmit-power-dependent SI is beyond the scope of this work.}.
	
	\subsection{AFDM Signal Model}\label{S2.1}

	In this paper, we consider a pilot-assisted AFDM-ISAC system. Specifically, to enhance spectral efficiency, we adopt the superimposed-pilot scheme  proposed in \cite{Zheng_tvt}. Let $N_\textrm{c} \in \mathbb{N}$ denote the number of AFDM chirp-subcarriers, and let $\mathbf{x} = [x[0], \! \cdots \!, x[N_{\textrm{c}} \!-\! 1]]^{\textrm{T}} \in \mathbb{C}^{N_{\textrm{c}} \times 1}$ denote the symbol vector in the DAFT domain, which comprises both pilot and data symbols. The precoded DAFT-domain symbol vector is given by:
	\begin{equation} 
		\label{signal} 
		\tilde{\mathbf{x}}  = \mathbf{w} \odot \mathbf{x} = \mathbf{w} \odot (\mathbf{x}_{\textrm{p}} + \mathbf{x}_{\textrm{d}}) \! \in\! \mathbb{C}^{N_\textrm{c} \times 1},
	\end{equation}
	where $\mathbf{w} = [w_0, w_1, \dots, w_{N_{\textrm{c}}-1}]^{\textrm{T}} \in \mathbb{C}^{N_{\textrm{c}} \times 1}$ is the precoding vector, and $w_m \in \mathbb{C}$ denotes the coefficient associated with the $m$th chirp-subcarrier. The vectors $\mathbf{x}_{\textrm{p}} \in \mathbb{C}^{N_{\textrm{c}} \times 1}$ and $\mathbf{x}_{\textrm{d}} \in \mathbb{C}^{N_{\textrm{c}} \times 1}$ represent the pilot and data components, respectively. Moreover, the pilot vector $\mathbf{x}_{\textrm{p}}$ is deterministic, with total pilot energy $\sigma^2_{\textrm{p}} = \mathbf{x}_{\textrm{p}}^{\textrm{H}} \mathbf{x}_{\textrm{p}}$. The data vector $\mathbf{x}_{\textrm{d}}$ is modeled as a zero-mean random vector with uncorrelated equal-power entries, satisfying  $\mathbb{E}\{\mathbf{x}_{\textrm{d}}\} =\mathbf{0}_{N_{\textrm{c}}}$ and $\mathbb{E}\{{\mathbf{x}_{\textrm{d}}\mathbf{x}_{\textrm{d}}^{\textrm{H}}} \}= \sigma_{\textrm{d}}^{2} \mathbf{I}_{N_\textrm{c}}$. Although the data symbols are modeled as random for design purposes, each realized transmit block is assumed to be known at the BS for sensing processing, while the subsequent analysis and optimization are based on their statistical properties.
	
	Applying the $N_\textrm{c}$-point inverse DAFT (IDAFT) to $\tilde{\mathbf{x}}$ yields the discrete-time AFDM-ISAC signal $\{s[n]\}_{n=0}^{N_{\textrm{c}}-1}$:
	\begin{equation} 
		\label{signal_precoded}
		s[n] \!=\! \frac{1}{\sqrt{N_{\textrm{c}}}} \! \sum\nolimits_{m=0}^{N_{\textrm{c}}-1}  \tilde{x}[m] \varphi_m[n], \ n = 0,\!\cdots\!,N_{\textrm{c}}\!-\!1,
	\end{equation}
	where the $m$th chirp-subcarrier $\varphi_m[n]$ is defined as
	\begin{equation} 
		\label{chirp}
		\varphi_m[n] \!=\! e^{ j2\pi (c_1 n^2 + c_2 m^2 + \frac{mn}{N_{\textrm{c}}} )}, \ m = 0,\!\cdots\!,N_{\textrm{c}}\!-\!1.
	\end{equation}
	Here, $c_1$ controls the slope of each chirp-subcarrier, affecting the mapping of multipath channel components in the DAFT domain, and $c_2$ determines the initial phase offset. To achieve the full diversity gain of AFDM, $c_2$ is typically chosen as an irrational number, while the tunable chirp slope $c_1$ must satisfy the following condition \cite{Bemani_twc}:
	\begin{equation} 
		\label{eq-c1} 
		(2\nu_{\textrm{max}}+1)/{2N_{\textrm{c}}} \leq c_1 \leq {1}/{2(\tau_{\textrm{max}}+1)}, 
	\end{equation}
	where $\tau_{\textrm{max}}$ and $ \nu_{\textrm{max}}$ denote the maximum normalized delay and normalized Doppler shift, respectively. The lower bound in \eqref{eq-c1} ensures that the multipath channel components remain non-overlapping in the DAFT domain, while the upper bound constrains the maximum delay to avoid aliasing and ambiguity.
	
\begin{figure}[!tb]
		\centering
		\includegraphics[width=0.99\linewidth, keepaspectratio]{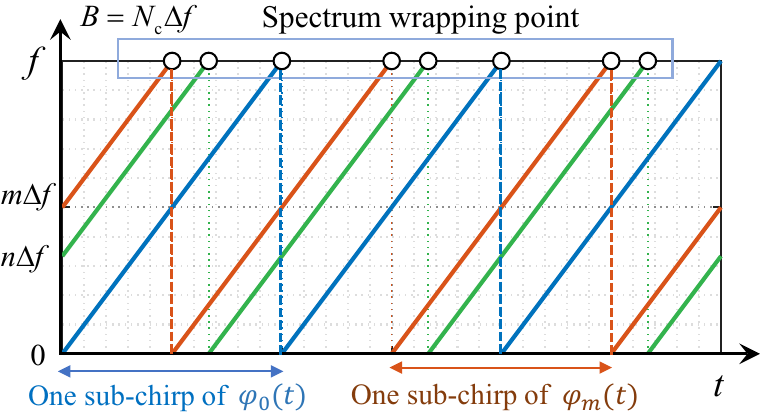}	
		\vspace*{-3mm}
		\caption{Time-frequency trajectories of AFDM chirp-subcarriers and the associated spectrum-wrapping behavior.}
		\label{fig2} 
		\vspace*{-4mm}
	\end{figure}

	To mitigate the inter-symbol interference (ISI) caused by multipath propagation, a chirp-periodic prefix (CPP) is appended to the beginning of each AFDM symbol. The CPP length, denoted as $N_{\textrm{cp}}$, is chosen to exceed both the maximum integer delay of the communication channel and the maximum integer round-trip delay of the perceived target. Exploiting the periodicity of AFDM signals, the CPP is mathematically formulated as:
	\begin{equation} 
		\label{cpp} 
		s[n] = s[N_{\textrm{c}} + n] e^{-j2\pi c_1( N_{\textrm{c}}^2 +  2N_{\textrm{c}}n )}, \, n= -N_{\textrm{cp}},\!\cdots\!,-1.
	\end{equation}
	The resulting discrete-time signal is then passed through a digital-to-analog (D/A) converter, yielding the corresponding continuous-time transmit signal:
	\begin{equation} 
		\label{continuous} 
		s(t)\!=\! \frac{1}{\sqrt{N_{\textrm{c}}}} \sum\nolimits_{m=0}^{N_{\textrm{c}}\!-1} \tilde{x}[m]  e^{j 2 \pi\left( g_m(t-N_{\textrm{cp}}T_{\textrm{s}}) + c_{2} m^{2}\right)},  
	\end{equation}
	where $t\! \in\! [ 0, \, \left(N_{\textrm{c}} \!+\! N_{\textrm{cp}}\right)T_{\textrm{s}} )$, $T_{\textrm{s}}$ denotes the sampling period, and $g_m(t)$ represents the instantaneous phase of the $m$th chirp-subcarrier. As illustrated in Fig.~\ref{fig2}, the instantaneous frequencies of AFDM chirp-subcarriers wrap around upon reaching the system bandwidth limit. To explicitly model this spectrum wrapping property, $g_m(t)$ is defined as:
	\begin{equation} 
		\label{eq-Ph} 
		g_m(t) = c_{1}t^2/T_{\textrm{s}}^2 \! + mt/(T_{\textrm{s}} N_{\textrm{c}}) - q_m(t) \cdot {t}/{T_{\textrm{s}}} ,
	\end{equation}
	where $q_m(t) \!=\! \big\lfloor 2c_1\frac{t}{T_{\textrm{s}}} + \frac{m}{N_{\textrm{c}}} \big\rfloor$ is an integer step function that ensures the instantaneous sweep frequency remains confined within the total system bandwidth $B = N_{\textrm{c}}\Delta f$, with $\Delta f = 1/(N_{\textrm{c}}T_{\textrm{s}})$ denoting the chirp-subcarrier spacing.
	
	\subsection{Communication Module Characterization}
	\label{S2.2}
	
	Consider a doubly dispersive channel consisting of multiple propagation paths. For the $i$th resolvable path, the continuous-time channel impulse response is modeled as
	\begin{equation} 
		\label{com_channel}
		h_{i}(t, \tau) = \alpha_{i}e^{j2\pi \bar{f}_it}\delta(\tau - \bar{\tau}_i),
	\end{equation}
	where $\alpha_{i}$, $\bar{\tau}_i$, and $\bar{f}_i$ represent the complex path gain, propagation delay, and Doppler frequency shift, respectively.
	
	After performing the analog-to-digital (A/D) conversion, discarding the CPP, and applying the $N_{\textrm{c}}$-point DAFT, the channel admits a sparse DAFT-domain representation. Based on the AFDM formulation in \cite{Bemani_twc}, the effective DAFT-domain channel matrix associated with the $i$th path is given by:
	\begin{equation} 
		\label{H_i} 
		\mathbf{H}_{i} =\alpha_{i} \mathbf{A}\mathbf{\Theta}_{\textrm{CPP}_i}\mathbf{\Pi}^{\tau_i}\mathbf{D}_{\nu_i}\mathbf{A}^{\textrm H},
	\end{equation}
	where $\tau_i \!=\! \lfloor \bar{\tau}_i/T_{\textrm{s}}\rfloor \!\in\! [0, \tau_{\textrm{max}}]$ denotes the normalized integer delay,  and $\nu_i \!=\! \bar{f}_i / \Delta f \!\in\! [-\nu_{\textrm{max}}, \nu_{\textrm{max}}]$ represents the normalized Doppler shift. The DAFT matrix in \eqref{H_i}  is defined as  $\mathbf{A} \!=\! \boldsymbol{\Lambda}_{c_1} \mathbf{F}_{N_{\textrm{c}}} \boldsymbol{\Lambda}_{c_2} \!\in\! \mathbb{C}^{N_{\textrm{c}} \times N_{\textrm{c}}}$, where  $\mathbf{F}_{N_{\textrm{c}}}$ is the $N_{\textrm{c}}$-dimension discrete Fourier transform (DFT) matrix, and $\boldsymbol{\Lambda}_{c_p} \!\in\! \mathbb{C}^{N_{\textrm{c}} \times N_{\textrm{c}}} $ denotes the diagonal chirp matrix parameterized by $c_p$, defined as $\boldsymbol{\Lambda}_{c_p} \!=\! \textrm{diag}(1, e^{j2\pi c_p}, \!\cdots,\! e^{j2\pi c_p (N_{\textrm{c}}-1)^2})$ for $p=1, 2$. Furthermore, $\mathbf{\Theta}_{\textrm{CPP}_i} \in \mathbb{C}^{N_{\textrm{c}} \times N_{\textrm{c}}}$ accounts for the CPP-induced asymmetric phase term and is constructed as
	\begin{equation} 
		\label{eq-Gamma} 
		\mathbf{\Theta}_{\textrm{CPP}_i} =\text{diag}\Bigg(
		\begin{cases}
			e^{-j2\pi c_1( N_{\textrm{c}}^2 +  2N_{\textrm{c}}(n-\tau_i) )}, & 	n < \tau_i , \\
			1, & n \geq \tau_i ,
		\end{cases}\Bigg),  		
	\end{equation}
	where $n$ denotes the diagonal index. $\mathbf{\Pi} = [\mathbf{e}_2, \mathbf{e}_3, \cdots, \mathbf{e}_{N_{\textrm{c}}}, \mathbf{e}_1]$ represents the forward cyclic-shift operator, where $\mathbf{e}_n$ denotes the $n$th column of the $N_{\textrm{c}}$-dimension identity matrix $\mathbf{I}_{N_{\textrm{c}}}$. Moreover, $\mathbf{D}_{\nu_i} = \textrm{diag}\big(1,e^{j2\pi \nu_i/N_{\textrm{c}}},\cdots,e^{j2\pi \nu_i (N_{\textrm{c}}-1)/N_{\textrm{c}}}\big)$ captures the phase rotation induced by the Doppler shift.
	
	To enable tractable channel estimation, we adopt an integer-Doppler basis, in which the leakage induced by fractional Doppler components is approximated using adjacent integer bins \cite{Zhang_jsac}. To cover the entire delay-Doppler region determined by $\tau_{\textrm{max}}$ and $\nu_{\textrm{max}}$, the channel is represented on a grid containing $L_{\textrm{max}} = (2\nu_{\textrm{max}}+1)(\tau_{\textrm{max}}+1)$ candidate points. Let $\mathbf{\Phi}_i = \mathbf{A} \mathbf{\Theta}_{\textrm{CPP}_i}\mathbf{\Pi}^{\tau_i}\mathbf{D}_{\nu_i} \mathbf{A}^{\textrm{H}}$ denote the equivalent basis matrix associated with the $i$th delay-Doppler grid point, whose delay and Doppler indices are given by $\tau_i  \!= \! \left\lfloor {(i \!-\! 1)}/{(2\nu_{\textrm{max}} \!+\!1)} \right \rfloor$ and $\nu_i \!=\! \langle{i \!-\! 1}\rangle_{2\nu_{\textrm{max}} +1} \!-\! \nu_{\textrm{max}}$. Consequently, the received signal vector $\mathbf{y}_{\textrm{c}} \in \mathbb{C}^{N_{\textrm{c}}\times 1}$ in the DAFT domain can be expressed as:
	\begin{equation} 
		\label{r1} 
		\mathbf{y}_{\textrm{c}} = \mathbf{H}_{\textrm{eff}} \tilde{\mathbf{x}} \!+\! \mathbf{n}_{\textrm{c}} = \sum\nolimits_{i=1}^{L_{\textrm{max}}} \alpha_i \mathbf{\Phi}_i [\mathbf{w} \odot (\mathbf{x}_{\textrm{p}}+\mathbf{x}_{\textrm{d}})] + \mathbf{n}_{\textrm{c}},
	\end{equation}
	where $\mathbf{H}_{\textrm{eff}} = \sum_{i=1}^{L_{\textrm{max}}} \alpha_i \mathbf{\Phi}_i$ denotes the effective channel matrix, and $\mathbf{n}_{\textrm{c}} \sim \mathcal{CN}(\mathbf{0}, \sigma_{\textrm{cn}}^2\mathbf{I}_{N_{\textrm{c}}})$ is the additive white Gaussian noise (AWGN). For reliable data demodulation, accurate estimation of $\mathbf{H}_{\textrm{eff}}$ is essential. By stacking the path gains into $\boldsymbol{\alpha}_{\textrm{c}} = [\alpha_1,\alpha_2, \cdots, \alpha_{L_{\textrm{max}}}]^{\textrm{T}} \in \mathbb{C}^{L_{\textrm{max}} \times 1}$, (\ref{r1}) can be rewritten by separating the pilot and data contributions as
	\begin{equation}
		\label{r2}
		\mathbf{y}_{\textrm{c}} = (\mathbf{\Psi}_{\textrm{p}}+\mathbf{\Psi}_{\textrm{d}})\boldsymbol{\alpha}_{\textrm{c}} + {\mathbf{n}}_{\textrm{c}} =\mathbf{\Psi}_{\textrm{p}} \boldsymbol{\alpha}_{\textrm{c}} + \hat{\mathbf{n}}_{\textrm{c}},
	\end{equation}
	where $\mathbf{\Psi}_{\textrm{p}} \!=\! \big[\mathbf{\Phi}_1(\mathbf{w} \odot \mathbf{x}_{\textrm{p}}), \!\cdots,\! \mathbf{\Phi}_{L_{\textrm{max}}}(\mathbf{w} \odot \mathbf{x}_{\textrm{p}})\big] \in \mathbb{C}^{N_{\textrm{c}} \times L_{\textrm{max}}}$, $\mathbf{\Psi}_{\textrm{d}} \!=\! \big[\mathbf{\Phi}_1(\mathbf{w} \odot \mathbf{x}_{\textrm{d}}), \!\cdots,\! \mathbf{\Phi}_{L_{\textrm{max}}}(\mathbf{w} \odot \mathbf{x}_{\textrm{d}})\big] \in \mathbb{C}^{N_{\textrm{c}} \times L_{\textrm{max}}}$, and $\hat{\mathbf{n}}_{\textrm{c}} \!\triangleq\! \mathbf{\Psi}_{\textrm{d}} \boldsymbol{\alpha}_{\textrm{c}} \!+\! \mathbf{n}_{\textrm{c}}$ denotes the effective noise with covariance matrix $\mathbf{C}_{\hat{\mathbf{n}}_{\textrm{c}}}$. Applying the minimum mean-square error (MMSE) criterion, the estimate of $\boldsymbol{\alpha}_{\textrm{c}}$ is given by
	\begin{equation} 
		\label{eq-MMSE} 
		\hat{\boldsymbol{\alpha}}_{\textrm{c}} = (\mathbf{\Psi}_{\textrm{p}}^{\textrm{H}} \mathbf{C}_{\hat{\mathbf{n}}_{\textrm{c}}}^{-1} \mathbf{\Psi}_{\textrm{p}} + \mathbf{C}_{\boldsymbol{\alpha}_{\textrm{c}}}^{-1} )^{-1} \mathbf{\Psi}_{\textrm{p}}^{\textrm{H}} \mathbf{C}_{\hat{\mathbf{n}}_{\textrm{c}}}^{-1} \mathbf{y}_{\textrm{c}}, 
	\end{equation}
	where $\mathbf{C}_{\boldsymbol{\alpha}_{\textrm{c}}} \!=\! \mathbb{E}\{\boldsymbol{\alpha}_{\textrm{c}} \boldsymbol{\alpha}_{\textrm{c}}^{\textrm H}\} \!=\! \textrm{diag}(\sigma_{\alpha_1}^2, \!\cdots\!, \sigma_{\alpha_{L_{\textrm{max}}}}^2)$ is the covariance matrix of $\boldsymbol{\alpha}_{\textrm{c}}$. To further exploit the channel sparsity, we introduce a binary indicator vector $\boldsymbol{\xi} \in \{0 ,1\}^{L_{\textrm{max}} \times 1}$. The $i$th path is declared active, i.e., $\xi_i=1$, only if its estimated magnitude exceeds a prescribed threshold $\epsilon$, namely $|\hat{\alpha}_i|>\epsilon$. Then, the reconstructed effective channel matrix is expressed as $\hat{\mathbf{H}}_{\textrm{eff}} \!=\! \sum\nolimits_{i=1}^{L_{\textrm{max}}} \xi_i \hat{\alpha}_i \mathbf{\Phi}_i$. Finally, $\hat{\mathbf{H}}_{\textrm{eff}}$ is utilized to equalize and demodulate the communication payload.
	
	\subsection{Sensing Module Characterization}
	\label{S2.3}
	
	Consider a sensing scenario in which the BS probes a single equivalent target characterized by an effective radial distance $R_o$ and relative radial velocity $V_o$. The round-trip propagation delay and Doppler frequency shift are then given by $\bar{\tau} \!=\! 2R_o/c$ and $\bar{f} \!=\! 2V_of_{\textrm{c}}/c$, respectively, where $f_{\textrm{c}}$ denotes the carrier frequency and $c$ is the speed of light. Accordingly, the normalized delay and Doppler shift are defined as $\tau_o\!=\!\bar{\tau}/T_{\textrm{s}}$ and $\nu_o \!=\! \bar{f} N_{\textrm{c}} T_{\textrm{s}}$, respectively.
		
	To derive the discrete-time observation, we adopt the standard narrowband delay-Doppler approximation and assume that the target parameters remain approximately constant over one AFDM symbol \cite{Zhang_jsac}. Unresolved scattering contributions within the same delay-Doppler resolution cell may coherently combine and produce a non-flat effective response across the chirp-subcarriers. Based on the transmit signal model in \eqref{continuous}, the corresponding complex-baseband echo is expressed as
		\begin{sequation} 
			r_{\textrm{s}}(t) \!\approx\! \frac{1}{\sqrt{N_{\textrm{c}}}}\! \sum_{m=0}^{N_{\textrm{c}}-1} b_m\tilde{x}[m] e^{ j2\pi\left[ g_m\!\left( t-\bar{\tau}-N_{\textrm{cp}}T_{\textrm{s}} \right) +c_2m^2 \right] } e^{j2\pi\bar{f}t} \!+\! z_{\textrm{s}}(t). \label{continuous_echo_signal}
		\end{sequation}where $b_m\in\mathbb{C}$ denotes the aggregate effective target-response coefficient associated with the $m$th chirp-subcarrier, incorporating the round-trip propagation loss and the scattering response of the unresolved target components. Moreover, $z_{\textrm{s}}(t)$ denotes the additive noise at the sensing receiver.
		
		Following timing synchronization and CPP removal, the received echo is sampled at $t_n=(N_{\textrm{cp}}+n) T_{\textrm{s}}$ for $n \!=\! 0, \!\cdots\!, N_{\textrm{c}}\!-\!1$, with $z_{\textrm{s}}[n] \triangleq z_{\textrm{s}}(t_n)$ denoting the corresponding sampled noise. Substituting $t=t_n$ into \eqref{continuous_echo_signal} yields
		\begin{align} 
			r_{\textrm{s}}[n] &\approx \frac{1}{\sqrt{N_{\textrm{c}}}} \sum\nolimits_{m=0}^{N_{\textrm{c}}-1} b_m\tilde{x}[m] e^{j2\pi\left[ g_m(nT_{\textrm{s}}-\bar{\tau})+c_2m^2 \right]}
			\nonumber\\
			&\times
			e^{j2\pi\bar{f}N_{\textrm{cp}}T_{\textrm{s}}}
			e^{j2\pi\bar{f}nT_{\textrm{s}}}
			+z_{\textrm{s}}[n].
			\label{sampled_echo_before_normalization}
		\end{align}
		Using $nT_{\textrm{s}} \!-\! \bar{\tau} \!=\! (n \!-\! \tau_o)T_{\textrm{s}}$, $ \bar{f}nT_{\textrm{s}} \!=\!{\nu_on}/{N_{\textrm{c}}}$, and absorbing the sample-independent Doppler phase accumulated over the CPP into $\beta_m \triangleq b_m e^{j2\pi\bar{f} N_{\textrm{cp}} T_{\textrm{s}}}$, the received echo becomes
		\begin{sequation} 
			\label{echo_signal} r_{\text{s}}[n] \!\approx\! \frac{1}{\sqrt{N_{\textrm{c}}}} \!\! \sum_{m=0}^{N_{\textrm{c}}-1}\!\! \beta_m \tilde{{x}}[m] e^{j2\pi \left[ g_m(nT_{\textrm{s}} - \tau_{o} T_{\textrm{s}}) + c_2 m^2\right]} e^{j2\pi \nu_{o} \frac{n}{N_{\textrm{c}}}} + z_{\textrm{s}}[n], 
		\end{sequation}where $z_{\textrm{s}}[n] \!\sim\! \mathcal{CN}(0, \sigma_{\textrm{s}}^2)$ denotes the sampled additive noise, including thermal noise and residual clutter. The coefficients $\{\beta_m\}_{m=0}^{N_{\textrm{c}}-1}$ characterize the chirp-subcarrier-dependent effective response of the equivalent target\footnote{The variation of $\{\beta_m\}_{m=0}^{N_{\textrm{c}}-1}$ captures a possibly non-flat effective response caused, for example, by unresolved scattering within the same resolution cell. For an ideal frequency-flat point target, $\beta_m=\beta$ for all $m$; resolvable intra-target delay or Doppler spread would require a multi-component model.}.
	
	Subsequently, sensing parameters can be extracted using established signal processing methods, such as cyclic correlation \cite{Zhang_tvt}, two-dimensional fast Fourier transform (2D-FFT) \cite{Wang_jsac}, or multiple signal classification (MUSIC) \cite{music_jstsp}. \textcolor{black}{Although the subsequent analysis is estimator-independent, we briefly describe a conventional correlation-based processor to illustrate how the normalized sensing parameters are extracted from the received echo\footnote{\color{black} Representative low-complexity alternatives include FFT-based cyclic-correlation processing and coarse-to-fine approximate-ML estimation with local delay-Doppler refinement, which avoid an exhaustive high-resolution two-dimensional search.}. Specifically, the corresponding correlation statistic is given by:}
	\begin{align}
		\label{rdm} 
		E(\tau, \nu) =\sum\nolimits_{n=0}^{N_{\textrm{c}}-1} r_{\textrm{s}}[n] s^*[n-\tau] e^{-j2\pi {\nu} n/N_{\textrm{c}}},
	\end{align}
	where $\tau \in [0,\, \tau_{\textrm{max}}]$ denotes the \textcolor{black}{delay-search variable}, and $\nu \in [-\nu_{\textrm{max}},\, \nu_{\textrm{max}}]$ denotes the Doppler-search variable. Based on the correlation output, target detection can be formulated as a binary hypothesis test under a conventional constant false alarm rate (CFAR) framework. Let $\gamma > 0$ denote the decision threshold. The corresponding decision rule is:
	\begin{sequation} 
		\label{Htest}
		\mathcal{H}_1: {|E(\tau,\nu)|^2}/{N(\tau,\nu)} \!\ge\! \gamma, \ \mathcal{H}_0: {|E(\tau,\nu)|^2}/{N(\tau,\nu)} \!<\! \gamma,
	\end{sequation}where $\mathcal{H}_1$ and $\mathcal{H}_0$ correspond to the presence and absence of the target, respectively. Here, $N(\tau,\nu)$ represents the local average background noise and clutter power estimated around the delay-Doppler cell $(\tau,\nu)$. Once target presence is declared under $\mathcal H_1$, the peak location $(\hat{\tau},\hat{\nu})$ is used to estimate the target range and radial velocity as $\hat{R}=\frac{c\hat{\tau}T_{\textrm{s}}}{2}$ and $\hat{V}=\frac{c\hat{\nu}}{2f_{\textrm{c}}N_{\textrm{c}}T_{\textrm{s}}}$.
	
	\section{Fundamental Sensing Limits of AFDM-ISAC: CRB Derivation and the Invariance Trap}
	\label{S3}
	
	In this section, we establish an analytical framework to characterize the local sensing limits of AFDM-ISAC systems. Specifically, we first derive a tractable approximation to the FIM and the corresponding CRB expressions for joint delay-Doppler estimation, explicitly parameterized by the AFDM chirp configuration and transmit power allocation. 
	
	Based on this joint characterization, we identify an AFDM-specific structural limitation, termed the \textit{Invariance Trap}: under uniform transmit power allocation, the waveform-dependent fluctuation terms in the FIM become asymptotically negligible relative to the waveform-independent baseline terms as the number of chirp-subcarriers increases, yielding only marginal sensing gains from waveform parameter tuning alone.
	
	\subsection{CRB Derivation for AFDM Sensing}
	\label{S3-1}
	
	Let $\boldsymbol{\theta}\! =\! [{\tau_o},{\nu_o}]^{\textrm{T}}$ denote the unknown delay--Doppler parameter vector of the single equivalent target. Throughout the following analysis, the effective target-response coefficients $\{\beta_m\}_{m=0}^{N_{\textrm{c}}-1}$ are treated as fixed conditioning parameters and are excluded from $\boldsymbol{\theta}$; conditioning on these parameters is suppressed in the notation for brevity. For a given transmit block $\tilde{\mathbf{x}}$, which is fully known at the monostatic BS, the received echo vector is written as $\mathbf{r}_{\textrm{s}} = \overline{\mathbf{s}}(\boldsymbol{\theta}; \tilde{\mathbf{x}}) + \mathbf{z}_{\textrm{s}}$. Here, $\mathbf{r}_{\textrm{s}}  \!=\! [r_{\textrm{s}}[0], \cdots, r_{\textrm{s}}[N_{\textrm{c}}\!-\!1]]^{\textrm{T}} \! \in \! \mathbb{C}^{N_{\textrm{c}} \times 1}$ is the observation vector, and $\overline{\mathbf{s}}(\boldsymbol{\theta} ;\tilde{\mathbf{x}}) \! =\! [\overline{s}[0],  \cdots, \overline{s}[N_{\textrm{c}}\!-\!1]]^{\textrm{T}} \! \in \! \mathbb{C}^{N_{\textrm{c}} \times 1} $ denotes the noise-free signal vector in \eqref{echo_signal}, $\mathbf{z}_{\textrm{s}}  \! =\! [z_{\textrm{s}}[0], \cdots, z_{\textrm{s}}[N_{\textrm{c}}\!-\!1]]^{\textrm{T}}\! \sim\! \mathcal{CN}(\mathbf{0},\sigma_{\textrm{s}}^2 \mathbf{I}_{N_{\textrm{c}}}) $ denotes the AWGN vector. For simplicity, the dependence of $\overline{s}[n]$ on $\boldsymbol{\theta}$ and $\tilde{\mathbf{x}}$ is suppressed below.  Accordingly, the log-likelihood function is
	\begin{equation} 
		\label{LLF}
		\color{black}
		\!\!\log p(\mathbf{r}_{\textrm{s}}|\boldsymbol{\theta}, \tilde{\mathbf{x}}) = -\frac{1}{\sigma_{\textrm{s}}^2} \left[ \mathbf{r}_{\textrm{s}} - \overline{\mathbf{s}} (\boldsymbol{\theta}; \tilde{\mathbf{x}}) \right]^{\textrm{H}} \left[\mathbf{r}_{\textrm{s}} - \overline{\mathbf{s}} (\boldsymbol{\theta}; \tilde{\mathbf{x}})\right] \!-\! C_{\textrm{s}},
	\end{equation}
	where $C_{\textrm{s}}\! =\! N_{\textrm{c}} \log(\pi \sigma_{\textrm{s}}^2)$ is independent of $\boldsymbol{\theta}$. Let $\mathbf F_{\textrm{c}} (\boldsymbol{\theta} \!\mid\! \tilde{\mathbf{x}})$ denote the FIM conditioned on the specific transmit block. Its $(i,j)$th entry is
	\begin{equation}
		\color{black}
		\label{FIM_1} 
		{F}_{\textrm{c}}[i,j]=\frac{2}{\sigma_{\textrm{s}}^2} \Re \left\{ \sum\nolimits_{n=0}^{N_{\textrm{c}}-1} \left( \frac{\partial\overline{s}[n]} {\partial\theta[i]} \right)^{*} \left( \frac{\partial\overline{s}[n]} {\partial\theta[j]} \right) \right\},
	\end{equation}
	where $\theta[i]$ denotes the $i$th element of the parameter vector $\boldsymbol{\theta}$.  To characterize the sensing information without reference to a particular realization of the random data symbols, we adopt the data-averaged FIM, obtained by averaging the block-conditioned FIM over $\mathbf{x}_{\textrm{d}}$ while holding the pilot vector $\mathbf{x}_{\textrm{p}}$ and the precoder $\mathbf{w}$ fixed: ${\mathbf{F}}(\boldsymbol{\theta}) \triangleq \mathbb{E}_{\mathbf{x}_{\textrm{d}}} \{ \mathbf{F}_{\textrm{c}} (\boldsymbol{\theta} \!\mid\! \tilde{\mathbf{x}})\}$. The corresponding CRB is obtained from $\mathbf F^{-1}(\boldsymbol{\theta})$, which generally differs from $\mathbb E\{\mathbf F_{\textrm c}^{-1}(\boldsymbol{\theta} \!\mid\! \tilde{\mathbf{x}})\}$. This treatment is consistent with \cite{Zhang_jsac}, where random data symbols enter the approximate FIM through their average chirp-subcarrier powers.
	
	To facilitate subsequent analysis and optimization, define $p_m\triangleq \mathbb E_{\mathbf x_{\textrm d}}\{|x[m]|^2\} =|x_{\textrm p}[m]|^2+\sigma_{\textrm d}^2$ and $\rho_m\triangleq |w_m|^2p_m$. Accordingly, $\boldsymbol{\rho} =[\rho_0,\cdots,\rho_{N_{\textrm{c}}-1}]^{\textrm{T}}$ represents the average effective transmit power allocation vector across the chirp-subcarriers and serves as the deterministic design variable. Averaging \eqref{FIM_1} yields an exact decomposition into same-chirp-subcarrier and residual inter-chirp-subcarrier contributions, as detailed in Appendix~A. Under the adopted cross-term-suppression approximation, the latter contributions are neglected, yielding the tractable expression in Proposition~\ref{proposition1}.
	\begin{proposition}
		\label{proposition1}
		For an AFDM-ISAC system with waveform parameter $c_1$ and transmit power allocation vector $\boldsymbol{\rho}$, the adopted cross-term-suppression approximation yields the following approximation to the data-averaged FIM for joint delay-Doppler estimation
		\begin{equation} 
			\color{black}
			\label{FIM_Omega_Form}
			\mathbf{F}(\boldsymbol{\theta}) \ {\color{black}\approx} \ \chi \cdot \begin{bmatrix} 
				\Omega_{\tau\tau}(c_1, \boldsymbol{\rho} ) & -\Omega_{\tau\nu}(c_1, \boldsymbol{\rho} ) \\
				-\Omega_{\tau\nu}(c_1, \boldsymbol{\rho} ) & \Omega_{\nu\nu}(\boldsymbol{\rho} )
			\end{bmatrix},
		\end{equation}
		where $\chi = {8\pi^2}/{\sigma_{\textrm{\rm s}}^2 N_{\textrm{\rm c}}}$, and
		\begin{equation} 
			\Omega_{\tau\tau}(c_1, \boldsymbol{\rho} ) \!=\! \sum\nolimits_{m=0}^{N_{\textrm{\rm c}}-1} \eta_m \rho_m \sum\nolimits_{n=0}^{N_{\textrm{\rm c}}-1} \mathcal{F}_m^2(c_1, n \!-\! {\tau_o}), 
			\label{fim1}
		\end{equation}
		\begin{equation} 
			\Omega_{\nu\nu}(\boldsymbol{\rho})  \!=\! \sum\nolimits_{m=0}^{N_{\textrm{\rm c}}-1} \eta_m \rho_m \sum\nolimits_{n=0}^{N_{\textrm{\rm c}}-1}  \frac{n^2}{N^2_{\textrm{\rm c}}},
			\label{fim2} 
		\end{equation}
		\begin{equation} 
			\!\!\!\Omega_{\tau\nu}(c_1, \boldsymbol{\rho}) \!=\!\! \sum\nolimits_{m=0}^{N_{\textrm{\rm c}}-1} \eta_m \rho_m \sum\nolimits_{n=0}^{N_{\textrm{\rm c}}-1} \! \frac{n}{N_{\textrm{\rm c}}}{\mathcal{F}_m(c_1, n \!- \! {\tau_o})}, \label{fim3}
		\end{equation}where $\mathcal{F}_m(c_1, x)\triangleq \left( 2c_1 x + \frac{m}{N_{\textrm{\rm c}}} \right) - \left\lfloor 2c_1 x + \frac{m}{N_{\textrm{\rm c}}} \right\rfloor$ denotes the instantaneous-frequency residue function.
	\end{proposition}
	
	\begin{proof}
		See Appendix~\ref{ApA}.
	\end{proof}
	
	As detailed in Appendix~\ref{ApA}, the exact data-averaged FIM contains both same-subcarrier and cross-subcarrier contributions. The approximation in Proposition~\ref{proposition1} neglects the residual cross-subcarrier contributions when their coherent accumulation is sufficiently suppressed by the oscillatory phase differences, consistent with existing FIM analyses of AFDM sensing~\cite{Zhang_jsac}. The corresponding approximate CRBs are
	\begin{align} 
		\text{CRB}(\tau_o) & \ {\color{black}\approx} \ \frac{1}{\chi} \cdot \frac{\Omega_{\nu\nu}(\boldsymbol{\rho})}{{\Omega_{\tau\tau}(c_1, \boldsymbol{\rho})\Omega_{\nu\nu}(\boldsymbol{\rho}) - \Omega_{\tau\nu}^2(c_1, \boldsymbol{\rho})}},   \label{CRB_tau} \\
		\text{CRB}(\nu_o) & \ {\color{black}\approx} \ \frac{1}{\chi} \cdot \frac{\Omega_{\tau\tau}(c_1, \boldsymbol{\rho})}{\Omega_{\tau\tau}(c_1, \boldsymbol{\rho})\Omega_{\nu\nu}(\boldsymbol{\rho}) - \Omega_{\tau\nu}^2(c_1, \boldsymbol{\rho})}.   \label{CRB_nu}
	\end{align}
	To provide a time-frequency moment interpretation of the approximate FIM, we define the aggregate effective received energy in an AFDM symbol as $E_{\textrm{eff}} \triangleq \sum_{m=0}^{N_{\textrm{c}}-1}\eta_m\rho_m$, and the normalized energy weights as $q_{m,n} \!\triangleq\! \eta_m\rho_m/(N_{\textrm{c}}E_{\textrm{eff}})$, which satisfy $\sum_{m}\sum_{n} q_{m,n} \!=\! 1$. Let $f_{m,n}  \!\triangleq\! \mathcal{F}_m(c_1,n \!-\!\tau_o)$ and $\tilde{t}_n  \!\triangleq\! n/N_{\textrm{c}}$ represent the normalized instantaneous frequency and time, respectively. The sensing quantities in \eqref{fim1}-\eqref{fim3} then admit the following time-frequency moment representation: 
	\begin{align} 
		M_{ff}
		&\triangleq \mathbb{E}_q[f^2]
		\!=\! \sum_{m=0}^{N_{\textrm{c}}-1} \sum_{n=0}^{N_{\textrm{c}}-1} q_{m,n}f_{m,n}^2
		\!=\! {\Omega_{\tau\tau}} / 	{N_{\textrm{c}}E_{\textrm{eff}}},\\
		M_{tt}
		&\triangleq \mathbb{E}_q[t^2]
		\!=\! \sum_{m=0}^{N_{\textrm{c}}-1} \sum_{n=0}^{N_{\textrm{c}}-1} q_{m,n}\tilde{t}_n^2
		\!=\! {\Omega_{\nu\nu}} / {N_{\textrm{c}}E_{\textrm{eff}}},\\
		M_{tf}
		&\triangleq \mathbb{E}_q[tf]
		\!=\! \sum_{m=0}^{N_{\textrm{c}}-1} \sum_{n=0}^{N_{\textrm{c}}-1} q_{m,n}\tilde{t}_nf_{m,n}
		\!=\! {\Omega_{\tau\nu}} / {N_{\textrm{c}}E_{\textrm{eff}}}.
	\end{align}
	Accordingly, the FIM in \eqref{FIM_Omega_Form} can be rewritten as
		\begin{equation} 
			\mathbf{F}(\boldsymbol{\theta}) \approx
			\frac{8\pi^2E_{\textrm{eff}}}{\sigma_{\textrm{s}}^2}
			\begin{bmatrix}
				M_{ff} & -M_{tf} \\
				-M_{tf} & M_{tt}
			\end{bmatrix}.
		\end{equation}
		Introducing the normalized coupling coefficient $\varrho_{tf} \!\triangleq\! M_{tf}/$ $\sqrt{M_{ff}M_{tt}}$, the corresponding 	CRBs are
		\begin{align}
			\textrm{CRB}(\tau_o) &\approx {\sigma_{\textrm{s}}^2}/[{8\pi^2E_{\textrm{eff}}M_{ff}(1-\varrho_{tf}^2)}], \\
			\textrm{CRB}(\nu_o) &\approx {\sigma_{\textrm{s}}^2}/[{8\pi^2E_{\textrm{eff}}M_{tt}(1-\varrho_{tf}^2)}].
		\end{align}
		Here, $E_{\textrm{eff}}$ sets the overall information scale, $M_{ff}$ and $M_{tt}$ represent the normalized frequency and time second moments, respectively, and $1/(1-\varrho_{tf}^{2})$ quantifies the multiplicative CRB penalty caused by delay-Doppler coupling.
		
		For fixed sensing-response weights $\{\eta_m\}_{m=0}^{N_{\textrm{c}}-1}$ and power allocation $\{\rho_m\}_{m=0}^{N_{\textrm{c}}-1}$, tuning the AFDM waveform parameter leaves $E_{\textrm{eff}}$ unchanged. Moreover, $M_{tt}$ is determined solely by the observation interval and is therefore independent of the waveform parameter. Hence, the AFDM chirp parameter $c_1$ affects the delay CRB through both $M_{ff}$ and the coupling penalty, whereas its effect on the Doppler CRB arises only through the coupling penalty.  Thus, the waveform dependence of local CRBs in AFDM sensing is governed by the variations in $M_{ff}$ and $M_{tf}$ induced by $c_1$.
	
	{\color{black}
		Building on the above CRB interpretation, we further examine the sample-wise phase sensitivity to reveal the physical origin of the waveform dependence. Consider the noise-free echo component associated with the $m$th chirp-subcarrier:
		\begin{equation} 
			\!\!\bar{s}_m[n] \!=\! {\beta_m \tilde{{x}}[m]}/\!{\sqrt{N_{\textrm{c}}}} \!\times\! e^{j2\pi \left[ g_m(nT_{\textrm{s}} - \tau_{o} T_{\textrm{s}}) + c_2 m^2 +\nu_{o} \frac{n}{N_{\textrm{c}}} \right]}.\!
		\end{equation}
		Away from isolated spectrum-wrapping points, its phase sensitivities to the normalized delay and Doppler parameters satisfy ${\partial \angle \bar{s}_m[n]} / {\partial \tau_o} \!=\! -2\pi \mathcal{F}_m(c_1,n-\tau_o)$ and ${\partial \angle \bar{s}_m[n]}/{\partial \nu_o} \!= \! 2\pi{n}/{N_{\textrm{c}}}$. Hence, $\mathcal{F}_m(c_1,n-\tau_o)$ determines the local 	delay-induced phase sensitivity of the $m$th chirp-subcarrier at the $n$th sample, whereas $n/N_{\textrm{c}}$ determines the corresponding Doppler-induced sensitivity. Accordingly, $\Omega_{\tau\tau}$ and $\Omega_{\nu\nu}$ capture the weighted accumulation of the squared normalized delay and Doppler sensitivities, respectively, while $\Omega_{\tau\nu}$ characterizes their weighted overlap across the received samples.
		
		\begin{figure}[!t]
			\centering
			\includegraphics[width=0.95\linewidth, keepaspectratio]{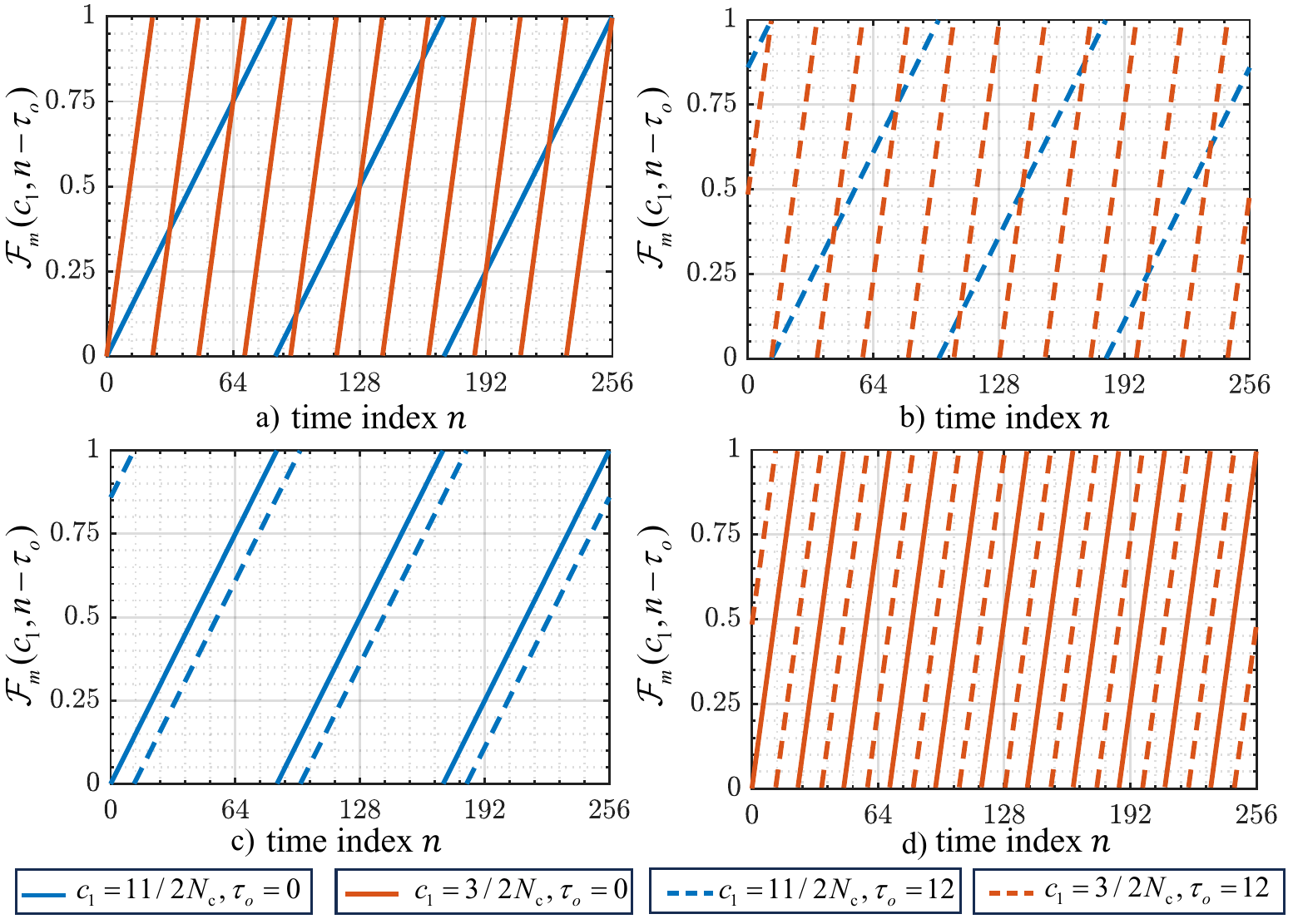}	
			\vspace*{-3mm}
			\caption{Normalized instantaneous-frequency residue $\mathcal{F}_m(c_1,n-\tau_o)$ versus the discrete-time index $n$ for $m=0$, with $c_1\in\{3/(2N_{\textrm{c}}),\,11/(2N_{\textrm{c}})\}$ and $\tau_o\in\{0,12\}$.}
			\label{residue_function} 
			\vspace*{-5mm}
		\end{figure} 
		
		This phase-sensitivity interpretation also clarifies the distinction between OFDM and AFDM. For conventional OFDM, i.e., $c_1=0$, each subcarrier has a fixed frequency, and the relevant phase term can be decomposed as $e^{j2\pi\frac{m}{N_{\textrm{c}}}(n-\tau_o)} = e^{-j2\pi\frac{m}{N_{\textrm{c}}}\tau_o} e^{j2\pi\frac{m}{N_{\textrm{c}}}n}$. Hence, the target delay introduces a constant phase offset $-2\pi(m/N_{\textrm{c}})\tau_o$ on the $m$th subcarrier, whose delay sensitivity is identical across its time samples. Delay information is therefore encoded primarily through the phase differences across OFDM subcarriers, while the delay-induced phase sensitivity within each subcarrier cannot be reshaped over time.	 In contrast, an AFDM chirp-subcarrier follows a time-varying frequency trajectory and wraps around the system bandwidth. Consequently, its delay-induced phase sensitivity varies across time samples, as illustrated in Fig.~\ref{residue_function}. Tuning the waveform parameter $c_1$ changes how rapidly this sensitivity varies and where the spectrum wrapping occurs, whereas the Doppler-induced phase sensitivity remains $2\pi n/N_{\textrm{c}}$ and is independent of $c_1$. Hence, waveform tuning reshapes both the strength and the sample-wise pattern of the delay sensitivity relative to the Doppler sensitivity. In \eqref{fim1}--\eqref{fim3}, this effect is reflected through changes in $\Omega_{\tau\tau}$ and $\Omega_{\tau\nu}$, and consequently in the effective delay-information term $\Omega_{\tau\tau} \!-\! \Omega_{\tau\nu}^{2}/\Omega_{\nu\nu}$. This provides a concrete mechanism through which AFDM waveform flexibility can potentially translate into sensing gains.}
	
	\textcolor{black}{However, these sample-wise variations do not necessarily translate into appreciable improvements in the aggregate CRBs, since their contributions are accumulated over all time samples and chirp-subcarriers, and may partially average out under uniform power allocation strategies. Assessing whether the waveform-dependent components remain significant after this aggregation is nontrivial, because the} floor operation $\lfloor\cdot\rfloor$ in $\mathcal{F}_m(c_1,n-\tau_o)$ introduces discontinuities and renders the resulting CRB expressions generally non-convex with respect to $c_1$. This motivates the asymptotic decomposition developed next.
	
	\subsection{Asymptotic Analysis and Invariance Trap}
	\label{S3-2}
	
	 To characterize the role of the chirp parameter $c_1$ without directly optimizing the piecewise-defined and generally non-convex CRBs in \eqref{CRB_tau}-\eqref{CRB_nu}, we analyze the corresponding FIM entries. In particular, Proposition~\ref{proposition1} shows that the Doppler sensitivity $\Omega_{\nu\nu}(\boldsymbol{\rho})$ is independent of $c_1$, whereas the delay sensitivity $\Omega_{\tau\tau}(c_1, \boldsymbol{\rho})$ and the delay-Doppler coupling $\Omega_{\tau\nu}(c_1, \boldsymbol{\rho})$ depend explicitly on $c_1$. The following decomposition separates the waveform-independent baseline terms from the waveform-dependent fluctuation terms, providing a tractable basis for characterizing their finite-size and asymptotic behavior.
	{\color{black}
		\begin{proposition}
			\label{proposition2}
			For any finite number of chirp-subcarriers $N_{\textrm{\rm c}}$, the FIM sensitivity terms in Proposition~\ref{proposition1} admit the following exact decomposition:
			\begin{equation} 
				\hspace*{-2mm}\Omega_{\tau\tau}(c_1,\boldsymbol{\rho}) \!=\!  \frac{N_{\textrm{\rm c}}}{3} \sum\nolimits_{m=0}^{N_{\textrm{\rm c}}-1}\eta_m\rho_m+  \sum\nolimits_{m=0}^{N_{\textrm{\rm c}}-1} \eta_m\rho_m\Delta_m(c_1), \label{finite_exact_tt}
			\end{equation}
			\begin{equation}
				\hspace*{-2mm}\Omega_{\tau\nu}(c_1,\boldsymbol{\rho}) \!=\!{ \frac{N_{\textrm{\rm c}}\!-\!1}{4} \sum\nolimits_{m=0}^{N_{\textrm{\rm c}} \!-\! 1}\eta_m\rho_m } \!+\! { \sum\nolimits_{m=0}^{N_{\textrm{\rm c}}-1} \eta_m\rho_m\Xi_m(c_1)}, \label{finite_exact_tn}
			\end{equation}
			\begin{equation}
				\hspace*{-2mm} \Omega_{\nu\nu}(\boldsymbol{\rho}) = { \frac{(N_{\textrm{c}}-1)(2N_{\textrm{\rm c}}-1)} {6N_{\textrm{c}}} \sum\nolimits_{m=0}^{N_{\textrm{c}}-1}\eta_m\rho_m }. \label{finite_exact_nn}
			\end{equation}
			The waveform-dependent delay-sensitivity fluctuation $\Delta_m(c_1)$ and the delay-Doppler coupling fluctuation $\Xi_m(c_1)$ are defined in terms of the first and second Bernoulli polynomials, $B_1(x)= x - 1/2$ and $B_2(x) = x^2 - x + 1/6$, as
			\begin{align} 
				\Delta_m(c_1) &\triangleq \sum\nolimits_{n=0}^{N_{\textrm{\rm c}}-1} \left[ B_1\!\left(\left\langle\psi_{m,n}\right\rangle\right) + B_2\!\left(\left\langle\psi_{m,n}\right\rangle\right) \right],	\\
				\Xi_m(c_1) &\triangleq \sum\nolimits_{n=0}^{N_{\textrm{\rm c}}-1} B_1\!\left(\left\langle\psi_{m,n}\right\rangle\right) \frac{n}{N_{\textrm{\rm c}}},
			\end{align}
			where $\psi_{m,n} \triangleq 2c_1(n - {\tau_o}) + m/N_{\textrm{\rm c}}$ denotes the unwrapped normalized instantaneous-frequency argument, and $\langle x\rangle\triangleq x-\lfloor x\rfloor$ denotes the fractional part.
	\end{proposition}}
	\begin{proof}
		See Appendix~\ref{ApB}.
	\end{proof}
	
	\begin{figure}[!t]
		\centering
		\includegraphics[width=0.99\linewidth, keepaspectratio]{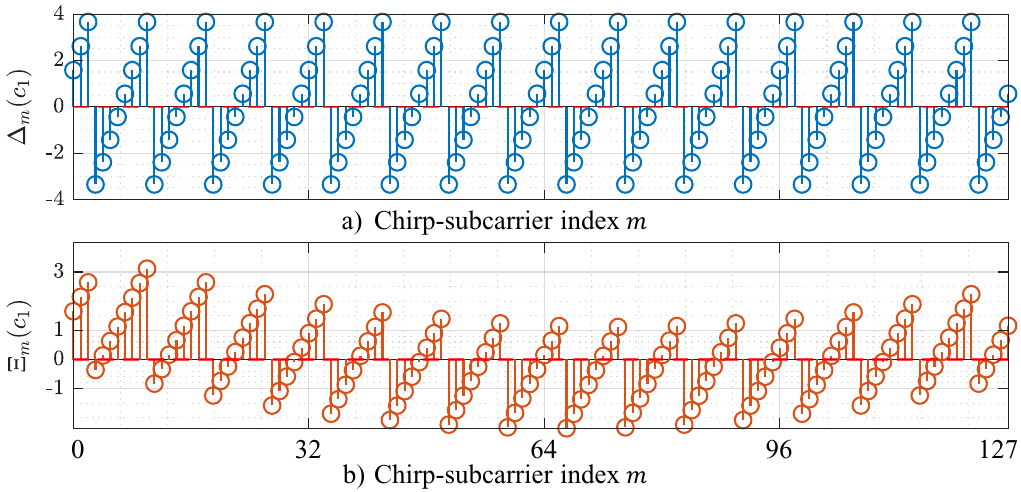}	
		\vspace*{-5mm}
		\caption{Waveform-dependent fluctuations across chirp-subcarriers: (a) delay-sensitivity fluctuation $\Delta_m(c_1)$ and (b) delay-Doppler coupling fluctuation $\Xi_m(c_1)$.}
		\label{fig_Fluctuations} 
		\vspace*{-5mm}
	\end{figure} 
	
	For the subsequent asymptotic analysis, replacing the finite-size coefficients $(N_{\textrm{c}}-1)/4$ and $(N_{\textrm{c}}-1)(2N_{\textrm{c}}-1)/(6N_{\textrm{c}})$ with $N_{\textrm{c}}/4$ and $N_{\textrm{c}}/3$, respectively, incurs relative errors, measured with respect to the exact coefficients, of $\epsilon_{\tau\nu}^{\textrm{sta}} =1/(N_{\textrm{c}}-1)$ and $\epsilon_{\nu\nu}^{\textrm{sta}} = (3N_{\textrm{c}}-1)/(2N_{\textrm{c}}^2-3N_{\textrm{c}}+1)$. Both errors scale as $\mathcal{O}(N_{\textrm{c}}^{-1})$.
		
	Proposition~\ref{proposition2} decomposes the delay-sensitivity and delay-Doppler coupling terms into waveform-independent baseline terms and waveform-dependent fluctuations, while the Doppler-sensitivity term is entirely waveform-independent. The coefficients of the baseline terms scale linearly with $N_{\textrm{c}}$, whereas the waveform dependence on $c_1$ enters through $\{\Delta_m(c_1)\}_{m=0}^{N_{\textrm{c}}-1}$ and $\{\Xi_m(c_1)\}_{m=0}^{N_{\textrm{c}}-1}$. Hence, whether waveform tuning can materially affect the resulting CRBs depends on how these fluctuations accumulate after weighting and summation across chirp-subcarriers. To isolate their intrinsic accumulation behavior from the sensing-response and power weights, we first examine the unweighted sums $\sum_{m=0}^{N_{\textrm{c}}-1} \Delta_m(c_1)$ and $\sum_{m=0}^{N_{\textrm{c}}-1} \Xi_m(c_1)$. As illustrated in Fig.~\ref{fig_Fluctuations}, the individual fluctuation terms vary across chirp-subcarriers. We therefore characterize the asymptotic scaling of their aggregate sums and then examine how the sensing-response and power weights modify this scaling under uniform power allocation.
	
	\subsubsection{Asymptotic Behavior of Aggregate Fluctuations}
\begin{figure}[!t]
		\vspace*{-1mm}
		\centering
		\includegraphics[width=0.99\linewidth, keepaspectratio]{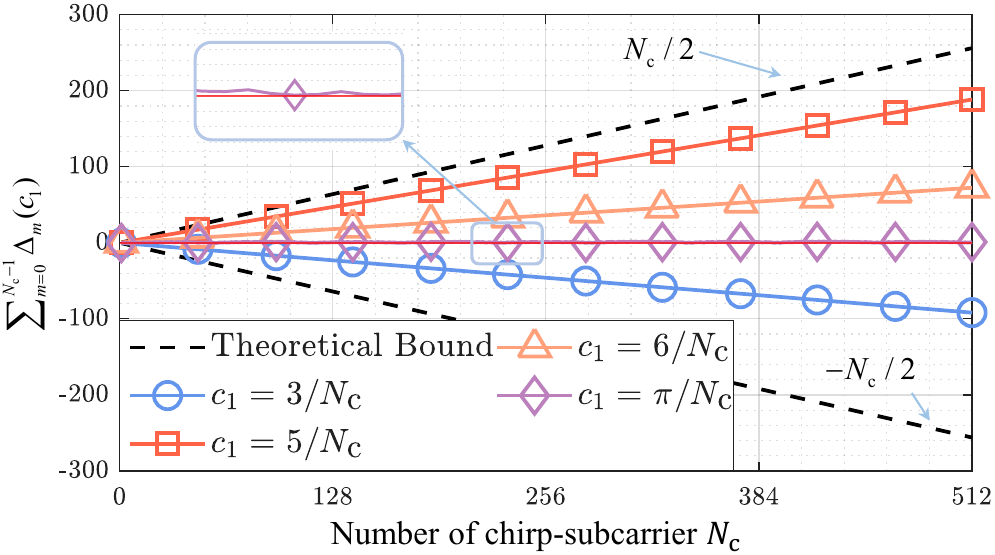}	
		\vspace*{-3mm}
		\caption{Scaling of the aggregate delay-sensitivity fluctuation $\sum_{m=0}^{N_{\textrm{c}}-1}\Delta_m(c_1)$ with the number of chirp-subcarriers $N_{\textrm{c}}$ for different chirp parameters $c_1$.}
		\label{fig:fluctuation_scaling} 
		\vspace*{-3mm}
	\end{figure}

	By substituting the definition of $\Delta_m(c_1)$ and exchanging the order of summation, the aggregate delay fluctuation expands as:
	\begin{equation} 
		\label{sum_delta}
		\hspace*{-3mm}\sum_{m=0}^{N_{\textrm{c}}-1} \!\!\Delta_m(c_1) \!=\!\!\! \sum_{n=0}^{N_{\textrm{c}}-1} \!\left[ \sum_{m=0}^{N_{\textrm{c}}-1} \!B_1\!\left(\langle \psi_{m,n} \rangle\right) \!\!+\!\!\! \sum_{m=0}^{N_{\textrm{c}}-1} \!B_2\!\left(\langle \psi_{m,n} \rangle\right) \right]\!.\!\!
	\end{equation}
	The inner sums over $m$ can be analytically simplified using Raabe's multiplication theorem for Bernoulli polynomials:
	\begin{equation} 
		\label{Raabe}
		\sum\nolimits_{m=0}^{N-1} B_k\left( \langle x + \frac{m}{N} \rangle \right) = N^{1-k} B_k(\langle Nx \rangle), \ N \ge 1,
	\end{equation}
	where $B_k(\langle x \rangle)$ is understood in the periodic Bernoulli form. Applying \eqref{Raabe} with $N=N_{\textrm{c}}$ yields the exact expressions
	\begin{equation} 
		\label{Delta_Exact}
		\sum_{m=0}^{N_{\textrm{c}}-1} \Delta_m(c_1)  \!=\!\! \sum_{n=0}^{N_{\textrm{c}}-1} \left[ B_1(\langle N_{\textrm{c}}\tilde{\phi}_n \rangle) \!+\!\! \frac{1}{N_{\textrm{c}}} B_2(\langle N_{\textrm{c}}\tilde{\phi}_n \rangle) \right],
	\end{equation}
	\begin{equation} 
		\label{Xi_Exact}
		\sum\nolimits_{m=0}^{N_{\textrm{c}}-1} \Xi_m(c_1) = \sum\nolimits_{n=0}^{N_{\textrm{c}}-1} \frac{n}{N_{\textrm{c}}} B_1(\langle N_{\textrm{c}}\tilde{\phi}_n \rangle), 
	\end{equation}
	where $\tilde{\phi}_n \!=\! 2c_1(n - \tau_o)$. Moreover, \eqref{Delta_Exact} and \eqref{Xi_Exact} show that the aggregate fluctuations are governed by the Bernoulli polynomials evaluated at the discrete sequence $\{\zeta_n\}_{n=0}^{N_{\textrm{c}}-1}$:
	\begin{equation} 
		\label{zeta_n}
		\zeta_n \!=\! \langle N_{\textrm{c}}\tilde{\phi}_n \rangle \!=\! \langle  2c_1N_{\textrm{c}}(n - \tau_o) \rangle, \ n = 0, \dots, N_{\textrm{c}}\!-\!1 .
	\end{equation}
	For the commonly adopted AFDM parameterization $c_1=k/(2N_{\textrm{c}})$ with a fixed integer $k$~\cite{Bemani_AFDM_ICCW}, the integrality of $k$ and $n$ gives $\zeta_n=\langle k(n-\tau_o)\rangle =\langle-k\tau_o\rangle \triangleq\zeta_o$, such that $\{\zeta_n\}_{n=0}^{N_{\textrm{c}}-1}$ is constant over $n$. Hence, the summands in \eqref{Delta_Exact} and \eqref{Xi_Exact} become independent of $n$, except for the factor $n/N_{\textrm{c}}$ in \eqref{Xi_Exact}, yielding
	\begin{align} 
		\label{Empirical_Mean_Exact}
		\lim_{N_{\textrm{c}} \to \infty} \frac{1}{N_{\textrm{c}}} \sum\nolimits_{m=0}^{N_{\textrm{c}}-1} \Delta_m(c_1) &= B_1(\zeta_o),\ c_1=k/(2N_{\textrm{c}})\\
		\label{Empirical_Mean_Exact_Xi}
		\lim_{N_{\textrm{c}} \to \infty} \frac{1}{N_{\textrm{c}}} \sum\nolimits_{m=0}^{N_{\textrm{c}}-1} \Xi_m(c_1) &= \frac{1}{2} B_1(\zeta_o), c_1=k/(2N_{\textrm{c}}).
	\end{align}
	Hence, the aggregate fluctuations may scale linearly with $N_{\textrm{c}}$, while their normalized sums remain bounded, as illustrated in Fig.~\ref{fig:fluctuation_scaling}. For an irrational normalized slope, e.g., $2c_1N_{\textrm{c}}=2\pi$, or equivalently $c_1=\pi/N_{\textrm{c}}$, the sequence $\{\zeta_n\}_{n=0}^{N_{\textrm{c}}-1}$ becomes asymptotically equidistributed over $[0,1)$, and the corresponding Bernoulli averages vanish.
	
	These results characterize the intrinsic unweighted accumulation of the waveform-dependent fluctuations. Whether their contribution remains negligible relative to the waveform-independent baseline terms after incorporating the sensing-response and power weights requires separate examination. We next investigate this behavior under uniform power allocation.
	
	\subsubsection{Invariance Trap under Uniform Transmit Power Allocation}
	
	We now incorporate the sensing-response and power weights, and consider the uniform transmit power allocation $\rho_m=P_{\textrm{total}}/N_{\textrm{c}}$ for all $m$. Let $\bar{\eta}_{N_{\textrm{c}}} \triangleq N_{\textrm{c}}^{-1} \sum_{m=0}^{N_{\textrm{c}}-1}\eta_m$ denote the empirical mean sensing-response strength, and assume $\bar{\eta}_{N_{\textrm{c}}}\to\bar{\eta}\in(0,\infty)$. Then, the waveform-dependent fluctuation terms $\sum\nolimits_{m=0}^{N_{\textrm{c}}-1} 	\eta_m\rho_m\Delta_m(c_1)$ and $\sum\nolimits_{m=0}^{N_{\textrm{c}}-1} 		\eta_m\rho_m\Xi_m(c_1)$ can be decomposed as
		\begin{equation} 
			\label{decomposed_1}
			\!\!\!\frac{P_{\textrm{total}}}{N_{\textrm{c}}}
			\Big[ \bar{\eta}_{N_{\textrm{c}}} 		\sum\nolimits_{m=0}^{N_{\textrm{c}}-1}\Delta_m(c_1)
			\!+\! \sum\nolimits_{m=0}^{N_{\textrm{c}}-1} (\eta_m \!-\! \bar{\eta}_{N_{\textrm{c}}})\Delta_m(c_1)\Big], \!
		\end{equation}
		\begin{equation} 
			\label{decomposed_2}
			\!\!\!\frac{P_{\textrm{total}}}{N_{\textrm{c}}}
			\Big[ \bar{\eta}_{N_{\textrm{c}}} 		\sum\nolimits_{m=0}^{N_{\textrm{c}}-1}\Xi_m(c_1)
			\!+\! \sum\nolimits_{m=0}^{N_{\textrm{c}}-1} (\eta_m \!-\! \bar{\eta}_{N_{\textrm{c}}})\Xi_m(c_1)\Big], \!
		\end{equation}
		where the first terms in \eqref{decomposed_1}-\eqref{decomposed_2} follow directly from the unweighted fluctuation analysis above. For a possibly non-flat sensing-response profile, we assume that chirp-subcarriers with stronger sensing responses do not become increasingly concentrated on the same favorable fluctuation patterns as $N_{\textrm{c}}$ grows, i.e.,
		\begin{equation} 
			{ | \sum\nolimits_{m=0}^{N_{\textrm{c}}-1} (\eta_m-\bar{\eta}_{N_{\textrm{c}}}) \Delta_m(c_1) | }/{ N_{\textrm{c}} \sum\nolimits_{m=0}^{N_{\textrm{c}}-1}\eta_m } \to 0,
		\end{equation}
		\begin{equation} 
			{ | \sum\nolimits_{m=0}^{N_{\textrm{c}}-1} (\eta_m-\bar{\eta}_{N_{\textrm{c}}}) \Xi_m(c_1) | }/{ N_{\textrm{c}} \sum\nolimits_{m=0}^{N_{\textrm{c}}-1}\eta_m } \to 0.
		\end{equation}
		These conditions still permit non-flat sensing-response profiles; they only exclude increasingly coherent alignment between the response variations and waveform-dependent fluctuations as $N_{\textrm{c}}$ grows.  Since the unweighted sums $\sum_{m=0}^{N_{\textrm{c}}-1} \Delta_m(c_1)$ and $\sum_{m=0}^{N_{\textrm{c}}-1}\Xi_m(c_1)$ are $\mathcal{O}(N_{\textrm{c}})$, the decompositions in \eqref{decomposed_1}-\eqref{decomposed_2}, together with the above conditions, yield
		\begin{equation} 
			{ | \sum\nolimits_{m=0}^{N_{\textrm{c}}-1} \eta_m \Delta_m(c_1)| }/{ N_{\textrm{c}} \sum\nolimits_{m=0}^{N_{\textrm{c}}-1} \eta_m } \to 0,
		\end{equation}
		\begin{equation} 
			{ | \sum\nolimits_{m=0}^{N_{\textrm{c}}-1} \eta_m \Xi_m(c_1)| }/{ N_{\textrm{c}} \sum\nolimits_{m=0}^{N_{\textrm{c}}-1} \eta_m } \to 0,
		\end{equation}
		Consequently, under uniform power allocation,
		\begin{equation} 
			\label{trap_1}
			{|\sum\nolimits_{m=0}^{N_{\textrm{c}}-1}\eta_m\rho_m\Delta_m(c_1)|} /{\frac{N_{\textrm{c}}}{3} \sum\nolimits_{m=0}^{N_{\textrm{c}}-1}\eta_m\rho_m} \to 0,
		\end{equation}
		\begin{equation} 
			\label{trap_2}
			{|\sum\nolimits_{m=0}^{N_{\textrm{c}}-1}\eta_m\rho_m \Xi_m(c_1)|} /{\frac{N_{\textrm{c}} \!-\! 1}{4} \sum\nolimits_{m=0}^{N_{\textrm{c}}-1}\eta_m\rho_m} \to 0,
		\end{equation}
		For the flat sensing-response profile, i.e., $\eta_m=\eta$ for all $m$, the response-variation terms vanish identically, so both conditions are automatically satisfied. These conditions therefore extend this asymptotic argument to non-flat sensing-response profiles without requiring response uniformity.
		
		Equations~\eqref{trap_1}-\eqref{trap_2} reveal an AFDM-specific asymptotic design limitation: under uniform transmit power allocation, the waveform-dependent terms in the FIM become asymptotically negligible relative to the waveform-independent baseline terms as $N_{\textrm{c}}$ increases. Hence, although tuning $c_1$ changes the fine-grained structure of the FIM, it does not affect the leading-order sensing information, rendering the resulting local CRBs asymptotically insensitive to waveform tuning. We refer to this behavior as the \emph{Invariance Trap}.
		
		To provide physical intuition for the \emph{Invariance Trap}, recall that $c_1$ reshapes the time-frequency trajectories of the AFDM chirp-subcarriers, and thereby redistributes their delay-Doppler sensing sensitivities. These waveform-induced sensing variations are generally nonuniform across chirp-subcarriers. Under uniform transmit power allocation, all chirp-subcarriers receive equal power, so chirp-subcarriers with stronger waveform-dependent sensing contributions cannot be selectively emphasized. Consequently, the waveform-dependent fluctuations are largely averaged out across the chirp-subcarrier set, whereas the waveform-independent baseline continues to accumulate. As $N_{\textrm{c}}$ increases, the aggregate sensing information is increasingly dominated by the waveform-independent baseline, leaving only marginal sensing gains from waveform tuning.
	
	\section{Waveform-Aware Power Allocation: Sparsity Dilemma and Pareto-Based Design}
	\label{S4}
	
	\textcolor{black}{The preceding analysis reveals that waveform parameter tuning alone yields only marginal sensing gains under uniform power allocation. In this section, we further investigate how transmit power allocation can exploit waveform-dependent sensing contributions across chirp-subcarriers. }
	
	\textcolor{black}{Specifically, we formulate a sensing-oriented power allocation problem under a total transmit-power constraint. We demonstrate that solving this problem can yield an extreme-point solution that concentrates all available power on a single chirp-subcarrier. Although optimal for the adopted local CRB-based sensing objective, such an allocation sacrifices multicarrier diversity and  retains pronounced periodic delay-Doppler ambiguities. We refer to this mismatch between local estimation  optimality and global ambiguity robustness as the CRB-induced \textit{Sparsity Dilemma}.} 
	
	\textcolor{black}{Then, we develop a waveform-aware Pareto-based power allocation framework to balance sensing and communication objectives. The framework allocates more power to chirp-subcarriers with stronger waveform-dependent sensing contributions, while the communication objective balances this sensing-driven emphasis. The resulting power allocation  translates the waveform flexibility of AFDM into effective sensing gains while maintaining communication performance.}

	\subsection{Sensing-Oriented Power Allocation and Sparsity Dilemma}
	\label{s4-1}
	
	For a fixed waveform configuration, we first consider a purely sensing-oriented design under a total power budget $P_{\textrm{total}}$. Specifically, we adopt the D-optimality criterion, which minimizes the volume of the local estimation-uncertainty ellipsoid by maximizing the determinant of the FIM. Based on the approximate FIM in Proposition~\ref{proposition1}, the D-optimality metric is approximated as:
	\begin{equation} 
		\label{obj_compact}
		\widehat{\mathcal{J}}_{\text{D}}(c_1, \boldsymbol{\rho}) \triangleq \chi^2 [ \underbrace{\Omega_{\nu\nu}(\boldsymbol{\rho})}_{\text{Doppler Gain}} \cdot \underbrace{\Omega_{\tau\tau}(c_1, \boldsymbol{\rho})}_{\text{Delay Gain}} - \underbrace{\Omega_{\tau\nu}^2(c_1, \boldsymbol{\rho})}_{\text{Coupling Penalty}}].
	\end{equation}
	
	To further obtain a tractable optimization form, we isolate the role of the power allocation vector $\boldsymbol{\rho}$.	Specifically, we collect the sensing-response and waveform parameter effects into three signature vectors and define $v_{\tau\tau}[m]$, $v_{\nu\nu}[m]$, and $v_{\tau\nu}[m]$ as the $m$th elements of the delay, Doppler, and cross-coupling signatures, respectively:  $v_{\tau\tau}[m] \!=\!\! \sum_{n=0}^{N_{\textrm{c}}-1} \eta_m \mathcal{F}_m^2(c_1, n \!- \! {\tau_o})$, $v_{\nu\nu}[m] \!=\!\! \sum_{n=0}^{N_{\textrm{c}}-1} \eta_m (\frac{n}{N_{\textrm{c}}})^2$, and $v_{\tau\nu}[m] \!=\! \sum_{n=0}^{N_{\textrm{c}}-1} \eta_m \frac{n}{N_{\textrm{c}}}\mathcal{F}_m(c_1, n \!-\! {\tau_o})$. By stacking these coefficients into vectors $\mathbf{v}_{\tau\tau}(c_1), \mathbf{v}_{\nu\nu}, \mathbf{v}_{\tau\nu}(c_1) \in \mathbb{R}^{N_{\textrm{c}}\times 1}$, the sensitivity terms reduce to linear forms: $\Omega_{\tau\tau}(c_1, \boldsymbol{\rho}) \!=\! \mathbf{v}_{\tau\tau}^{\textrm{T}}(c_1) \boldsymbol{\rho}$, $\Omega_{\nu\nu}(\boldsymbol{\rho}) \!\!=\! \mathbf{v}_{\nu\nu}^{\textrm{T}} \boldsymbol{\rho}$, and $\Omega_{\tau\nu}(c_1, \boldsymbol{\rho}) \!=\! \mathbf{v}_{\tau\nu}^{\textrm{T}}(c_1) \boldsymbol{\rho}$.
	
	Since $\chi^2$ is positive and independent of $\boldsymbol{\rho}$, maximizing the approximate D-optimality metric is equivalent to maximizing the following quadratic objective over the power simplex:
	\begin{subequations} 
		\label{Prob:D_Opt_Refined}
		\begin{align}
			\max_{\boldsymbol{\rho}} \quad & \left( \mathbf{v}_{\nu\nu}^{\textrm{T}} \boldsymbol{\rho} \right) \left[ \mathbf{v}_{\tau\tau}^{\textrm{T}}(c_1) \boldsymbol{\rho} \right] - \left[ \mathbf{v}_{\tau\nu}^{\textrm{T}}(c_1) \boldsymbol{\rho} \right]^2 ,\label{obj_expanded} \\
			\textrm{s.t.} \quad & \mathbf{1}_{N_{\textrm{c}}}^{\textrm{T}}\boldsymbol{\rho} = P_{\textrm{total}}, \quad \boldsymbol{\rho} \succeq \mathbf{0}_{N_{\textrm{c}}}.
		\end{align}
	\end{subequations}
	Moreover, the reduced D-optimality metric can be expressed as ${\mathcal{J}}_{\textrm D}(c_1,\boldsymbol{\rho}) 	=\boldsymbol{\rho}^{\textrm{T}}\mathbf Q(c_1)\boldsymbol{\rho}$, where
		\begin{equation} 
			\label{Q_definition}
			\!\!\!\mathbf{Q}(c_1) \!\triangleq\! \frac{1}{2} \left( \mathbf{v}_{\nu\nu} \mathbf{v}_{\tau\tau}^{\textrm{T}}(c_1) \!+\! \mathbf{v}_{\tau\tau}(c_1) \mathbf{v}_{\nu\nu}^{\textrm{T}} \right) \!-\! \mathbf{v}_{\tau\nu}(c_1) \mathbf{v}_{\tau\nu}^{\textrm{T}}(c_1).\!
	\end{equation}
	This quadratic representation leads to a simple condition for the existence of a globally optimal extreme-point allocation, as stated in Proposition~\ref{proposition3}. 
	
\begin{figure}[!t]
		\centering
		\includegraphics[width=0.99\linewidth, keepaspectratio]{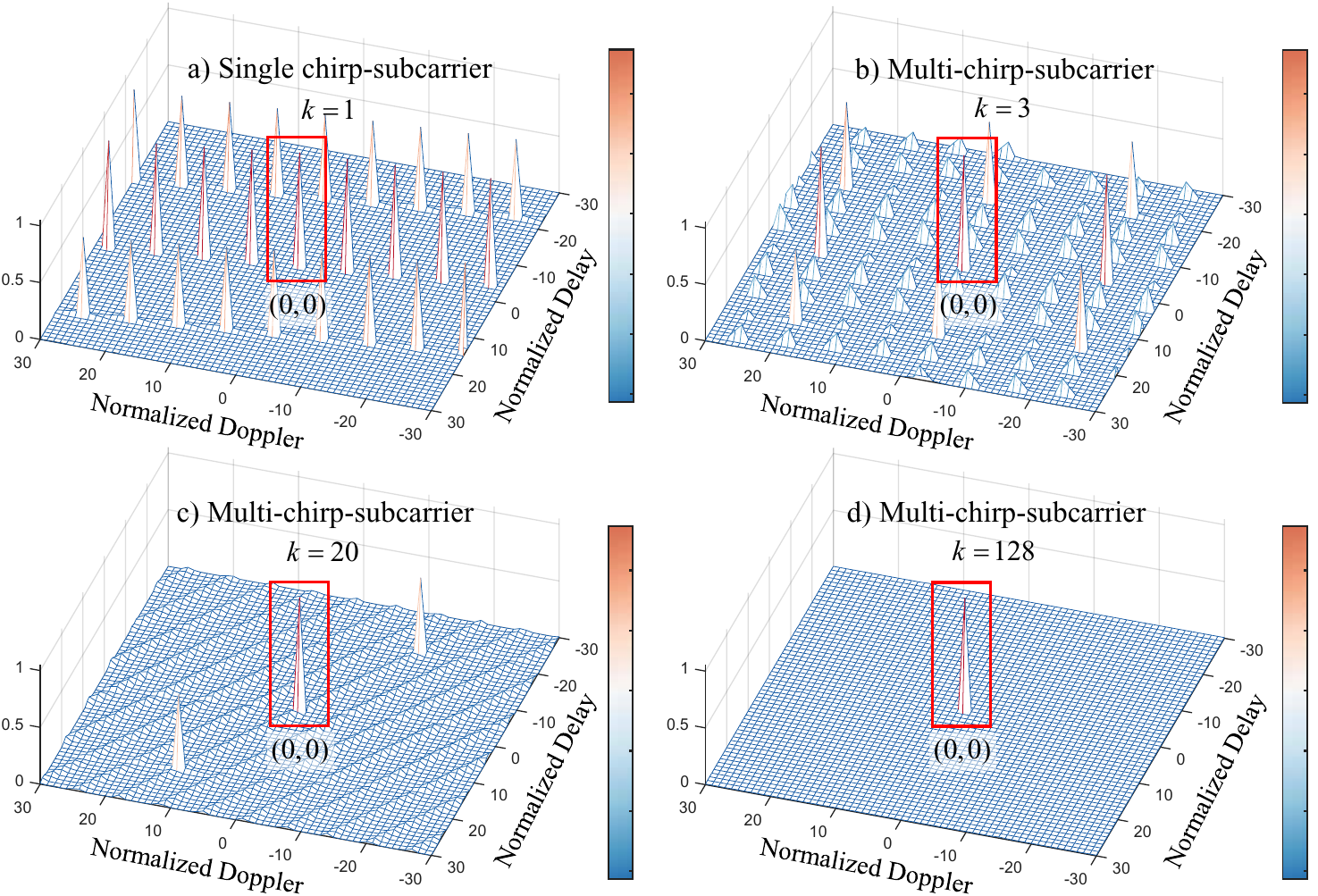}	
		\caption{Normalized average ambiguity power $\overline{\mathcal{A}}(\tau,\nu)$ for $k\in\{1,3,20,128\}$ active chirp-subcarriers, with $N_{\textrm{c}}=128$ and fixed total average transmit power and pilot-to-data power ratio.}
		\label{AF} 
		\vspace*{-2mm}
	\end{figure}

	{\color{black}
	\begin{proposition}
		\label{proposition3}
		For a fixed AFDM waveform configuration and sensing-response profile, define the normalized power allocation as $\mathbf{u} \triangleq \boldsymbol{\rho}/P_{\textrm{\rm total}}$, where $u_m \geq 0$ and $\sum_{m=0}^{N_{\textrm{\rm c}}-1} u_m=1$. The reduced D-optimality objective admits the decomposition
		\begin{equation}
			{\boldsymbol{\rho}^{\textrm{\rm T}}\mathbf Q(c_1)\boldsymbol{\rho}}/{P_{\textrm{\rm total}}^2}= \sum\nolimits_{i=0}^{N_{\textrm{\rm c}}-1} \sum\nolimits_{j=0}^{N_{\textrm{\rm c}}-1} u_i u_j Q[i,j].
		\end{equation}
		Here, the diagonal entry $G_m\triangleq Q[m,m] 			=v_{\nu\nu}[m]v_{\tau\tau}[m]-v_{\tau\nu}^2[m]$ represents the individual sensing score of the $m$th chirp-subcarrier, whereas $Q[i,j]$, $i\neq j$, characterizes the sensing interaction between the $i$th and $j$th chirp-subcarriers. Consequently, 
		\begin{equation}
			\boldsymbol{\rho}^{\textrm{\rm T}}\mathbf Q(c_1)\boldsymbol{\rho} \leq P_{\textrm{\rm total}}^2\max_{i,j}Q[i,j].
		\end{equation} 
		If the largest entry of $\mathbf Q(c_1)$ is attained on its diagonal, i.e., $\max_mG_m\geq\max_{i\neq j}Q[i,j]$, then, for any $m^\star\in\arg\max_mG_m$, the extreme-point allocation $\boldsymbol{\rho}^\star =P_{\textrm{\rm total}}\mathbf e_{m^\star}$ is a globally optimal solution of the reduced D-optimality objective. If the inequality is strict and $m^\star$ is unique, this extreme-point allocation is the unique globally optimal solution.
	\end{proposition}
	\begin{proof}
		See Appendix \ref{ApC}.
	\end{proof}
	Pronounced variations in the sensing responses across chirp-subcarriers favor the sufficient condition in Proposition~\ref{proposition3}. Specifically, the individual sensing score $G_m$ scales with $\eta_m^2$, whereas the interaction between two chirp-subcarriers scales with $\eta_i\eta_j$. Hence, when one chirp-subcarrier exhibits a substantially stronger sensing response and the waveform-dependent sensitivity factors remain comparable in magnitude, its individual score can dominate the cross-chirp-subcarrier interactions. Once the condition in Proposition~\ref{proposition3} is satisfied, allocating the entire power budget to a chirp-subcarrier with the largest $G_m$ is globally optimal for the reduced D-optimality objective. The score $G_m$ jointly reflects the sensing-response strength and the waveform-dependent sensing contribution of that chirp-subcarrier. 
	
	Proposition~\ref{proposition3} therefore identifies a sufficient condition for the sparse allocation underlying the CRB-induced \textit{Sparsity Dilemma}: the sensing-oriented power allocation can favor an extreme-point solution that concentrates the available transmit power on a single chirp-subcarrier. Such an allocation is tailored to the adopted local CRB-based sensing criterion, but does not guarantee global sensing performance, since global delay-Doppler identifiability is not captured by the CRB. We next examine this global effect through the AF analysis.
	
	For the considered superimposed-pilot AFDM waveform, the AF of a given transmitted block can be expressed as
	\begin{equation} 
		\!\!\!\!A_{s,s}(\tau, \nu) \!\!=\!\frac{1}{N_{\textrm{c}}} \sum\limits_{m=0}^{N_{\textrm{c}}-1} \sum\limits_{m'=0}^{N_{\textrm{c}}-1} \tilde{x}[m] \tilde{x}^*[m'] A_{\varphi_m, \varphi_{m'}}(\tau, \nu),\!\!
	\end{equation}
	where both the deterministic pilot and data components are inherently included in the composite AF.
	
	Consistent with the statistical treatment of the data symbols in the FIM analysis, we characterize the resulting ambiguity behavior by averaging over different data realizations. Specifically, we define the normalized average ambiguity power as
	\begin{equation} 
		\overline{\mathcal{A}}(\tau,\nu)
		\triangleq
		\mathbb{E}_{\mathbf{x}_{\textrm d}}	\!\left\{|A_{s,s}(\tau,\nu)|^2\right\} /
		\mathbb{E}_{\mathbf{x}_{\textrm d}}		\!\left\{|A_{s,s}(0,0)|^2\right\}.
	\end{equation}
	This metric enables a direct evaluation of how the number of active chirp-subcarriers affects global ambiguity. With multiple active chirp-subcarriers, the AAF and shifted CAF components jointly contribute to the composite AF, so that the periodic replica structures associated with individual chirp-subcarriers can be weakened in the averaged ambiguity response \cite{Yin_jsac,Zhang_jsac}. In contrast, when only one chirp-subcarrier $m^\star$ is active, all cross-chirp CAF terms vanish, and $\overline{\mathcal{A}}(\tau,\nu)$ reduces to the normalized ambiguity power of the active chirp-subcarrier, thereby retaining its characteristic periodic replicas \cite{Yin_jsac}.
	
	Next, Fig.~\ref{AF} investigates the role of the number of active chirp-subcarriers $k$ while maintaining the same total average transmit power and pilot-to-data power ratio. For $k=1$, the ambiguity response retains pronounced periodic replicas, which may increase the risk of ghost-target ambiguity. As more chirp-subcarriers are activated, the regular periodic-replica structure is progressively weakened in the averaged ambiguity response, resulting in a more dominant mainlobe relative to the periodic replicas. These results illustrate the global ambiguity cost that can accompany the locally D-optimal extreme-point allocation identified in Proposition~\ref{proposition3}: concentrating power on a single chirp-subcarrier can improve the adopted local CRB-based sensing metric while retaining pronounced periodic ambiguity replicas. This mismatch between local CRB-based optimality and global ambiguity robustness constitutes the CRB-induced \emph{Sparsity Dilemma}.}
	
	\vspace*{-2mm}
	\subsection{Pareto-Based Design: Overcoming Structural Limitations}
	\label{S4-2}
	
	As established in Proposition~\ref{proposition3}, purely sensing-oriented power allocation can yield a globally optimal extreme-point solution that concentrates power on a single chirp-subcarrier. Although this allocation optimizes the adopted local D-optimality metric, it sacrifices multicarrier diversity and robustness to global periodic delay-Doppler ambiguities. In contrast, multicarrier communication systems generally benefit from distributing power across multiple chirp-subcarriers to support parallel transmission. This communication-driven preference for a distributed power profile helps counteract the \textit{Sparsity Dilemma} induced by sensing-oriented optimization. We therefore consider a fixed waveform configuration and optimize the transmit-power distribution across chirp-subcarriers by jointly accounting for communication and sensing performance.
		
	For analytical tractability, we assume ideal subchannel decoupling at the communication receiver, and use the corresponding separable sum-rate expression as an analytical communication-performance metric, namely $R(\boldsymbol{\rho}) \!\triangleq\! \sum_{m=0}^{N_{\textrm{c}}-1} \log_2\!\left(1\!+\!\gamma_m\rho_m\right)$, where $\gamma_m\triangleq |H_{\textrm{eff}}[m,m]|^2/\bar{\sigma}_{\textrm{c}}^2$ denotes the effective communication channel-to-noise ratio of the $m$th chirp-subcarrier\footnote{The ideal interference-cancellation assumption is adopted to obtain a separable rate expression and thereby enable tractable power-allocation optimization. Accordingly, $R(\boldsymbol{\rho})$ should be interpreted as an analytical communication-performance benchmark rather than the exact achievable rate of a practical receiver. Residual interference or imperfect equalization may reduce the practical achievable rate and shift the resulting Pareto operating point.}, and $\bar{\sigma}_{\textrm{c}}^2$ denotes the effective noise variance. The feasible transmit-power simplex is denoted by $\mathcal{P} \triangleq \{ \boldsymbol{\rho}\succeq\mathbf{0}: \mathbf{1}_{N_{\textrm{c}}}^{\textrm{T}}\boldsymbol{\rho} =P_{\textrm{total}} \}$. Since the communication rate and sensing D-optimality metric have different numerical scales, we normalize them using their two single-objective endpoints. Let $\boldsymbol{\rho}_{\textrm{C}}^{\star} \in \arg\max_{\boldsymbol{\rho}\in\mathcal{P}}R(\boldsymbol{\rho})$ and $\boldsymbol{\rho}_{\textrm{S}}^{\star} \in \arg\max_{\boldsymbol{\rho}\in\mathcal{P}}\mathcal{J}_{\textrm{D}}(\boldsymbol{\rho})$. Define $\Delta R \triangleq R(\boldsymbol{\rho}_{\textrm{C}}^{\star}) - R(\boldsymbol{\rho}_{\textrm{S}}^{\star})$ and $\Delta J \triangleq \mathcal{J}_{\textrm{D}}(\boldsymbol{\rho}_{\textrm{S}}^{\star}) - \mathcal{J}_{\textrm{D}}(\boldsymbol{\rho}_{\textrm{C}}^{\star})$, where $\Delta R>0$ and $\Delta J>0$ are assumed for a non-degenerate trade-off. The normalized utilities are then $\bar{R}(\boldsymbol{\rho}) \triangleq [R(\boldsymbol{\rho}) - R(\boldsymbol{\rho}_{\textrm{S}}^{\star})]/{\Delta R}$ and $\bar{\mathcal{J}}_{\textrm{D}}(\boldsymbol{\rho}) \triangleq [{\mathcal{J}_{\textrm{D}}(\boldsymbol{\rho}) - \mathcal{J}_{\textrm{D}}(\boldsymbol{\rho}_{\textrm{C}}^{\star})}]/{\Delta J}$. Then, the normalized Pareto-based power-allocation problem is formulated as
	\begin{subequations} 
		\label{Prob:Pareto_ISAC}
		\begin{align}
			\max_{\boldsymbol{\rho}} \quad
			& \Phi_{\lambda}(\boldsymbol{\rho}) \triangleq \lambda \bar R(\boldsymbol{\rho})
			+(1-\lambda)\bar{\mathcal J}_{\textrm D}(\boldsymbol{\rho}),
			\label{eq:pareto_obj}\\
			\text{s.t.}\quad
			&\mathbf{1}_{N_{\textrm{c}}}^{\textrm T}\boldsymbol{\rho}
			=P_{\textrm{total}},
			\quad
			\boldsymbol{\rho}\succeq\mathbf 0.
		\end{align}
	\end{subequations}where $\lambda\in[0,1]$ is the sensing-communication trade-off parameter\footnote{For practical implementation, the BS can evaluate a finite candidate set and then select one according to the service requirements. For example, under a communication-QoS requirement, the BS can select, among the candidate operating points satisfying the required rate, the one providing the largest sensing utility. The selected $\lambda$ and its associated power allocation can be reused while the communication channel and sensing conditions remain approximately unchanged, and updated when these conditions change.}. A larger $\lambda$ places greater emphasis on communication performance, whereas a smaller $\lambda$ favors sensing. 
	
	For a given waveform parameter configuration, the formulation in \eqref{Prob:Pareto_ISAC} captures the competing tendencies of the communication and sensing objectives. The communication objective generally promotes a distributed power profile across multiple chirp-subcarriers, and the sensing objective can favor highly concentrated power allocations, including the single-chirp extreme identified in Proposition~\ref{proposition3}. By forming the Lagrangian and applying the Karush-Kuhn-Tucker (KKT) conditions, we show that the resulting stationary solution admits the following generalized water-filling structure:
	{\color{black}\begin{equation} 
			\label{eq:KKT_solution_exact}
			\rho_m^{\textrm{KKT}} = \left[
			\frac{\lambda/(\Delta R \ln 2)} {\kappa-\frac{1-\lambda}{\Delta J} 			\nabla_m\mathcal{J}_{\textrm D}(\boldsymbol{\rho}^{\textrm{KKT}})}
			-\frac{1}{\gamma_m}
			\right]^+,  \ 0<\lambda\leq1
	\end{equation}}where $\kappa > 0$ is the dual variable associated with the total-power constraint, and $\nabla_m \mathcal{J}_{\textrm{D}} (\boldsymbol{\rho}^{\textrm{KKT}})$ denotes the marginal sensing utility for the $m$th chirp-subcarrier, given by:
	\begin{sequation} 
		\label{eq:exact_marginal_gain}
		\!\!\!\nabla_m \mathcal{J}_{\text{D}}(\boldsymbol{\rho}^{\textrm{KKT}}) \!=\! \underbrace{v_{\nu\nu}[m] \Omega_{\tau\tau}^{\textrm{KKT}} \!+\! v_{\tau\tau}[m] \Omega_{\nu\nu}^{\textrm{KKT}}}_{\text{Marginal Joint Drive}} \!-\! \underbrace{2 v_{\tau\nu}[m] \Omega_{\tau\nu}^{\textrm{KKT}}}_{\text{Dynamic Coupling}},\!
	\end{sequation}with $\Omega_{xx}^{\textrm{KKT}} \!=\! \mathbf{v}_{xx}^{\textrm{T}} \boldsymbol{\rho}^{\textrm{KKT}}$ for $xx\in\{\tau\tau,\nu\nu,\tau\nu\}$. Because the marginal sensing utility in \eqref{eq:KKT_solution_exact} depends on $\boldsymbol{\rho}^{\textrm{KKT}}$ itself, the resulting relation is implicit. We therefore employ a projected-gradient method for implementation. Since the endpoint terms in the normalized utilities are independent of $\boldsymbol{\rho}$, the $m$th entry of the gradient of $\Phi_{\lambda}(\boldsymbol{\rho})$ is
		\begin{equation} 
			\label{eq:pareto_gradient}
			\left[\nabla\Phi_{\lambda}(\boldsymbol{\rho})\right]_m \!=\! \frac{\lambda}{\Delta R} \frac{\gamma_m}{\ln2\left(1\!+\!\gamma_m\rho_m\right)}\!+\! \frac{1-\lambda}{\Delta J} \nabla_m\mathcal{J}_{\textrm{D}}(\boldsymbol{\rho}).
		\end{equation}
		The power vector is then iteratively updated as
		\begin{equation} 
			\label{eq:projected_gradient}
			\boldsymbol{\rho}^{(t+1)} = \Pi_{\mathcal P} [ \boldsymbol{\rho}^{(t)} + \alpha_t \nabla\Phi_{\lambda} (\boldsymbol{\rho}^{(t)}) ],
		\end{equation}
		where $\Pi_{\mathcal P}[\cdot]$ denotes the Euclidean projection onto the feasible power simplex $\mathcal P$. The objective value is non-decreasing and bounded under the finite power budget. The complete procedure is summarized in  Algorithm~\ref{alg:pareto_power}, where $\epsilon>0$ is the convergence tolerance, with a smaller $\epsilon$ generally requiring more iterations. For analytical clarity, the preceding formulation is written in terms of $\boldsymbol{\gamma}$ and $\boldsymbol{\eta}$, whereas practical implementation uses their available estimates $\hat{\boldsymbol{\gamma}}$ and $\hat{\boldsymbol{\eta}}$, which may be obtained from preceding sensing frames or target tracking. Estimation mismatch may lead to a suboptimal power allocation and corresponding performance loss. Under slowly varying conditions, the estimated profiles and the resulting allocation can be reused over multiple transmission intervals and updated when meaningful environmental changes are detected. Robust power allocation under response uncertainty is left for future work. 
		
		Equation \eqref{eq:KKT_solution_exact} clarifies how the two objectives jointly shape the resulting power allocation.
	
	\begin{itemize}
		\item \textbf{Communication-Oriented Regime 		($\lambda\rightarrow1$):} The sensing term vanishes and the solution approaches classical water-filling. Under mild communication-channel variations, the resulting allocation becomes nearly uniform across chirp-subcarriers. Consequently, the waveform-dependent sensing contributions are weakly differentiated and the system may approach the \emph{Invariance Trap}.
		
		\item \textbf{Sensing-Oriented Regime ($\lambda\rightarrow0$):} The communication term gradually vanishes and the problem approaches the sensing-only D-optimal design. Under the sufficient condition in Proposition~\ref{proposition3}, the single-chirp-subcarrier extreme-point allocation becomes globally optimal, reproducing the \emph{Sparsity Dilemma}.
		
		\item \textbf{Joint Optimization Regime ($0<\lambda<1$):} Both objectives contribute to the power-allocation decision. The		effective water level {\color{black}$\frac{\lambda/(\Delta R\ln 2)} {\kappa-\frac{1-\lambda}{\Delta J} \nabla_m\mathcal J_{\textrm D}}$} is jointly shaped by the communication-channel quality and the marginal sensing utility. Consequently, chirp-subcarriers with favorable sensing contributions can receive additional power, while the communication objective counteracts excessive power concentration. This joint mechanism provides a means to mitigate both the averaging effect underlying the \emph{Invariance Trap} and the degeneracy associated with the \emph{Sparsity Dilemma}.
	\end{itemize}
	
	\begin{algorithm}[t]
		\caption{Proposed Waveform-Aware Pareto-Based Power Allocation Framework}
		\label{alg:pareto_power}
		\begin{algorithmic}[1]
			\REQUIRE
			$\lambda$, estimated communication-quality profile 			$\hat{\boldsymbol{\gamma}}$, estimated target delay $\hat{\tau}_o$, estimated sensing-response profile $\hat{\boldsymbol{\eta}}$, waveform parameter $c_1$,	$P_{\textrm{total}}$, and tolerance $\epsilon$.
			\STATE Construct
			$\hat{\mathbf v}_{\tau\tau}$, $\hat{\mathbf v}_{\nu\nu}$, and $\hat{\mathbf v}_{\tau\nu}$.
			\STATE Compute the two single-objective endpoint solutions and obtain $\Delta R$ and $\Delta J$.
			\STATE Initialize a feasible
			$\boldsymbol{\rho}^{(0)}\in\mathcal P$ and set $t=0$.
			\REPEAT
			\STATE Compute
			$\Omega_{\tau\tau}^{(t)}$,
			$\Omega_{\nu\nu}^{(t)}$, and
			$\Omega_{\tau\nu}^{(t)}$.
			\STATE Evaluate
			$\nabla\mathcal J_{\textrm D}
			(\boldsymbol{\rho}^{(t)})$
			using \eqref{eq:exact_marginal_gain}.
			\STATE Evaluate
			$\nabla\Phi_{\lambda}
			(\boldsymbol{\rho}^{(t)})$
			using \eqref{eq:pareto_gradient}.
			\STATE Select $\alpha_t$ by Armijo backtracking.
			\STATE Update
			$\boldsymbol{\rho}^{(t+1)}
			=\Pi_{\mathcal P}
			[\boldsymbol{\rho}^{(t)}
			+\alpha_t\nabla\Phi_{\lambda}
			(\boldsymbol{\rho}^{(t)})]$.
			\STATE $t\leftarrow t+1$.
			\UNTIL{
				$\|\boldsymbol{\rho}^{(t)}
				-\boldsymbol{\rho}^{(t-1)}\|_2/
				\max\{1,\|\boldsymbol{\rho}^{(t-1)}\|_2\}
				\leq\epsilon$
			}
			\STATE \textbf{Output:} converged power allocation
			$\widehat{\boldsymbol{\rho}}\leftarrow\boldsymbol{\rho}^{(t)}$.
		\end{algorithmic}
	\end{algorithm}
	
	Once the sensing-signature vectors are available, evaluating the three FIM sensitivity terms and the complete objective gradient requires $\mathcal{O}(N_{\textrm{c}})$ operations per iteration. Using a conventional sorting-based simplex projection, the per-iteration complexity is $\mathcal{O}(N_{\textrm{c}}\log N_{\textrm{c}})$. Hence, for $I_{\textrm{S}}$ iterations, the optimization complexity for a given $\lambda$ is $\mathcal{O}(I_{\textrm{S}} N_{\textrm{c}}\log N_{\textrm{c}})$. If $N_{\lambda}$ candidate values of $\lambda$ are evaluated, the total optimization complexity becomes $\mathcal{O}(N_{\lambda}I_{\textrm{S}} N_{\textrm{c}}\log N_{\textrm{c}})$. The direct precomputation of the sensing-signature vectors from their definitions requires $\mathcal{O}(N_{\textrm{c}}^2)$ operations only once for a fixed waveform and sensing-response profile. Accordingly, the overall complexity is $\mathcal{O}(N_{\textrm{c}}^2+ N_{\lambda}I_{\textrm{S}} N_{\textrm{c}}\log N_{\textrm{c}})$.
	
	\section{Numerical Results}
	\label{S5}
	
	In this section, we present numerical results to validate the theoretical analysis and demonstrate the effectiveness of the proposed waveform-aware power allocation framework. Specifically, we consider an AFDM-ISAC environment representative of severe high-mobility propagation conditions. The simulation settings follow those commonly adopted in recent AFDM studies \cite{Yin_mwc, Yin_jsac, Zhang_jsac}, and the key simulation parameters are summarized in Table~\ref{simulation_parameters}.
	
	\begin{table}[b]
		\centering
		\small
		\color{black}
		\vspace*{-3mm}
		\caption{Simulation Parameters}
		\label{simulation_parameters}
		\renewcommand{\arraystretch}{1.05}
		\setlength{\tabcolsep}{5pt}
		\resizebox{0.98\columnwidth}{!}{
			\begin{tabular}{c|c|c}
				\hline
				\textbf{Symbol} & \textbf{Parameter} & \textbf{Value} \\
				\hline
				$f_{\textrm{c}}$
				& Carrier frequency
				& $28$ GHz \\
				\hline
				$N_{\textrm{c}}$
				& Number of chirp-subcarriers
				& $256$ \\
				\hline
				$N_{\textrm{cp}}$
				& CPP length
				& $32$ \\
				\hline
				$\Delta f$
				& Chirp-subcarrier spacing
				& $120$ kHz \\
				\hline
				$\nu_{\textrm{max}}$
				& Maximum normalized Doppler shift
				& $2$ \\
				\hline
				$\tau_{\textrm{max}}$
				& Maximum normalized delay
				& $2$ \\
				\hline
				$\lambda$
				& Sensing-communication trade-off parameter
				& $\{0,0.3,0.5,1\}$ \\
				\hline
				---
				& Modulation scheme
				& QPSK \\
				\hline
				$c_1$
				& First AFDM chirp parameter
				& $\left[
				\frac{2\nu_{\textrm{max}}+1}{2N_{\textrm{c}}},
				\frac{1}{2(\tau_{\textrm{max}}+1)}
				\right]$ \\
				\hline
				$c_2$
				& Second AFDM chirp parameter
				& $\sqrt{2}/N_{\textrm{c}}^2$ or $\pi-3$ \\
				\hline
			\end{tabular}
		}
	\end{table}
	
	\begin{figure}[!t]
		\centering
		\includegraphics[width=0.99\linewidth, keepaspectratio]{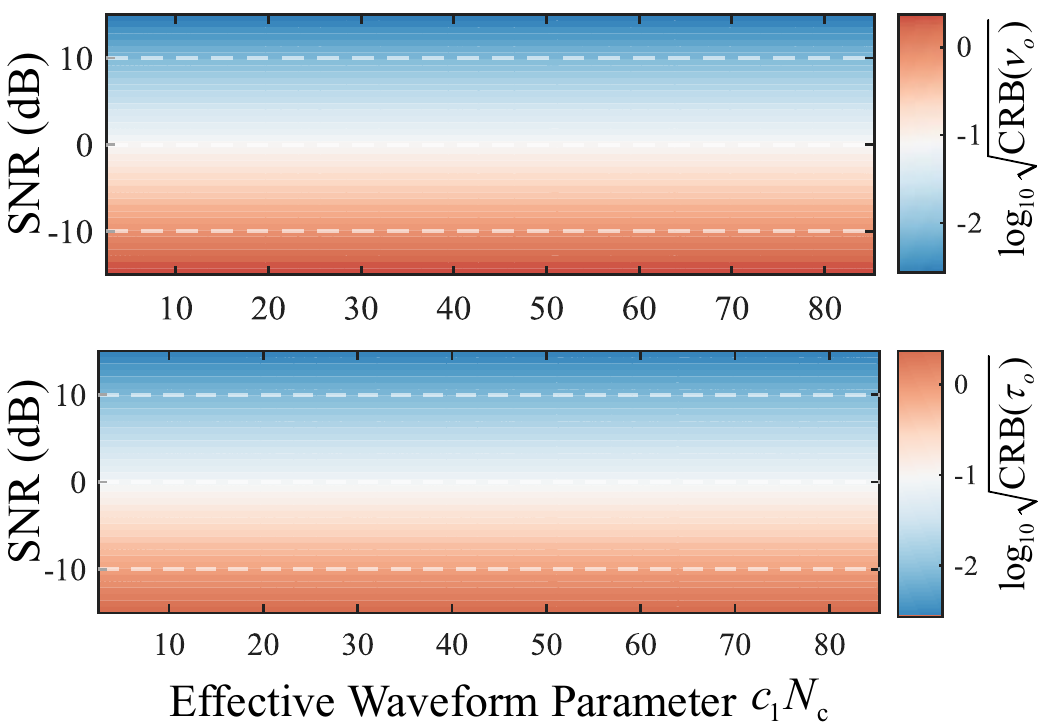}	
		\vspace*{-6mm}
		\caption{Contour maps of $\log_{10}\sqrt{\textrm{CRB}(\nu_o)}$ (top) and $\log_{10}\sqrt{\textrm{CRB}(\tau_o)}$ (bottom) versus the effective waveform parameter $c_1N_{\textrm{c}}$ and transmit SNR under uniform power allocation.}
		\vspace*{-4mm}
		\label{trap} 
	\end{figure} 
	\begin{figure}[!t]
		\centering
		\includegraphics[width=0.94\linewidth, keepaspectratio]{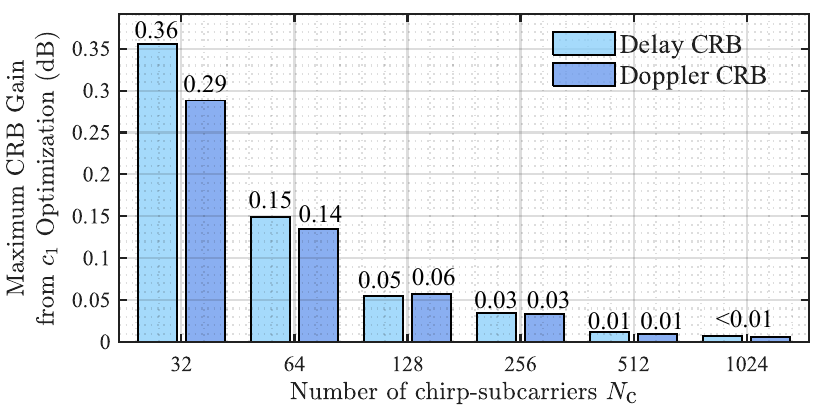}	
		\vspace*{-2mm}
		\caption{Maximum delay- and Doppler-CRB gains achievable through $c_1$ optimization versus the number of chirp-subcarriers $N_{\textrm{c}}$ under uniform power allocation.}
		\vspace*{-5mm}
		\label{subcarrier} 
	\end{figure}

	For the communication link, we adopt the high-mobility time-varying multipath channel setting in \cite{Zhang_jsac}. Specifically, the channel contains $L=3$ dominant paths. The normalized delays are randomly generated over the range $[0,\tau_{\textrm{max}}]$, while the normalized Doppler shifts are generated within 	$[-\nu_{\textrm{max}},\nu_{\textrm{max}}]$. The relatively large normalized Doppler range is adopted to reflect pronounced time selectivity. 
		
	For the sensing link, we evaluate the proposed design under three complementary sensing-response profiles:
		\begin{enumerate}
			\item \textit{Flat sensing-response profile}: The perceived target exhibits a uniform effective response across the AFDM chirp-subcarriers, i.e., $\eta_m=1$ for all $m$.
			
			\item \textit{Statistical non-flat sensing-response profile}: The coefficients $\{\beta_m\}_{m=0}^{N_{\textrm{c}}-1}$ are independently generated as complex-Gaussian random variables, and are subsequently normalized such that 		$\sum_{m=0}^{N_{\textrm{c}}-1}|\beta_m|^2/N_{\textrm{c}}=1$.

			\item \textit{3GPP-inspired vehicle sensing-response profile}: Motivated by the target and RCS modeling framework introduced for ISAC in 3GPP TR~38.901 Release~19 \cite{3GPP_TR38901}, we represent the vehicle by five effective scattering points. For the $p$th scattering point, $r_p$, $\tau_p$, and $f_{\textrm{D},p}$ denote its BS distance, round-trip delay, and monostatic Doppler frequency, respectively. Its complex gain is modeled as $\alpha_p=\sqrt{\sigma_p}e^{j\phi_p}/r_p^2$, where $\sigma_p$ represents the relative RCS contribution including log-normal fluctuations and $\phi_p\sim\mathcal{U}[-\pi,\pi)$. Assuming that the scattering points are unresolved within the considered sensing resolution cell, their contributions are coherently combined to construct the effective chirp-subcarrier response $\widetilde{\beta}_m=\sum_{p=1}^{5} \alpha_p e^{-j2\pi f_m(\tau_p-\bar{\tau})} e^{j2\pi(f_{\textrm{D}, p}-\bar{f})t_0}$, where $t_0$ denotes a fixed reference instant and $f_m$ denotes the frequency sample associated with the $m$th chirp-subcarrier response at this snapshot. Although the individual scattering points are unresolved, their residual phase differences vary across the chirp-subcarrier set, resulting in a non-flat effective response $\{\widetilde{\beta}_m\}_{m=0}^{N_{\textrm{c}}-1}$. The coefficients are finally normalized to unit average response power\footnote{This construction is used only to generate a static effective sensing-response profile at a reference snapshot under the unresolved-target approximation, rather than to model the full multi-scatterer AFDM echo.}.
	\end{enumerate}
	
	\begin{figure*}[tbp]
		\centering
		\includegraphics[width=6.6in]{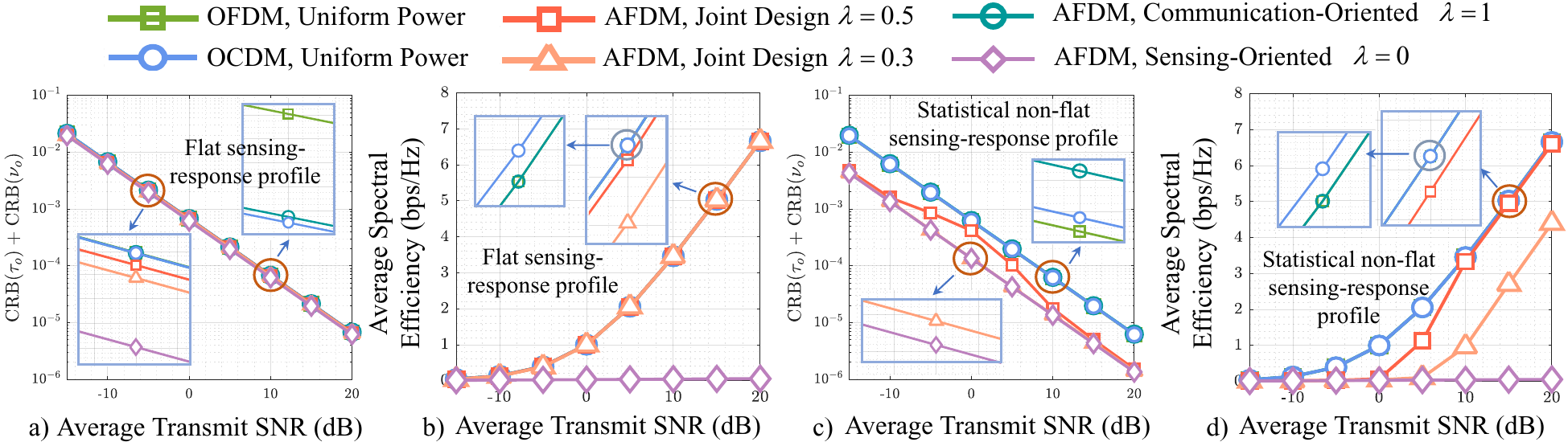}
		\vspace*{-2mm}
		\caption{Sensing CRB and average spectral efficiency versus average transmit SNR under (a), (b) the flat sensing-response profile and (c), (d) the statistical non-flat sensing-response profile.}
		\vspace*{-1mm}
		\label{crb_optimization} 
	\end{figure*}	
	
	\vspace*{-2mm}
	\subsection{Validation of Fundamental Limits}
	\label{S5-1}
	
	To corroborate our theoretical findings, we first examine the sensing performance under uniform power allocation across all chirp-subcarriers, i.e., $\rho_m = P_{\textrm{total}}/N_{\textrm{c}}$. Fig. \ref{trap} depicts the contour plots of  $\log_{10}\sqrt{\textrm{CRB}(\tau_o)}$ and $\log_{10}\sqrt{\textrm{CRB}(\nu_o)}$ as functions of the transmit SNR and the effective waveform parameter $c_1N_{\textrm{c}}$. As observed from Fig. \ref{trap}, the contour lines remain nearly horizontal over the entire range of $c_1$, indicating that varying $c_1$ has little effect on the sensing performance at a given SNR. This observation is consistent with the \textit{Invariance Trap} characterized in Section \ref{S3-2}: under uniform transmit power allocation, the sensing performance becomes asymptotically insensitive to the waveform-dependent contributions. Consequently, tuning the AFDM waveform parameter alone provides only marginal improvement under the considered settings.
	
	To further examine how the \emph{Invariance Trap} depends on the number of chirp-subcarriers, we quantify the CRB variation induced by waveform tuning under uniform transmit power allocation. Specifically, for each $N_{\textrm{c}}$, we define
	\begin{equation} 
		\Delta_{\tau}(N_{\textrm{c}}) \triangleq 10\log_{10} {\max_{c_1}\mathrm{CRB}_{\tau}(c_1)}/ {\min_{c_1}\mathrm{CRB}_{\tau}(c_1)},
	\end{equation}
	\begin{equation} 
		\Delta_{\nu}(N_{\textrm{c}}) \triangleq 10\log_{10} {\max_{c_1}\mathrm{CRB}_{\nu}(c_1)}/ {\min_{c_1}\mathrm{CRB}_{\nu}(c_1)},
	\end{equation}
	These quantities characterize the maximum CRB improvement obtainable 	by selecting $c_1$ over the considered waveform-parameter range. As shown in Fig.~\ref{subcarrier}, both quantities decrease rapidly as $N_{\textrm{c}}$ increases: $\Delta_{\tau}$ and $\Delta_{\nu}$ are only $0.36$ dB and $0.29$ dB at $N_{\textrm{c}}=32$, respectively, and decrease to below $0.01$ dB for sufficiently large $N_{\textrm{c}}$. This finite-size  trend further supports the \emph{Invariance Trap}, showing that the sensing benefit obtainable from tuning $c_1$ alone becomes progressively negligible as the number of chirp-subcarriers increases.
	
	\begin{figure*}[tbp]
		\centering
		\includegraphics[width=6.6in]{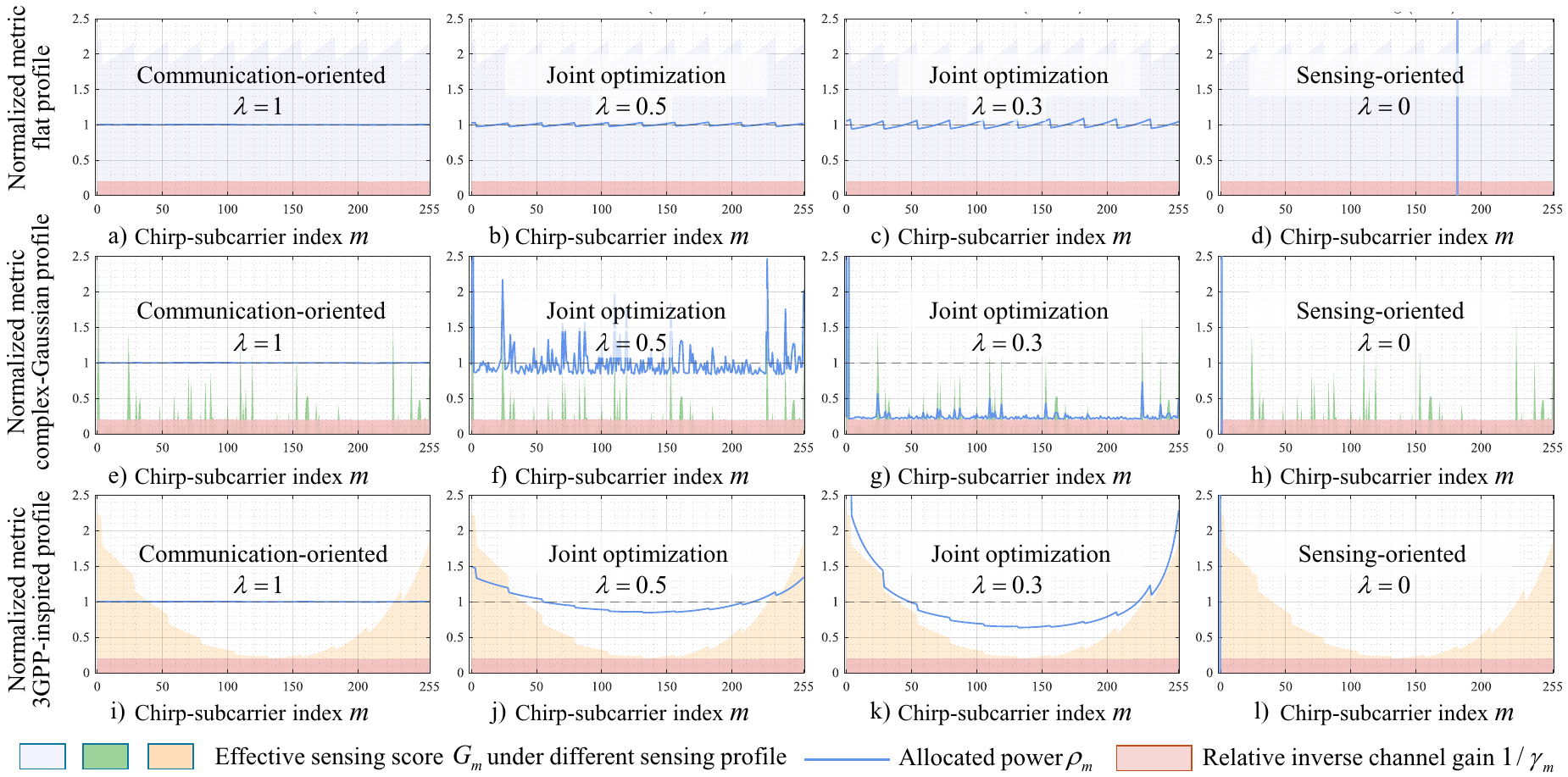}
		\vspace*{-2mm}
		\caption{Chirp-subcarrier power allocations for the flat, statistical non-flat, and 3GPP-inspired sensing-response profiles under different sensing-communication trade-off parameters $\lambda$, together with the corresponding normalized sensing scores and inverse communication-channel gains.}
		\label{power_allocation}  
		\vspace*{-2mm}
	\end{figure*}	
	
	\subsection{Performance Evaluation of the Pareto-Based Design}
	
	To comprehensively evaluate the proposed waveform-aware Pareto-based power allocation framework, Fig. \ref{crb_optimization} compares the sensing and communication performance of AFDM, OCDM, and OFDM under different power allocation strategies. 
	
	Under the flat sensing-response profile, the performance gaps among the considered schemes are relatively limited. Since the effective sensing responses are uniform across all chirp-subcarriers, the sensing-response profile does not further amplify the waveform-dependent differences in 	sensing performance. Consequently, optimized power allocation provides only limited improvement over uniform allocation, and the considered AFDM designs exhibit broadly similar sensing-communication trade-off trends to the uniform-power OCDM and OFDM baselines.
	
	In contrast, under the non-flat sensing-response profile, more pronounced 	performance differences emerge among the evaluated schemes. The nonuniform sensing responses accentuate the chirp-subcarrier-dependent sensing contributions, making transmit power allocation a critical design dimension. Consequently, uniform power allocation cannot fully exploit the sensing gains enabled by the nonuniform chirp-subcarrier responses. By comparison, the proposed waveform-aware Pareto-based design adaptively redistributes power according to both the communication-channel quality and the waveform-dependent sensing contributions, thereby retaining a distributed multicarrier allocation while exploiting the sensing flexibility of AFDM.
	
	Fig.~\ref{crb_optimization} also illustrates the distinct behaviors of the two single-objective designs. Under the sensing-oriented design, the power allocation can become highly concentrated, improving the adopted local CRB-based sensing metric at the cost of a substantial communication-rate loss. In contrast, the communication-oriented design prioritizes the achievable rate while providing less sensing gain. By jointly accounting for these competing objectives, the proposed design achieves a more favorable sensing-communication trade-off than the considered decoupled power allocation strategies.
	
	\begin{figure*}[!t]
		\centering
		\includegraphics[width=6.9in]{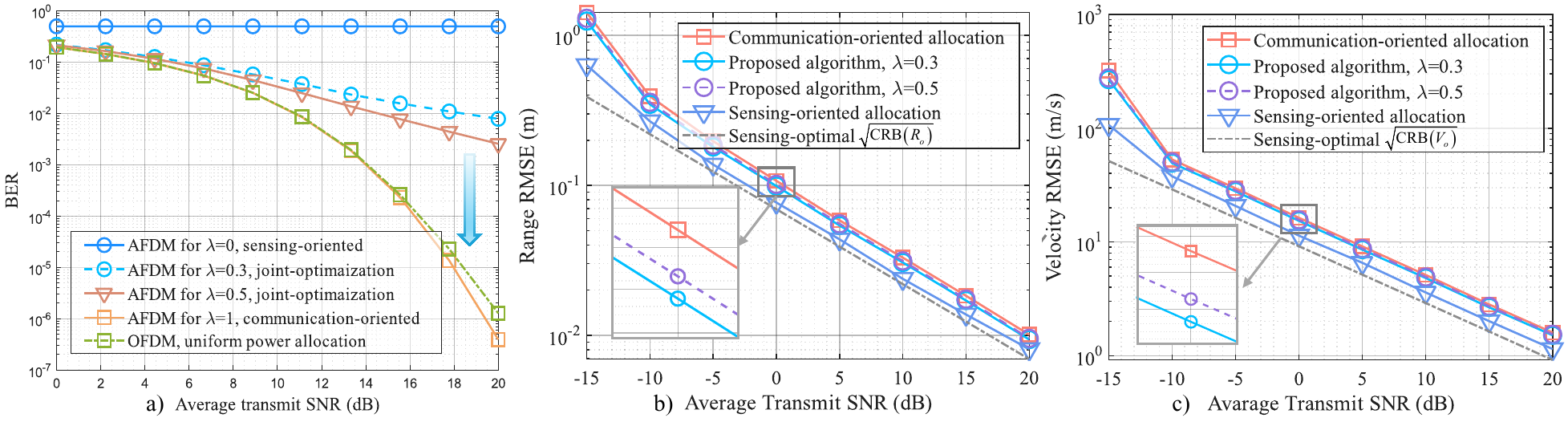}
		\vspace*{-2mm}
		\caption{Practical communication and sensing performance under the considered power-allocation strategies: (a) BER, (b) range-estimation RMSE and the corresponding $\sqrt{\textrm{CRB}(R_o)}$, and (c) velocity-estimation RMSE and the corresponding $\sqrt{\textrm{CRB}(V_o)}$.}
		\vspace*{-3mm}
		\label{fig:practical_performance} 
	\end{figure*}	
	
	Furthermore, Fig. \ref{power_allocation} visualizes the chirp-subcarrier-level power allocations under different sensing-response profiles. Specifically, the blue curves denote the allocated transmit power, while the shaded regions represent the individual sensing score $G_m\!=\!v_{\nu\nu}[m]v_{\tau\tau}[m] \!-\! v_{\tau\nu}^2[m]$ and the inverse equivalent communication-channel gain $1/\gamma_m$. For the communication-oriented design ($\lambda=1$), the allocation remains nearly uniform across all sensing-response profiles, since it is mainly governed by the relatively flat equivalent communication channel. As $\lambda$ decreases, the proposed Pareto-based design becomes increasingly responsive to the sensing-response profile: only mild power reshaping is observed under the flat profile, whereas the statistical non-flat and 3GPP-inspired profiles lead to more pronounced power redistribution toward chirp-subcarriers with larger sensing contributions. At the sensing-oriented extreme ($\lambda=0$), the power concentrates on the most favorable chirp-subcarrier, illustrating the single-chirp extreme associated with the \emph{Sparsity Dilemma}. These results show that the proposed design adapts the power profile to different sensing conditions and, for intermediate $\lambda$, maintains power distribution across multiple chirp-subcarriers.
	
	Finally, Fig.~\ref{fig:practical_performance} evaluates the practical communication and sensing performance of the considered power-allocation strategies. For a fair fixed-load comparison, each AFDM block contains $N_{\textrm{c}}$ quadrature phase-shift keying (QPSK) data symbols, with one symbol mapped to each chirp-subcarrier. Moreover, each SNR point is obtained by averaging over $5,000$ independent Monte Carlo trials. The bit error rate (BER) is evaluated using the MMSE-based channel-estimation and equalization procedure described in Section~II, while the range- and velocity-estimation root-mean-square errors (RMSEs) are obtained using the correlation-based delay-Doppler estimator described in Section~II-C. As shown in Fig.~\ref{fig:practical_performance}(a), increasing $\lambda$ generally improves the BER, as the power allocation becomes more communication-oriented and less concentrated on sensing-favorable chirp-subcarriers. In contrast, the sensing-oriented allocation exhibits pronounced BER degradation due to its highly concentrated power profile. As shown in Figs.~\ref{fig:practical_performance}(b) and (c), the range-estimation and velocity-estimation RMSEs decrease with the transmit SNR, with the sensing-oriented results approaching the corresponding sensing-optimal CRB benchmarks at higher SNRs. Allocations with greater sensing emphasis achieve lower estimation RMSEs, while the proposed Pareto-based operating points at $\lambda=0.3$ and $0.5$ lie between the two single-objective extremes. These results demonstrate that the proposed framework enables a controllable trade-off between practical communication reliability and sensing accuracy.
	
	\section{Conclusion}
	\label{S6}
	
	In this paper, we investigated the fundamental sensing performance limits of AFDM-ISAC systems by jointly characterizing the effects of waveform tuning and transmit power allocation. Specifically, we established an analytical framework for the local sensing limits and derived tractable FIM and CRB expressions for joint delay-Doppler estimation, explicitly accounting for the AFDM chirp configuration and transmit power allocation. Based on this characterization, we revealed two structural limitations of conventional decoupled waveform-and-power designs. First, the \textit{Invariance Trap} shows that, under uniform power allocation, the waveform-dependent terms become asymptotically negligible relative to the waveform-independent baseline terms as the number of chirp-subcarriers increases, thereby limiting the sensing gains obtainable from waveform tuning alone. Second, the CRB-induced \textit{Sparsity Dilemma} shows that the sensing-oriented power allocation can lead to a highly concentrated power profile dominated by a single chirp-subcarrier. Although such an allocation reduces the local estimation uncertainty, it sacrifices multicarrier diversity and retains pronounced periodic delay-Doppler ambiguities. To address these structural limitations, we developed a waveform-aware Pareto-based power allocation framework, which distributes power across chirp-subcarriers by jointly accounting for communication performance and chirp-subcarrier-dependent contributions to sensing performance. By selectively emphasizing chirp-subcarriers with stronger waveform-dependent sensing contributions, the proposed framework translates the waveform flexibility of AFDM into effective sensing gains. Numerical results validate the theoretical analyses and demonstrate that the proposed framework achieves a favorable sensing-communication trade-off compared with conventional decoupled strategies.
	
	\appendices
	\hspace*{-3mm}
	\section{Proof of Proposition \ref{proposition1}} \label{ApA}
	
	By definition, the $(i,j)$th entry of the data-averaged FIM $\mathbf F(\boldsymbol{\theta})$ is
		\begin{equation}  
			\label{eq:FIM_general} 
			\color{black}
			F [i, j]= \frac{2}{\sigma_{\textrm s}^{2}} \Re\left\{ \sum_{n=0}^{N_{\textrm{c}}-1} \mathbb E_{\mathbf{x}_{\textrm{d}}} \left[ \left( \frac{\partial\overline{s}[n]} {\partial\theta[i]} \right)^* \left( \frac{\partial\overline{s}[n]} {\partial\theta[j]} \right) \right] \right\}, 
		\end{equation}
		where the expectation is taken over the random data symbols $\mathbf{x}_{\textrm{d}}$ while the pilot vector $\mathbf{x}_{\textrm{p}}$ and the precoder $\mathbf{w}$ are held fixed. 
		
		Recalling the noise-free echo model in \eqref{echo_signal}, define $u_n\triangleq(n-\tau_o)T_{\textrm{s}}$ as the delay-shifted sampling argument and $\Phi_{m,n} \triangleq 2\pi[g_m(u_n)+c_2m^2]$ as the corresponding chirp-subcarrier phase. The noise-free received echo can then be written as
		\begin{equation} 
			\overline{s}[n] = {e^{j2\pi\nu_on/N_{\textrm{c}}}} / {\sqrt{N_{\textrm{c}}}} \times \sum\nolimits_{m=0}^{N_{\textrm{c}}-1} \beta_m\widetilde{x}[m]e^{j\Phi_{m,n}}.
			\label{eq:echo_compact}
		\end{equation}
		
		To evaluate the derivative with respect to $\tau_o$, recall that, with $v=u/T_{\textrm{s}}$, the phase of the $m$th chirp-subcarrier is $g_m(u) = c_1v^2+\frac{m}{N_{\textrm{c}}}v-q_m(v)v$, where $ q_m(v) = \lfloor 2c_1v+\frac{m}{N_{\textrm{c}}} \rfloor$. The floor function $q_m(v)$ is locally constant except at the frequency-wrapping boundaries. Therefore, we evaluate the local FIM away from the frequency-wrapping boundaries, i.e., at parameter values for which $q_m(n-\tau_o)$ is locally constant with respect to $\tau_o$ for all $m$ and $n$.
		
		At such regular points, the derivative of $q_m(v)$ is zero, and hence
		\begin{align}
			\left. \frac{\mathrm{d} g_m(u)}{\mathrm{d} u} \right|_{u=u_n} & \!=\! \frac{1}{T_{\textrm{s}}} \left[ 2c_1(n \!-\!\tau_o) \!+\! \frac{m}{N_{\textrm{c}}} \!-\! \left\lfloor 2c_1(n \!-\! \tau_o) \!+\! \frac{m}{N_{\textrm{c}}} \right\rfloor \right] \nonumber\\
			& \!=\! \frac{1}{T_{\textrm{s}}} \mathcal{F}_m(c_1,n-\tau_o),
			\label{eq:phase_deriv_eval}
		\end{align}
		where $\mathcal{F}_m(c_1,x) \triangleq ( 2c_1x+\frac{m}{N_{\textrm{c}}} ) - \left\lfloor 2c_1x+\frac{m}{N_{\textrm{c}}} \right\rfloor$ denotes the instantaneous normalized frequency residue. Since $\partial u_n/\partial\tau_o=-T_{\textrm{s}}$, the chain rule gives $\frac{\partial}{\partial\tau_o} e^{j2\pi g_m(u_n)} = -j2\pi \mathcal{F}_m(c_1,n-\tau_o) e^{j2\pi g_m(u_n)}$. Substituting this result into \eqref{eq:echo_compact} yields
		\begin{sequation}
			\frac{\partial\overline{s}[n]}{\partial\tau_o} \!=\! -\!\frac{j2\pi e^{j2\pi\nu_o \frac{n}{N_{\textrm{c}}}}}{\sqrt{N_{\textrm{c}}}} \sum_{m=0}^{N_{\textrm{c}}-1} \beta_m\widetilde{x}[m] \mathcal{F}_m(c_1,n-\tau_o) e^{j\Phi_{m,n}}.
			\label{deriv_tau_final}
		\end{sequation}
		
		The derivative with respect to $\nu_o$ follows directly from the common Doppler phase factor in \eqref{eq:echo_compact}:
		\begin{sequation}
			\frac{\partial\overline{s}[n]}{\partial\nu_o} \!=\! j2\pi\frac{n}{N_{\textrm{c}}} \overline{s}[n] \!=\! \frac{j2\pi n e^{j2\pi \nu_o \frac{n}{N_{\textrm{c}}}}}{N_{\textrm{c}} \sqrt{N_{\textrm{c}}}} \sum_{m=0}^{N_{\textrm{c}}-1} \beta_m\widetilde{x}[m] e^{j\Phi_{m,n}}.
			\label{eq:deriv_nu_final}
		\end{sequation}
		
		The precoded symbol on the $m$th chirp-subcarrier is $\tilde{x}[m]=w_m\big(x_{\textrm{p}}[m]+x_{\textrm{d}}[m]\big)$. The data symbols are assumed to be zero-mean and mutually uncorrelated, i.e., $\mathbb{E}\{x_{\textrm{d}}[m]\}=0$, and $ \mathbb{E}\!\left\{ x_{\textrm{d}}^{*}[m]x_{\textrm{d}}[k] \right\} = \sigma_{\textrm{d}}^{2}\delta_{m,k}$. It follows that
		\begin{equation}
			\!\!\!\!\Gamma_{m,k} \!\triangleq\! \mathbb{E}_{\mathbf{x}_{\textrm{d}}} \left\{ \widetilde{x}^{*}[m]\widetilde{x}[k] \right\} \!=\! w_m^{*}w_k \left[ x_{\textrm{p}}^{*}[m]x_{\textrm{p}}[k] \!+\! \sigma_{\textrm{d}}^{2}\delta_{m,k} \right],\!\!
			\label{eq:Gamma_cases}
		\end{equation}
		Consequently, $\Gamma_{m,m} \!= \! |w_m|^2(|x_{\textrm p}[m]|^2 \!+\! \sigma_{\textrm d}^{2})=\rho_m$, where $\rho_m \!=\! |w_m|^2 \left( |x_{\textrm{p}}[m]|^2 \!+\! \sigma_{\textrm{d}}^2 \right) $ denotes the average transmit power allocated to the $m$th chirp-subcarrier. For $m \!\neq\!  k$, $\Gamma_{m,k} \!=\! w_m^{*}w_kx_{\textrm p}^{*}[m]x_{\textrm p}[k]$ . Therefore, data averaging eliminates the pilot--data cross terms and the unequal-index data-data terms, whereas the unequal-index deterministic pilot-pilot terms generally remain.
		
		Accordingly, the following derivation separates the same-index contribution, characterized by $\Gamma_{m,m}=\rho_m$ and $\eta_m=|\beta_m|^2$, from the residual unequal-index contribution. For notational convenience, we define $\chi \triangleq {8\pi^2}/	{\sigma_{\textrm{s}}^{2}N_{\textrm{c}}}$. 
		
		Using \eqref{deriv_tau_final} and taking the expectation over $\mathbf{x}_{\textrm{d}}$ yields
		\begin{align} 
			\mathbb{E}_{\mathbf{x}_{\textrm{d}}} \left[ \left| \frac{\partial\overline{s}[n]}{\partial\tau_o} \right|^2 \right] 
			& \!=\! \frac{4\pi^2}{N_{\textrm{c}}} \sum\nolimits_{m=0}^{N_{\textrm{c}}-1} \sum\nolimits_{k=0}^{N_{\textrm{c}}-1} \beta_m^{*}\beta_k\Gamma_{m,k} \\
			& \!\times\! \mathcal{F}_m(c_1,n\!-\!\tau_o) \mathcal{F}_k(c_1,n \!-\! \tau_o) e^{j(\Phi_{k,n}-\Phi_{m,n})}. \nonumber
			\label{delay_expectation}
		\end{align}
		Substituting this into \eqref{eq:FIM_general} gives
		\begin{align} 
			\!\!\!\!F[\tau_o,\tau_o] & \!=\! \frac{8\pi^2}{\sigma_{\textrm{s}}^{2}N_{\textrm{c}}} \sum\nolimits_{n=0}^{N_{\textrm{c}}-1} \Re \Big\{ \sum\nolimits_{m=0}^{N_{\textrm{c}}-1} \sum\nolimits_{k=0}^{N_{\textrm{c}}-1} \beta_m^{*}\beta_k\Gamma_{m,k} \nonumber\\[-1mm]
			&\!\times\! \mathcal{F}_m(c_1,n-\tau_o) \mathcal{F}_k(c_1,n \!-\! \tau_o) e^{j(\Phi_{k,n}\!-\!\Phi_{m,n})} \Big\}.
		\end{align}
		Then, we separate the same-index terms $m\!=\! k$ from the unequal-index terms $m \!\neq\!  k$
		\begin{align} 
			& \chi \sum\nolimits_{n=0}^{N_{\textrm{c}}-1} \sum\nolimits_{m=0}^{N_{\textrm{c}}-1} \Re \left\{ \beta_m^{*}\beta_m \Gamma_{m,m} \mathcal F_m^2(c_1,n-\tau_o) \right\}  \\
			& = \chi \sum\nolimits_{n=0}^{N_{\textrm{c}}-1} \sum\nolimits_{m=0}^{N_{\textrm{c}}-1} \eta_m\rho_m \mathcal F_m^2(c_1,n-\tau_o) \triangleq 		\chi\Omega_{\tau\tau}(c_1,\boldsymbol{\rho}).\nonumber
			\label{eq:FIM_tt_diagonal}
		\end{align}
		The corresponding unequal-index residual is
		\begin{align} 
			R_{\tau\tau} &\triangleq
			\chi \sum\nolimits_{n=0}^{N_{\textrm{c}}-1} \Re\Big\{ \sum\nolimits_{m=0}^{N_{\textrm{c}}-1} \sum\nolimits_{\substack{k=0\\k\neq m}}^{N_{\textrm{c}}-1} \beta_m^{*}\beta_k\Gamma_{m,k} \nonumber\\[-1mm]
			&\times
			\mathcal F_m(c_1,n-\tau_o)
			\mathcal F_k(c_1,n-\tau_o)
			e^{j(\Phi_{k,n}-\Phi_{m,n})}
			\Big\}.
		\end{align}
		Therefore, the exact data-averaged delay-information entry is
		\begin{equation} 
			F[\tau_o,\tau_o] = \chi\Omega_{\tau\tau}(c_1,\boldsymbol{\rho}) + R_{\tau\tau}.
			\label{eq:FIM_tt_decomposition}
		\end{equation}
		
		According to \eqref{eq:deriv_nu_final},  we have $\left| \frac{\partial\overline{s}[n]}{\partial\nu_o} \right|^2 = 4\pi^2 \frac{n^2}{N^2_{\textrm{c}}} |\overline{s}[n]|^2$.
		Using \eqref{eq:echo_compact}, the noise-free signal power is
		\begin{sequation} 
			\!\!|\overline{s}[n]|^2 \!=\! \frac{1}{N_{\textrm{c}}} \sum\nolimits_{m=0}^{N_{\textrm{c}}-1} \sum\nolimits_{k=0}^{N_{\textrm{c}}-1} \!\!\beta_m^{*}\beta_k \widetilde{x}^{*}[m]\widetilde{x}[k] e^{j(\Phi_{k,n}-\Phi_{m,n})},\!\!
			\label{eq:echo_power_full}
		\end{sequation}where the common Doppler phase $e^{j2\pi\nu_on/N_{\textrm{c}}}$ cancels with its conjugate. Taking the expectation gives
		\begin{equation} 
			\!\!\mathbb{E}_{\mathbf{x}_{\textrm{d}}} \left\{ |\overline{s}[n]|^2 \right\} \!=\! \frac{1}{N_{\textrm{c}}} \sum_{m=0}^{N_{\textrm{c}}-1} \sum_{k=0}^{N_{\textrm{c}}-1} \beta_m^{*}\beta_k \Gamma_{m,k} e^{j(\Phi_{k,n} -\Phi_{m,n})}.
			\label{eq:echo_power_average}
		\end{equation}
		Then, we obtain
		\begin{sequation} 
			\!\!\!\!F[\nu_o,\nu_o] \!=\! \chi\!\!
			\sum_{n=0}^{N_{\textrm{c}}-1}\!
			\frac{n^2}{N^2_{\textrm{c}}} \Re \Big\{\! \!\!\sum_{m=0}^{N_{\textrm{c}}-1} \sum_{k=0}^{N_{\textrm{c}}-1} \beta_m^{*}\beta_k \Gamma_{m,k} e^{j(\Phi_{k,n}\!-\!\Phi_{m,n})} \Big\}.\!\!
			\label{eq:FIM_nn_full}
		\end{sequation}
		
		For the same-index terms $m=k$, we obtain
		\begin{align} 
			&\chi \sum\nolimits_{n=0}^{N_{\textrm{c}}-1} \left( \frac{n}{N_{\textrm{c}}} \right)^2 \sum\nolimits_{m=0}^{N_{\textrm{c}}-1} \Re \left\{ \beta_m^{*}\beta_m \Gamma_{m,m} \right\} \nonumber\\
			&= \chi \sum\nolimits_{n=0}^{N_{\textrm{c}}-1} \sum\nolimits_{m=0}^{N_{\textrm{c}}-1} \eta_m\rho_m \left( \frac{n}{N_{\textrm{c}}} \right)^2 \triangleq \chi\Omega_{\nu\nu}(\boldsymbol{\rho}).
			\label{eq:FIM_nn_diagonal}
		\end{align}
		
		The corresponding unequal-index residual is
		\begin{fequation} 
			R_{\nu\nu} \!\triangleq\! \chi\! \sum_{n=0}^{N_{\textrm{c}}-1} \left( \frac{n}{N_{\textrm{c}}} \right)^2 \!\Re\Big\{ \!\!\sum_{m=0}^{N_{\textrm{c}}-1} \sum_{\substack{k=0\\k\neq m}}^{N_{\textrm{c}}-1} \beta_m^{*}\beta_k \Gamma_{m,k} e^{j(\Phi_{k,n}-\Phi_{m,n})} \Big\}.
			\label{eq:R_nn}
		\end{fequation}Then, the exact data-averaged Doppler-information entry is
		\begin{equation} 
			F[\nu_o,\nu_o]	=\chi\Omega_{\nu\nu}(\boldsymbol{\rho})		+R_{\nu\nu}.
			\label{eq:FIM_nn_decomposition}
		\end{equation}
		
		Using \eqref{deriv_tau_final} and \eqref{eq:deriv_nu_final}, and taking the expectation over $\mathbf{x}_{\textrm{d}}$, we obtain
		\begin{align} 
			\!\!\!\mathbb{E}_{\mathbf{x}_{\textrm{d}}} \!\!\left[ \left( \frac{\partial\overline{s}[n]}{\partial\tau_o} \right)^* \!\!\left( \frac{\partial\overline{s}[n]}{\partial\nu_o} \right) \right] & \!=\! -\frac{4\pi^2n}{N_{\textrm{c}}^{2}}\! \sum\limits_{m=0}^{N_{\textrm{c}}-1} \!\sum\limits_{k=0}^{N_{\textrm{c}}-1} \beta_m^{*}\beta_k \Gamma_{m,k} \nonumber \\ 
			& \!\times\! \mathcal{F}_m(c_1,n \!-\! \tau_o) e^{j(\Phi_{k,n}-\Phi_{m,n})}.\!\!
			\label{eq:cross_expectation}
		\end{align}
		Substituting \eqref{eq:cross_expectation} into \eqref{eq:FIM_general} yields
		\begin{align} 
			F[\tau_o,\nu_o]
			&= -\chi \sum\nolimits_{n=0}^{N_{\textrm{c}}-1} \frac{n}{N_{\textrm{c}}} \Re\Big\{ \sum\nolimits_{m=0}^{N_{\textrm{c}}-1} \sum\nolimits_{k=0}^{N_{\textrm{c}}-1} \beta_m^{*}\beta_k \Gamma_{m,k}
			\nonumber\\[-1mm]
			& \times \mathcal{F}_m(c_1,n-\tau_o) e^{j(\Phi_{k,n}-\Phi_{m,n})} \Big\}.
			\label{eq:FIM_tn_full}
		\end{align}
		For the same-index terms $m=k$, we further obtain
		\begin{align} 
			& -\chi \sum_{n=0}^{N_{\textrm{c}}-1} \frac{n}{N_{\textrm{c}}} \sum_{m=0}^{N_{\textrm{c}}-1} \Re \left\{ \beta_m^{*}\beta_m \Gamma_{m,m} \mathcal{F}_m(c_1,n-\tau_o) \right\} \\
			&= -\chi \sum_{n=0}^{N_{\textrm{c}}-1} \sum_{m=0}^{N_{\textrm{c}}-1} \eta_m\rho_m \mathcal{F}_m(c_1,n-\tau_o) \frac{n}{N_{\textrm{c}}} \triangleq -\chi \Omega_{\tau\nu}(c_1,\boldsymbol{\rho}), \nonumber
			\label{eq:FIM_tn_diagonal}
		\end{align}
		
		The corresponding unequal-index residual is
		\begin{align} 
			R_{\tau\nu} &\triangleq -\chi \sum\nolimits_{n=0}^{N_{\textrm{c}}-1} \frac{n}{N_{\textrm{c}}} \Re\Big\{ \sum\nolimits_{m=0}^{N_{\textrm{c}}-1} \sum\nolimits_{\substack{k=0\\k\neq m}}^{N_{\textrm{c}}-1} \beta_m^{*}\beta_k \Gamma_{m,k} \nonumber\\[-1mm]
			&\times \mathcal{F}_m(c_1,n-\tau_o) e^{j(\Phi_{k,n}-\Phi_{m,n})} \Big\}.
		\end{align}
		Therefore, the exact data-averaged cross-information entry is
		\begin{equation} 
			F[\tau_o,\nu_o] = -\chi \Omega_{\tau\nu}(c_1,\boldsymbol{\rho}) + R_{\tau\nu}.
			\label{eq:FIM_tn_decomposition}
		\end{equation}
		Since $\tau_o$ and $\nu_o$ are real-valued parameters, the FIM is symmetric, and hence $F[\nu_o,\tau_o] = F[\tau_o,\nu_o]$.
		
		Collecting the delay, Doppler, and cross-information entries, the data-averaged FIM admits the exact decomposition
		\begin{equation} 
			\mathbf{F}(\boldsymbol{\theta}) = \chi
			\begin{bmatrix}
				\Omega_{\tau\tau}(c_1,\boldsymbol{\rho}) & -\Omega_{\tau\nu}(c_1,\boldsymbol{\rho}) \\
				-\Omega_{\tau\nu}(c_1,\boldsymbol{\rho}) & \Omega_{\nu\nu}(\boldsymbol{\rho})
			\end{bmatrix}
			+ \mathbf{R}_{\textrm{cross}},
			\label{eq:FIM_exact_decomposition}
		\end{equation}
		where
		\begin{equation} 
			\mathbf{R}_{\textrm{cross}} \triangleq
			\begin{bmatrix}
				R_{\tau\tau} & R_{\tau\nu} \\
				R_{\tau\nu} & R_{\nu\nu}
			\end{bmatrix}.
			\label{eq:R_cross}
		\end{equation}
		Under the cross-term-suppression approximation adopted in 	Proposition~\ref{proposition1}, the residual unequal-index	terms in $\mathbf R_{\textrm{cross}}$ are neglected.  Consequently,
		\begin{equation} 
			\mathbf{F}(\boldsymbol{\theta}) \approx \chi
			\begin{bmatrix}
				\Omega_{\tau\tau}(c_1,\boldsymbol{\rho}) & -\Omega_{\tau\nu}(c_1,\boldsymbol{\rho}) \\
				-\Omega_{\tau\nu}(c_1,\boldsymbol{\rho}) & \Omega_{\nu\nu}(\boldsymbol{\rho})
			\end{bmatrix},
		\end{equation}
		which completes the proof. 
	
	\section{Proof of Proposition \ref{proposition2}}
	\label{ApB}
	
	From the definitions in Propositions~\ref{proposition1} and \ref{proposition2}, we have $\mathcal{F}_m(c_1,n-\tau_o) = \left\langle \psi_{m,n}\right\rangle$, where $\psi_{m,n} = 2c_1(n-\tau_o)+\frac{m}{N_{\textrm{c}}}$. Here, $\tau_o$ is the fixed evaluation point of the FIM, and the dependence of $\Delta_m(c_1)$ and $\Xi_m(c_1)$ on $\tau_o$ is suppressed for notational simplicity. The first and second Bernoulli polynomials, $B_1(x) = x - 1/2$ and $B_2(x) = x^2 - x + 1/6$ for $x \in [0, 1)$, yield
	\begin{align} 
		\langle \psi_{m,n} \rangle &= B_1(\langle \psi_{m,n} \rangle) + 1/2\\
		\langle \psi_{m,n} \rangle^2 &= B_2(\langle \psi_{m,n} \rangle) + B_1(\langle \psi_{m,n} \rangle) + 1/3
	\end{align}
	For the delay-sensitivity term $\Omega_{\tau\tau}(c_1,\boldsymbol{\rho})$, substituting the quadratic identity gives
	\begin{sequation} 
		\!\!\!\Omega_{\tau\tau}(c_1,\boldsymbol{\rho}) \!=\!\! \sum\limits_{m=0}^{N_{\textrm{c}}-1} \eta_m \rho_m \!\!\sum\limits_{n=0}^{N_{\textrm{c}}-1}\! \left[ \frac{1}{3} \!+\! B_1(\langle \psi_{m,n} \rangle) \!+\! B_2(\langle \psi_{m,n} \rangle) \right].\!\!\!
	\end{sequation}Defining $\Delta_m(c_1) \triangleq \sum_{n=0}^{N_{\textrm{c}}-1} \left[ B_1(\langle \psi_{m,n} \rangle) + B_2(\langle \psi_{m,n} \rangle) \right]$, we obtain $\Omega_{\tau\tau}(c_1,\boldsymbol{\rho}) \!=\! \frac{N_{\textrm{c}}}{3} \sum_{m=0}^{N_{\textrm{c}}-1} \eta_m \rho_m \!+\! \sum_{m=0}^{N_{\textrm{c}}-1} \eta_m \rho_m \Delta_m(c_1)$.
	
	For the delay-Doppler coupling term $\Omega_{\tau\nu}(c_1,\boldsymbol{\rho})$, applying the linear identity yields:
	\begin{equation} 
		\Omega_{\tau\nu}(c_1,\boldsymbol{\rho}) \!=\! \sum\limits_{m=0}^{N_{\textrm{c}}-1} \eta_m \rho_m \sum\limits_{n=0}^{N_{\textrm{c}}-1} \frac{n}{N_{\textrm{c}}} \left[ \frac{1}{2} + B_1(\langle \psi_{m,n} \rangle) \right] .\!\!
	\end{equation}
	Using $\sum_{n=0}^{N_{\textrm{c}}-1} n = {N_{\textrm{c}}(N_{\textrm{c}}-1)}/{2}$ and defining $\Xi_m(c_1) \triangleq \sum_{n=0}^{N_{\textrm{c}}-1} \frac{n}{N_{\textrm{c}}} B_1(\langle \psi_{m,n} \rangle)$, we obtain: 
	\begin{equation} 
		\Omega_{\tau\nu}(c_1,\boldsymbol{\rho}) \!=\! \frac{N_{\textrm{c}}-1}{4} \sum\limits_{m=0}^{N_{\textrm{c}}-1} \eta_m \rho_m + \sum\limits_{m=0}^{N_{\textrm{c}}-1} \eta_m \rho_m \Xi_m(c_1)
	\end{equation}
	
	Finally, the Doppler-sensitivity term $\Omega_{\nu\nu}(\boldsymbol{\rho})$ is independent of $\mathcal{F}_m(\cdot)$. Using $\sum_{n=0}^{N_{\textrm{c}}-1} n^2 =\frac{(N_{\textrm{c}}-1)N_{\textrm{c}}(2N_{\textrm{c}}-1)}{6}$, we obtain
	\begin{equation} 
		\Omega_{\nu\nu} (\boldsymbol{\rho})= \frac{(N_{\textrm{c}} \!-\! 1)(2N_{\textrm{c}} \!-\! 1)}{6N_{\textrm{c}}} \sum\nolimits_{m=0}^{N_{\textrm{c}}-1} \eta_m \rho_m  .
	\end{equation}
	Therefore, the three exact finite-size decompositions stated in 	Proposition~\ref{proposition2} follow.
	
	\vspace*{-4mm}
	{\color{black}\section{Proof of Proposition \ref{proposition3}}\label{ApC}
	
	For a fixed AFDM waveform configuration and sensing-response profile, the D-optimality metric induced by the approximate FIM in Proposition~\ref{proposition1} is proportional, through the positive constant $\chi^2$, to the reduced quadratic objective
	\begin{equation} 
		{\mathcal{J}}_{\textrm{D}}(\boldsymbol{\rho}) \triangleq \left(\mathbf{v}_{\nu\nu}^{\textrm{T}}\boldsymbol{\rho}\right) \left(\mathbf{v}_{\tau\tau}^{\textrm{T}}\boldsymbol{\rho}\right) - \left(\mathbf{v}_{\tau\nu}^{\textrm{T}}\boldsymbol{\rho}\right)^2 = \boldsymbol{\rho}^{\textrm{T}}\mathbf{Q}(c_1)\boldsymbol{\rho}.
		\label{eq:prop3_JD_def}
	\end{equation}
	Since $\chi^2>0$ and is independent of $\boldsymbol{\rho}$, maximizing ${\mathcal{J}}_{\textrm{D}}(\boldsymbol{\rho})$ yields the same power allocation as maximizing the approximate D-optimality metric. For brevity, the dependence of $\mathbf{Q}(c_1)$ on $c_1$ is suppressed below. From \eqref{Q_definition}, the $(i,j)$th entry of the symmetric matrix $\mathbf{Q}$ is
	\begin{equation} 
		Q[i,j] = \frac{1}{2} \left( v_{\nu\nu}[i]v_{\tau\tau}[j] + v_{\tau\tau}[i]v_{\nu\nu}[j] \right) - v_{\tau\nu}[i]v_{\tau\nu}[j].
	\end{equation}
	In particular, its diagonal entries satisfy
	\begin{equation} 
		Q[m,m] = v_{\nu\nu}[m]v_{\tau\tau}[m] - v_{\tau\nu}^2[m] = G_m.
	\end{equation}
	If the entire power budget is allocated to the $m$th chirp-subcarrier, i.e., $\boldsymbol{\rho}=P_{\textrm{total}}\mathbf{e}_m$, then
	\begin{equation}
		{\mathcal{J}}_{\textrm{D}} \left(P_{\textrm{total}}\mathbf{e}_m\right) = P_{\textrm{total}}^2Q[m,m] = P_{\textrm{total}}^2G_m,
	\end{equation}
	which establishes $G_m$ as the individual sensing score of the $m$th chirp-subcarrier. Next, define the normalized power allocation as $\mathbf{u}\triangleq\boldsymbol{\rho}/P_{\textrm{total}}$. The constraints $\boldsymbol{\rho}\succeq\mathbf{0}$ and $\mathbf{1}^{\textrm{T}}\boldsymbol{\rho}=P_{\textrm{total}}$ imply that $u_i \geq 0$ and $\sum_{i=0}^{N_{\textrm{c}}-1} u_i=1$. Substituting $\boldsymbol{\rho}=P_{\textrm{total}} \mathbf{u}$ into \eqref{eq:prop3_JD_def} gives
	\begin{equation}
		\!\!{{\mathcal{J}}_{\textrm{D}}(\boldsymbol{\rho})}/{P_{\textrm{total}}^2} = \mathbf{u}^{\textrm{T}} \mathbf{Q} \mathbf{u} = \sum\nolimits_{i=0}^{N_{\textrm{c}}-1} \sum\nolimits_{j=0}^{N_{\textrm{c}}-1} u_i u_j Q[i,j],
		\label{eq:prop3_convex_comb}
	\end{equation}
	where the coefficients $u_iu_j$ are non-negative and satisfy $\sum_{i=0}^{N_{\textrm{c}}-1} \sum_{j=0}^{N_{\textrm{c}}-1} u_iu_j \!=\! 1$. Therefore, $\mathbf{u}^{\textrm{T}}\mathbf{Q}\mathbf{u}$ is a convex combination of the entries of $\mathbf{Q}$, and hence
	\begin{equation}
		{\mathcal{J}}_{\textrm{D}}(\boldsymbol{\rho}) \leq P_{\textrm{total}}^2\max_{i,j}Q[i,j],
		\label{eq:prop3_upper_bound}
	\end{equation}
	for every feasible power allocation. Under the sufficient condition in Proposition~\ref{proposition3}, $\max_mG_m\geq\max_{i\neq j}Q[i,j]$, the largest entry of $\mathbf{Q}$ is attained on its diagonal. Using $G_m=Q[m,m]$, we obtain $\max_{i,j}Q[i,j] = \max_mQ[m,m] = \max_mG_m$. Let $m^\star\in\arg\max_mG_m$ and consider $\boldsymbol{\rho}^\star =P_{\textrm{total}}\mathbf{e}_{m^\star}$. For this allocation, $u_{m^\star}^\star=1$ and all other entries of $\mathbf{u}^\star$ are zero. Consequently,
	\begin{sequation}
		{\mathcal{J}}_{\textrm{D}}(\boldsymbol{\rho}^\star) \!=\! P_{\textrm{total}}^2Q[m^\star,m^\star] \!=\! P_{\textrm{total}}^2G_{m^\star} \!=\! P_{\textrm{total}}^2\max_{i,j}Q[i,j].
	\end{sequation}Thus, $\boldsymbol{\rho}^\star$ attains the global upper bound in \eqref{eq:prop3_upper_bound} and is globally optimal. Finally, suppose that $\max_mG_m>\max_{i\neq j}Q[i,j]$ and that $m^\star$ is the unique maximizer of $G_m$. Then, $Q[m^\star,m^\star]>Q[i,j]$ for all $(i,j)\neq(m^\star,m^\star)$, so $Q[m^\star,m^\star]$ is the unique largest entry of $\mathbf{Q}$. For any feasible $\mathbf{u}\neq\mathbf{e}_{m^\star}$, at least one positive coefficient $u_iu_j$ in \eqref{eq:prop3_convex_comb} multiplies an entry strictly smaller than $Q[m^\star,m^\star]$. It follows that $\mathbf{u}^{\textrm{T}}\mathbf{Q}\mathbf{u} < Q[m^\star,m^\star]$, and hence ${\mathcal{J}}_{\textrm{D}}(\boldsymbol{\rho}) < {\mathcal{J}}_{\textrm{D}}(\boldsymbol{\rho}^\star)$ for every feasible $\boldsymbol{\rho}\neq\boldsymbol{\rho}^\star$. Therefore, the single-chirp-subcarrier allocation $\boldsymbol{\rho}^\star =P_{\textrm{total}}\mathbf{e}_{m^\star}$ is the unique global optimum.
	
	To further interpret the sufficient condition, the individual and cross-chirp-subcarrier scores can be factorized as $G_m \!=\! \eta_m^2\overline{G}_m$ and $Q[i,j] \!=\! \eta_i\eta_j\overline{Q}[i,j]$, respectively, where $\overline{G}_m$ and $\overline{Q}[i,j]$ collect the waveform-dependent delay-Doppler sensitivity factors. When these factors remain comparable in magnitude across chirp-subcarriers, a pronounced sensing-response advantage increases the relative dominance of the corresponding diagonal score, since $G_m$ scales quadratically with $\eta_m$, whereas its interaction with a weaker chirp-subcarrier scales only with $\eta_m\eta_j$. This scaling behavior provides an interpretation of why heterogeneous sensing-response profiles can favor the sufficient condition in Proposition~\ref{proposition3}.}
	
	\bibliographystyle{IEEEtran}

	\begin{IEEEbiography}
		[{\includegraphics[width=1in, height=1.25in, clip, keepaspectratio]{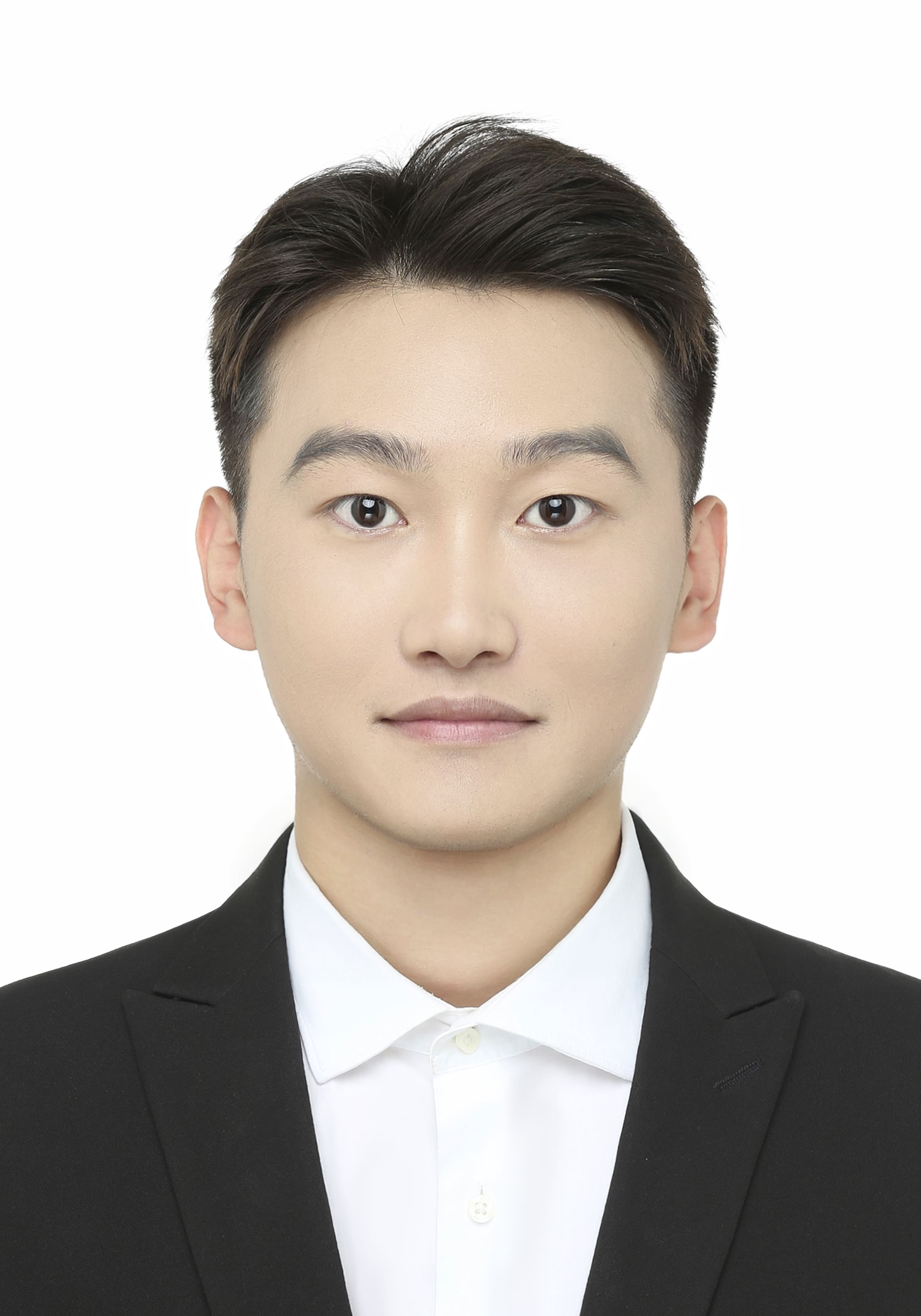}}]
		{Hou-Yu Zhai}  received the B.Eng. degree in communication engineering from Beijing University of Posts and Telecommunications (BUPT), China, in 2023, where he is currently pursuing the Ph.D. degree in information and communication engineering. His current research interests include integrated sensing and communications (ISAC), distributed beamforming, and signal processing in distributed massive MIMO systems.
	\end{IEEEbiography}
	\vspace{-0.3\baselineskip}
	
	\begin{IEEEbiography}
		[{\includegraphics[width=1in, height=1.25in, clip, keepaspectratio]{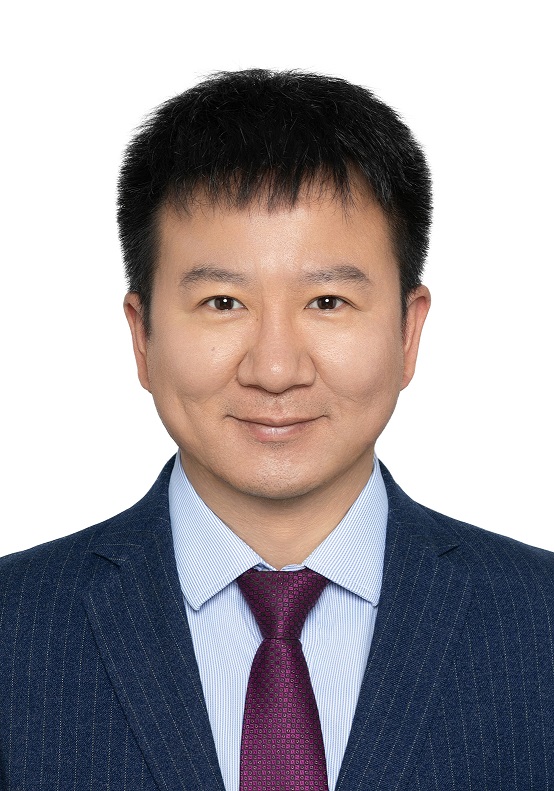}}]
		{Shaoshi Yang} (Senior Member, IEEE) received the B.Eng. degree in information engineering from Beijing University of Posts and Telecommunications (BUPT), China, in 2006, the Ph.D. degree in electronics and electrical engineering from the University of Southampton, U.K., in 2013, and the Ph.D. degree in signal and information processing from BUPT in 2014. From 2008 to 2009, he was a Researcher with Intel Labs China. From 2013 to 2016, he was a Research Fellow with the School of Electronics and Computer Science, University of Southampton. From 2016 to 2018, he was a Principal Engineer with Huawei Technologies Company Ltd., where he made significant contributions to the products, solutions, and standardization of 5G, wideband IoT, and cloud gaming/VR. He was a Guest Researcher with the Isaac Newton Institute for Mathematical Sciences, University of Cambridge. He is currently a Professor with the School of Information and Communication Engineering, BUPT, the Deputy Director of the Key Laboratory of Mathematics and Information Networks, Ministry of Education, a Standing Committee Member of the China Computer Federation (CCF) Technical Committee on Distributed Computing and Systems, and an Adjunct Professor with Shenzhen Loop Area Institute and Beijing Zhongguancun Academy. His research interests include 5G/5G-A/6G, massive MIMO, mobile ad hoc networks, distributed artificial intelligence, and cloud gaming/VR. He received the Dean’s Award for Early Career Research Excellence from the University of Southampton in 2015, the Huawei President Award for Wireless Innovations in 2018, the IEEE TCGCC Best Journal Paper Award in 2019, the IEEE Communications Society Best Survey Paper Award in 2020, the Xiaomi Young Scholars Award in 2023, the CAI Invention and Entrepreneurship Award in 2023, the CIUR Industry-University-Research Cooperation and Innovation Award in 2023, and the First Prize of Beijing Municipal Science and Technology Advancement Award in 2023. He is/was an Editor of \textsc{IEEE Transactions on Communications}, \textsc{IEEE Transactions on Vehicular Technology}, \textit{Signal Processing} (Elsevier), \textsc{IEEE Systems Journal}, and \textsc{IEEE Wireless Communications Letters}. For more details on his research progress, please refer to https://shaoshiyang.weebly.com/
	\end{IEEEbiography}
	\vspace{-0.3\baselineskip}
	
	\begin{IEEEbiography}
		[{\includegraphics[width=1in, height=1.25in, clip, keepaspectratio]{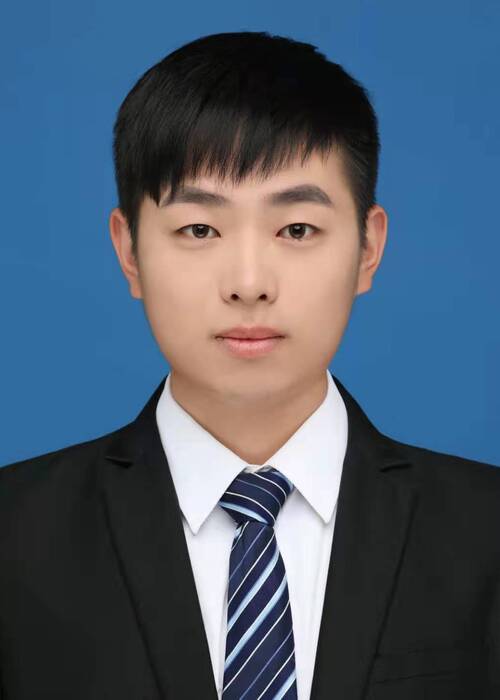}}]
		{Xiao-Yang Wang} (Member, IEEE) received the B.S. degree in electronic information science and technology, and the Ph.D. degree in information and communication engineering from Beijing University of Posts and Telecommunications (BUPT), Beijing, China, in 2020 and 2025, respectively. He is currently a Researcher with the Department of Wireless and Device Technology Research, China Mobile Research Institute, Beijing. From 2021 to 2022, he was a Research Intern with Huawei 2012 Laboratories, Shenzhen, China. From 2023 to 2024, he was a visiting Ph.D. student with the Department of Electronic and Electrical Engineering, University College London, London, U.K. His research interests include integrated sensing and communications (ISAC) and time/frequency synchronization for distributed communication systems. He has served as a TPC Member of the IEEE GlobeCom 2024 Workshop and the IEEE VTC 2024 Workshop.
	\end{IEEEbiography}
	\vspace{-0.3\baselineskip}
	
	\begin{IEEEbiography}
		[{\includegraphics[width=1in, height=1.25in, clip, keepaspectratio]{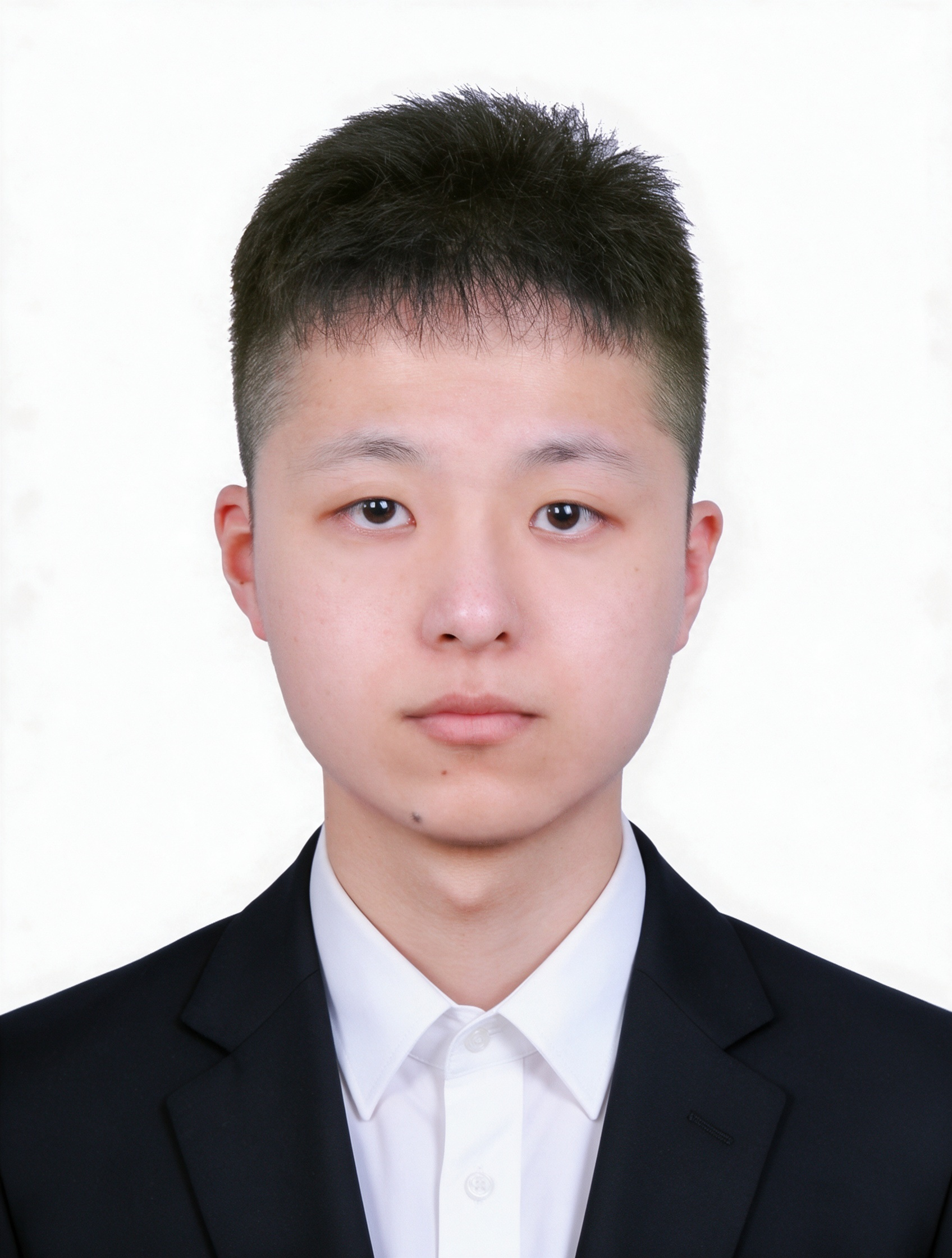}}]
		{Yu-Song Luo}  received the B.Eng. degree in communications engineering from Beijing University of Posts and Telecommunications (BUPT), China, in 2022. He is currently pursuing the Ph.D. degree in  information and communication engineering with the School of Information and Communication Engineering, BUPT. His research interests include distributed cooperative localization, integrated sensing and communications (ISAC), and signal processing in distributed massive MIMO systems.
	\end{IEEEbiography}
	\vspace{-0.3\baselineskip}
	
	\begin{IEEEbiography}
		[{\includegraphics[width=1in, height=1.25in, clip, keepaspectratio]{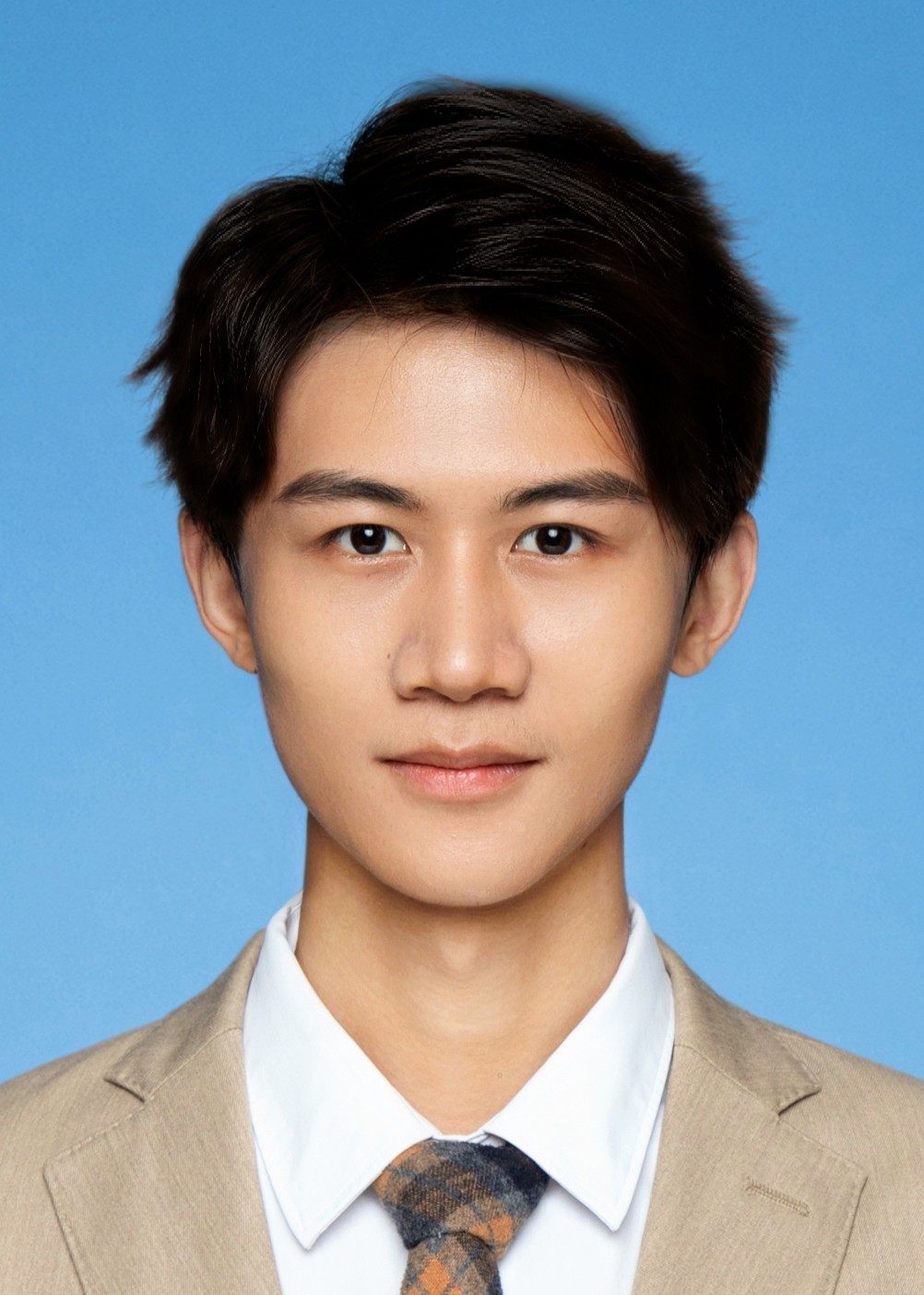}}]
		{Jing-Sheng Tan} received the B.S. degree in communications engineering and the Ph.D. degree in information and communication engineering from Beijing University of Posts and Telecommunications (BUPT), China, in 2021 and 2026, respectively. During his doctoral studies, he was jointly trained by BUPT and China Telecom Research Institute, China. He is currently with China Mobile IoT Company Limited, China. His research interests include distributed artificial intelligence, wireless federated learning, and intelligent agents.
	\end{IEEEbiography}
	\vspace{-0.3\baselineskip}
	
	\begin{IEEEbiography}
		[{\includegraphics[width=1in,height=1.25in,clip,keepaspectratio]{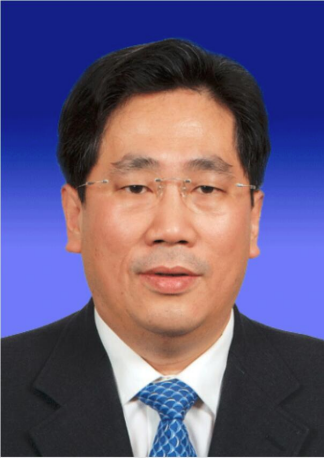}}]{Ping Zhang}(Fellow, IEEE) received the Ph.D. degree from Beijing University of Posts and Telecommunications (BUPT) in 1990. He is currently a Professor with the School of Information and Communication Engineering, BUPT; the Director of the State Key Laboratory of Networking and Switching Technology; a member of the IMT-2020 (5G) Experts Panel; and a member of the Experts Panel for China’s 6G Development. He was the Chief Scientist of the National Basic Research Program (973 Program); an Expert at the Information Technology Division, National High-Tech Research and Development Program (863 Program); and a member of the Consultant Committee on International Cooperation of the National Natural Science Foundation of China. He is an Academician of Chinese Academy of Engineering (CAE). His research interests include wireless communications.
	\end{IEEEbiography}

	\begin{IEEEbiography}
		[{\includegraphics[width=1in,height=1.25in,clip,keepaspectratio]{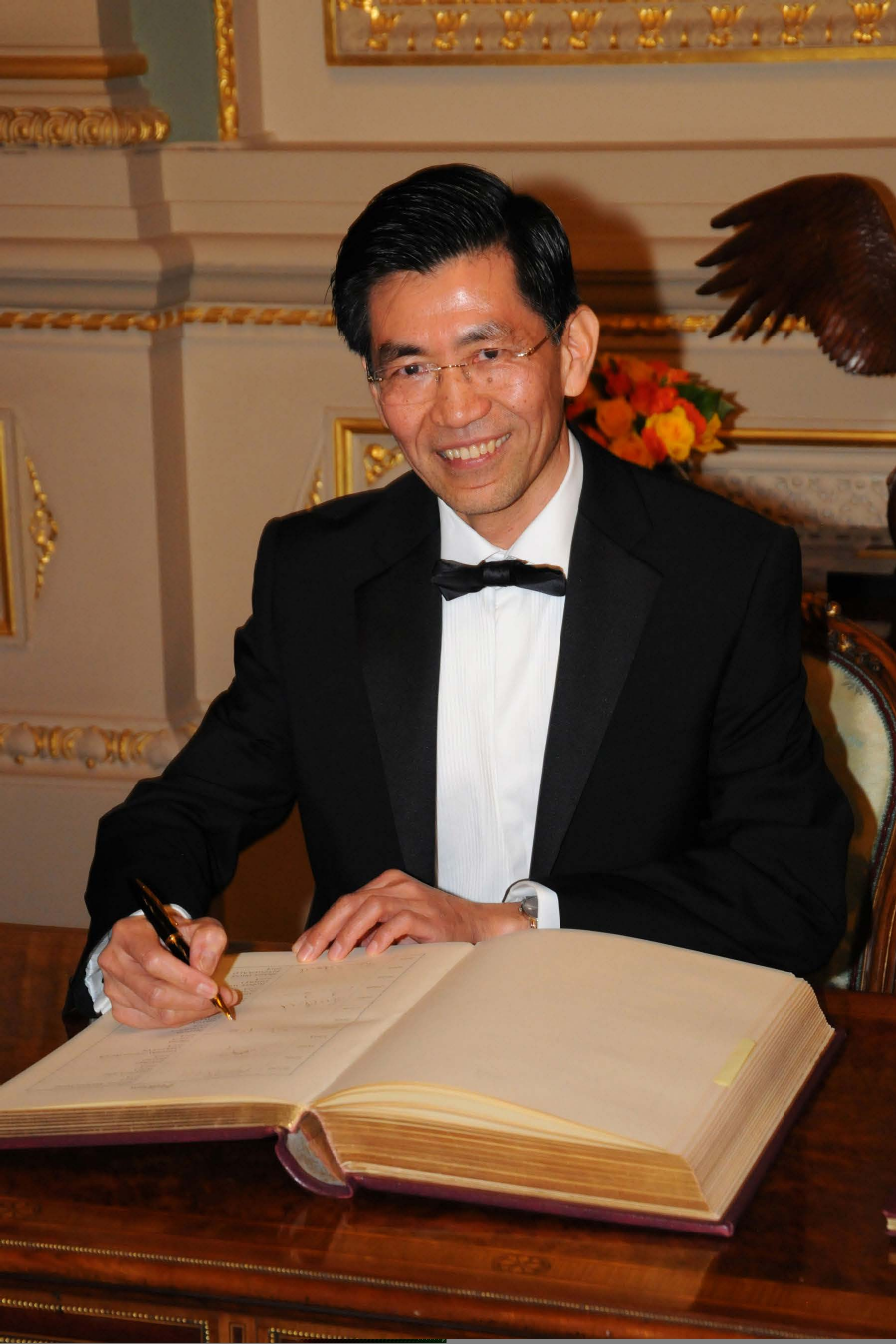}}]{Sheng Chen} (Life Fellow, IEEE) is an Emeritus Professor, University of Southampton, Southampton, U.K.
		He received the B.Eng. degree in control engineering from the East China Petroleum Institute, Dongying, China, in 1982, the Ph.D. degree in control engineering from City University, London, in 1986, and the higher doctoral (D.Sc.) degree from the University of Southampton, Southampton, U.K., in 2005. From 1986 to 1999, he held research and academic appointments with the University of Sheffield, the University of Edinburgh, and the University of Portsmouth, all in U.K. In September 1999, he joined the School of Electronics and Computer Science, University of Southampton, and {retired} in June, 2026. Since then he is a University Visitor associated with the School of Electronics and Computer Science, University of Southampton.
		Professor Chen has established an over 40-year distinguished academic career in the fields of adaptive signal processing, wireless communications, neural network and machine learning. He has authored/coauthored over 800 research papers. He {has} 23,000+ Web of Science citations with h-index 67, and 44,000+ Google Scholar citations with h-index 89. He is IEEE ComSoc Signal Processing and Computing for Communications (SPCC) 2025 Technical Recognition Award recipient.
		Professor Chen was elected to a fellow of the United Kingdom Royal Academy of Engineering in 2014. He is a fellow of Asia-Pacific Artificial Intelligence Association, a fellow of Industry Academy of the International Artificial Intelligence Industry Alliance, a fellow of IET, and one of the original 200 ISI Highly Cited Researcher in engineering (March 2004).
	\end{IEEEbiography}
\end{document}